\documentclass[a4paper,12pt]{article}

\usepackage{authblk}
\usepackage{hyperref}
\hypersetup{colorlinks=true, linkcolor=blue, citecolor=blue, urlcolor=blue}
\usepackage{braket}
\usepackage{amssymb}
\usepackage{amsmath}
\usepackage{amsthm}
\usepackage{mathtools}
\usepackage{graphicx}
\usepackage{tikz}
\tikzset{
  dotline/.style={thick,line width=1.2pt,line cap=round,dash pattern=on 0pt off 3pt},
  wickA/.pic={
    \draw[->,thick] (0,1.4)--(1.4,1.4);
    \draw[->,thick] (1.4,1.4)--(1.4,0);
    \draw[->,thick] (1.4,0)--(0,0);
    \draw[->,thick] (0,0)--(0,1.4);
    \fill (0,1.4) circle (1.5pt);
    \fill (1.4,1.4) circle (1.5pt);
    \fill (1.4,0) circle (1.5pt);
    \fill (0,0) circle (1.5pt);
    \node[font=\footnotesize,fill=white,inner sep=0.5pt] at (-0.25,1.55) {$i$};
    \node[font=\footnotesize,fill=white,inner sep=0.5pt] at (1.65,1.55) {$j$};
    \node[font=\footnotesize,fill=white,inner sep=0.5pt] at (1.65,-0.15) {$k$};
    \node[font=\footnotesize,fill=white,inner sep=0.5pt] at (-0.25,-0.15) {$l$};
    \node[font=\scriptsize,fill=white,inner sep=0.5pt,above] at (0.7,1.4) {1};
    \node[font=\scriptsize,fill=white,inner sep=0.5pt,right] at (1.4,0.7) {2};
    \node[font=\scriptsize,fill=white,inner sep=0.5pt,below] at (0.7,0) {3};
    \node[font=\scriptsize,fill=white,inner sep=0.5pt,left] at (0,0.7) {4};
    \draw[dotline] (0.7,1.4) to[out=45,in=135] (1.4,0.7);
    \draw[dotline] (0.7,0) to[out=-135,in=-45] (0,0.7);
    \draw[densely dashed,thick] (0,1.4)--(1.4,0);
  },
  wickB/.pic={
    \draw[->,thick] (0,1.4)--(1.4,1.4);
    \draw[->,thick] (1.4,1.4)--(1.4,0);
    \draw[->,thick] (1.4,0)--(0,0);
    \draw[->,thick] (0,0)--(0,1.4);
    \fill (0,1.4) circle (1.5pt);
    \fill (1.4,1.4) circle (1.5pt);
    \fill (1.4,0) circle (1.5pt);
    \fill (0,0) circle (1.5pt);
    \node[font=\footnotesize,fill=white,inner sep=0.5pt] at (-0.25,1.55) {$i$};
    \node[font=\footnotesize,fill=white,inner sep=0.5pt] at (1.65,1.55) {$j$};
    \node[font=\footnotesize,fill=white,inner sep=0.5pt] at (1.65,-0.15) {$k$};
    \node[font=\footnotesize,fill=white,inner sep=0.5pt] at (-0.25,-0.15) {$l$};
    \node[font=\scriptsize,fill=white,inner sep=0.5pt,above] at (0.7,1.4) {1};
    \node[font=\scriptsize,fill=white,inner sep=0.5pt,right] at (1.4,0.7) {2};
    \node[font=\scriptsize,fill=white,inner sep=0.5pt,below] at (0.7,0) {3};
    \node[font=\scriptsize,fill=white,inner sep=0.5pt,left] at (0,0.7) {4};
    \draw[dotline] (0.7,1.4) to[out=135,in=45] (0,0.7);
    \draw[dotline] (1.4,0.7) to[out=-45,in=-135] (0.7,0);
    \draw[densely dashed,thick] (1.4,1.4)--(0,0);
  },
  wickC/.pic={
    \draw[->,thick] (0,1.4)--(1.4,1.4);
    \draw[->,thick] (1.4,1.4)--(1.4,0);
    \draw[->,thick] (1.4,0)--(0,0);
    \draw[->,thick] (0,0)--(0,1.4);
    \fill (0,1.4) circle (1.5pt);
    \fill (1.4,1.4) circle (1.5pt);
    \fill (1.4,0) circle (1.5pt);
    \fill (0,0) circle (1.5pt);
    \node[font=\footnotesize,fill=white,inner sep=0.5pt] at (-0.25,1.55) {$i$};
    \node[font=\footnotesize,fill=white,inner sep=0.5pt] at (1.65,1.55) {$j$};
    \node[font=\footnotesize,fill=white,inner sep=0.5pt] at (1.65,-0.15) {$k$};
    \node[font=\footnotesize,fill=white,inner sep=0.5pt] at (-0.25,-0.15) {$l$};
    \node[font=\scriptsize,fill=white,inner sep=0.5pt,above] at (0.7,1.4) {1};
    \node[font=\scriptsize,fill=white,inner sep=0.5pt,right] at (1.4,0.7) {2};
    \node[font=\scriptsize,fill=white,inner sep=0.5pt,below] at (0.7,0) {3};
    \node[font=\scriptsize,fill=white,inner sep=0.5pt,left] at (0,0.7) {4};
    \draw[dotline] (0.7,1.4)--(0.7,0);
    \draw[dotline] (1.4,0.7)--(0,0.7);
    \draw[densely dashed,thick] (0,1.4)--(1.4,0);
    \draw[densely dashed,thick] (0,1.4) to[out=-20,in=-160] (1.4,1.4);
    \draw[densely dashed,thick] (0,1.4) to[out=180,in=180] (0,0);
    \draw[fill=white,draw=black] (0.7,0.7) circle (1.5pt);
  },
  wickGOE/.pic={
    \draw[->,thick] (0,1.4)--(1.4,1.4);
    \draw[->,thick] (1.4,1.4)--(1.4,0);
    \draw[->,thick] (1.4,0)--(0,0);
    \draw[->,thick] (0,0)--(0,1.4);
    \fill (0,1.4) circle (1.5pt);
    \fill (1.4,1.4) circle (1.5pt);
    \fill (1.4,0) circle (1.5pt);
    \fill (0,0) circle (1.5pt);
    \node[font=\footnotesize,fill=white,inner sep=0.5pt] at (-0.25,1.55) {$i$};
    \node[font=\footnotesize,fill=white,inner sep=0.5pt] at (1.65,1.55) {$j$};
    \node[font=\footnotesize,fill=white,inner sep=0.5pt] at (1.65,-0.15) {$k$};
    \node[font=\footnotesize,fill=white,inner sep=0.5pt] at (-0.25,-0.15) {$l$};
    \node[font=\scriptsize,fill=white,inner sep=0.5pt,above] at (0.7,1.4) {1};
    \node[font=\scriptsize,fill=white,inner sep=0.5pt,right] at (1.4,0.7) {2};
    \node[font=\scriptsize,fill=white,inner sep=0.5pt,below] at (0.7,0) {3};
    \node[font=\scriptsize,fill=white,inner sep=0.5pt,left] at (0,0.7) {4};
    \draw[dotline] (0.7,1.4) to[out=180,in=180] (0.7,0);
    \draw[dotline] (1.4,0.7) to[out=-90,in=-90] (0,0.7);
    \draw[densely dashed,thick] (0,1.4)--(1.4,0);
    \draw[densely dashed,thick] (1.4,1.4)--(0,0);
    \draw[fill=white,draw=black] (0.7,0.7) circle (1.5pt);
  },
  wickTwoGUE/.pic={
    \draw[->,thick] (0,1)--(1,1);
    \draw[->,thick] (1,0)--(0,0);
    \fill (0,1) circle (1.5pt);
    \fill (1,1) circle (1.5pt);
    \fill (1,0) circle (1.5pt);
    \fill (0,0) circle (1.5pt);
    \node[font=\scriptsize,above left] at (0,1) {$a$};
    \node[font=\scriptsize,above right] at (1,1) {$b$};
    \node[font=\scriptsize,below right] at (1,0) {$c$};
    \node[font=\scriptsize,below left] at (0,0) {$d$};
    \draw[densely dashed,thick] (0,1)--(0,0);
    \draw[densely dashed,thick] (1,1)--(1,0);
    \draw[dotline] (0.5,1)--(0.5,0);
  },
  wickTwoGOE/.pic={
    \draw[->,thick] (0,1)--(1,1);
    \draw[->,thick] (1,0)--(0,0);
    \fill (0,1) circle (1.5pt);
    \fill (1,1) circle (1.5pt);
    \fill (1,0) circle (1.5pt);
    \fill (0,0) circle (1.5pt);
    \node[font=\scriptsize,above left] at (0,1) {$a$};
    \node[font=\scriptsize,above right] at (1,1) {$b$};
    \node[font=\scriptsize,below right] at (1,0) {$c$};
    \node[font=\scriptsize,below left] at (0,0) {$d$};
    \draw[densely dashed,thick] (0,1)--(1,0);
    \draw[densely dashed,thick] (1,1)--(0,0);
    \draw[dotline] (0.5,1)--(0.5,0);
    \draw[fill=white,draw=black] (0.5,0.5) circle (1.2pt);
  }
}
\newcommand{\WickA}{\begin{tikzpicture}[baseline=(current bounding box.center),scale=0.85]\pic{wickA};\end{tikzpicture}}
\newcommand{\WickB}{\begin{tikzpicture}[baseline=(current bounding box.center),scale=0.85]\pic{wickB};\end{tikzpicture}}
\newcommand{\WickC}{\begin{tikzpicture}[baseline=(current bounding box.center),scale=0.85]\pic{wickC};\end{tikzpicture}}
\newcommand{\WickGOE}{\begin{tikzpicture}[baseline=(current bounding box.center),scale=0.85]\pic{wickGOE};\end{tikzpicture}}
\newcommand{\WickTwoGUE}{\begin{tikzpicture}[baseline=(current bounding box.center),scale=0.65]\pic{wickTwoGUE};\end{tikzpicture}}
\newcommand{\WickTwoGOE}{\begin{tikzpicture}[baseline=(current bounding box.center),scale=0.65]\pic{wickTwoGOE};\end{tikzpicture}}
\tikzset{
  hexbase/.pic={
    \draw[->,thick] (1,0)--(0.5,0.866);
    \draw[->,thick] (0.5,0.866)--(-0.5,0.866);
    \draw[->,thick] (-0.5,0.866)--(-1,0);
    \draw[->,thick] (-1,0)--(-0.5,-0.866);
    \draw[->,thick] (-0.5,-0.866)--(0.5,-0.866);
    \draw[->,thick] (0.5,-0.866)--(1,0);
    \foreach \x/\y in {1/0,0.5/0.866,-0.5/0.866,-1/0,-0.5/-0.866,0.5/-0.866}
      \fill (\x,\y) circle (1.3pt);
    \node[font=\scriptsize] at (0.91,0.52) {1};
    \node[font=\scriptsize] at (0,1.13) {2};
    \node[font=\scriptsize] at (-0.91,0.52) {3};
    \node[font=\scriptsize] at (-0.91,-0.52) {4};
    \node[font=\scriptsize] at (0,-1.13) {5};
    \node[font=\scriptsize] at (0.91,-0.52) {6};
  }
}

\usepackage{float}
\usepackage{caption}
\usepackage{geometry}
\usepackage{CJK}
\usepackage{microtype}
\usepackage[sc]{mathpazo}

\newtheorem{theorem}{Theorem}[section]
\newtheorem{lemma}[theorem]{Lemma}
\newtheorem{proposition}[theorem]{Proposition}
\newtheorem{corollary}[theorem]{Corollary}
\newtheorem{assumption}[theorem]{Assumption}

\theoremstyle{definition}
\newtheorem{definition}[theorem]{Definition}

\newcommand{\abs}[1]{\lvert#1\rvert}

\newcommand{\Tr}{\operatorname{Tr}}
\newcommand{\tr}{\operatorname{tr}}
\newcommand{\UO}{\Upsilon^{\mathcal{O}}}
\newcommand{\ad}{\mathrm{ad}}
\newcommand{\Eb}{\mathbb{E}}

\newcommand{\dd}{\mathrm{d}}
\newcommand{\ii}{\mathrm{i}}
\newcommand{\avg}[1]{\overline{#1}}
\newcommand{\Cg}{\mathrm{(Cg)}}

\begin{document}
\begin{CJK*}{UTF8}{bkai}

\title{Chaos Bounds for the Out-of-Time-Order Tensor from Eigenstate Thermalization}

\author[1]{Xiao-Kan Guo (郭肖侃)\footnote{E-mail: kankuohsiao@whu.edu.cn}}
\affil[1]{School of Mathematics \& Physics, Yancheng Institute of Technology, Yancheng 224051, Jiangsu, China}
\date{\today}

\maketitle

\begin{abstract}
The Maldacena-Shenker-Stanford (MSS) chaos bound follows from an out-of-time-order correlator (OTOC) model with the eigenstate thermalization hypothesis (ETH). Extending this derivation to the out-of-time-order tensor (OTOT) brings two themes into focus. The first concerns the input from ETH: in the Murthy--Srednicki derivation, a convergence estimate in a single frequency argument is used where a tail decaying jointly in all frequency arguments is required. Closing this step needs an additional hypothesis. Under explicit operator-diagonal second moments and analytic-strip growth conditions, the one-argument decay implied by finiteness of the equal-time fourth free cumulant yields the baseline bound \(3\pi/\beta\) in the conformal case and \(2\pi/\beta\) in the naive case. Uniform multi-frequency decay sharpens these to the MSS value \(2\pi/\beta\) and \(4\pi/(3\beta)\), respectively. This joint decay is not implied by ETH or by the finite equal-time fourth free cumulant.
Second, we identify the OTOT conditional mutual information as a new entropic witness of the connected four-point kernel. Its R\'enyi--2 response is linear in the connected kernel when the linear coefficient is nonzero. Its von Neumann version has a local two-sided expansion at positive-semidefinite plateaus.
The OTOT chaos bound  limits how fast a full process loses non-Markovian memory, independently of preparation and measurement. Examples include exact Haar random-circuit averages and simulations of the spin-coupled quantum kicked rotor and mixed-field Ising chain, both giving rates inside the bounds.
\end{abstract}
\vspace{\stretch{3}}
\thispagestyle{empty}
\newpage
\pagenumbering{arabic}
\tableofcontents
\section{Introduction}\label{S1}
Modern studies of thermalization in isolated quantum systems follow two broad lines of inquiry. The first concerns scrambling. In a chaotic many-body system, local information spreads over the entire system, and initially commuting local operators fail to commute at later times. The standard diagnostic is the out-of-time-order four-point correlator (OTOC)
\begin{equation}\label{intro:otoc}
F(t)=\big\langle W(t)\,V\,W^{\dagger}(t)\,V^{\dagger}\big\rangle_\rho ,
\qquad
\langle\,\cdot\,\rangle_\rho=\tr[\rho\,\cdot\,],
\qquad
W(t)=e^{\ii Ht}We^{-\ii Ht},
\end{equation}
where $V$ and $W$ are local operators, $H$ is the Hamiltonian, and $\rho=e^{-\beta H}/Z$ is the thermal density matrix at inverse temperature $\beta$. The correlator has roots in the quasiclassical theory of superconductivity \cite{LarkinOvchinnikov} and has since become a central tool in holography \cite{ShenkerStanford,RobertsStanford} and in quantum many-body systems \cite{Swingle}. The butterfly effect admits a microscopic OTOC interpretation \cite{ShenkerStanford,Aleiner}. At early and intermediate times one often observes
\begin{equation}
1-\mathrm{Re}\,F(t)\approx \epsilon\,e^{\lambda t},
\end{equation}
and the rate $\lambda$ plays the role of a quantum Lyapunov exponent. Maldacena, Shenker, and Stanford (MSS) argued that in thermal systems with a well-separated hierarchy of time scales, the rate is bounded by
\begin{equation}\label{intro:mss}
\lambda\le \frac{2\pi}{\beta},
\end{equation}
under assumptions about the large-$N$ or semiclassical regime that are spelled out in Ref.~\cite{MSS}. The bound is saturated by the Sachdev--Ye--Kitaev model \cite{SachdevYe} and by large-$N$ conformal field theories with a gravitational dual \cite{RobertsStanford}, where it is tied to the physics of information loss in black holes \cite{HaydenPreskill}. It has been measured in trapped-ion and superconducting-circuit experiments \cite{Landsman,Mi}.

The second line concerns the structure of eigenstates. The eigenstate thermalization hypothesis  (ETH) \cite{Deutsch,Srednicki94,Rigol,Dalessio} addresses the question of how an isolated system, evolving unitarily, can nevertheless appear thermal. The hypothesis concerns the matrix elements of a few-body observable $A$ in the energy eigenbasis $H\ket{i}=E_i\ket{i}$ and posits the form
\begin{equation}\label{intro:eth}
A_{ij}=A(E)\,\delta_{ij}+e^{-S(E)/2}\,f(E,\omega)\,R_{ij},
\qquad
E=\tfrac{E_i+E_j}{2},
\qquad
\omega=E_i-E_j,
\end{equation}
where $A(E)$ is a smooth thermal expectation value at the temperature fixed by $E$, $S(E)=\ln\Omega(E)$ is the thermodynamic entropy, $f(E,\omega)$ is a smooth real envelope symmetric in $\omega$, and $R_{ij}$ is a Hermitian matrix of zero mean and unit variance whose entries vary erratically with $i$ and $j$. The physical content of Eq.~\eqref{intro:eth} is that the diagonal elements already carry the thermal information, while the off-diagonal ones are pseudo-random with a smooth envelope. It is this structure that makes individual eigenstates look thermal to local probes. The ansatz has roots in Berry's conjecture for chaotic eigenfunctions \cite{Berry}, in random-matrix theory \cite{ER24}, and in studies of eigenfunction correlations \cite{Hortikar} and thermalization \cite{Srednicki99}.

These two lines meet in the work of Murthy and Srednicki (MS) \cite{MS}. They showed that the MSS bound follows from the ETH structure \eqref{intro:eth} together with a model for the analytic structure of the OTOC. ETH controls the large-frequency tail of the connected OTOC, while the exponential growth at intermediate times fixes the same tail through analytic continuation. Matching the two yields the bound. Their derivation uses the connected four-point kernel $g$ introduced by Foini and Kurchan \cite{FK}, and it assumes a specific functional form for the OTOC. It is therefore not a proof from ETH alone, but it identifies the matrix-element input that controls the bound.

A single OTOC probes one pair of operators. A more complete characterization is provided by the out-of-time-order tensor (OTOT) introduced by Zonnios {\it et al.} \cite{Zonnios}. The OTOT promotes the OTOC to a higher-order map,
\begin{equation}\label{intro:otot}
\mathcal{O}_t[C,B,A]\coloneqq\tr\!\big[\,C\circ U_t^{\ad}\circ B\circ
U_t\circ A\,[\rho]\,\big],
\qquad
U_t=e^{-\ii Ht},
\qquad
U_t^{\ad}[\rho]=U_t^\dagger\rho U_t ,
\end{equation}
in which $A$, $B$, and $C$ are superoperators acting on a small probe $P$ coupled to the system $S$. The map $A$ prepares the probe, $B$ is an intermediate perturbation, and $C$ performs the final measurement. The composition of forward evolution, perturbation, and backward evolution is the circuit that computes an OTOC, but the OTOT keeps the preparation and measurement symbolic. It therefore encodes the out-of-time-order process itself rather than a single correlator. By the Choi-Jamio{\l}kowski isomorphism \cite{Choi,Jamiolkowski}, the map \eqref{intro:otot} is equivalently represented by a many-body density matrix
\begin{equation}\label{intro:choi}
\UO_t
=
\text{Choi state of }\mathcal{O}_t,
\qquad
\mathcal{O}_t[C,B,A]=\tr\!\Big[\UO_t\,
\big(\hat\Upsilon_A\otimes\hat\Upsilon_B\otimes\hat\Upsilon_C\big)^{T}\Big],
\end{equation}
with $\hat\Upsilon_X$ the unnormalized Choi states of $X=A,B,C$ and $\tr\UO_t=1$. The OTOT belongs to the broader family of process tensors and quantum combs \cite{MilzPollockModi,MilzModi,MM26}. As emphasized in Ref.~\cite{Zonnios}, the OTOT captures OTOCs with respect to all operators $V$ and $W$, and its bipartite and tripartite correlations, measured by the quantum mutual information (QMI) and the conditional QMI, provide a preparation-independent and measurement-independent characterization of the scrambling capacity of the process. The analogy with the classical ink-drop experiment of Bohm \cite{Bohm} is instructive. The OTOT is the quantum-mechanical counterpart of the reversibility test performed on the ink, and its correlations quantify how faithfully a small probe can be unmixed by reversing the dynamics. 

These developments raise a natural question: does the MS derivation extend from a single OTOC to the full OTOT? Two points are central to our answer. The first is a gap in the MS derivation, that a convergence estimate in one frequency argument is used where joint decay in all frequency arguments is needed. The second is an entropic witness, that the conditional mutual information of the OTOT provides an operational probe of the connected kernel. We proceed in three steps.

First, under an explicit operator-diagonal second-moment assumption, we derive an operator-resolved cumulant expansion of the fourth-order ETH average. The expansion separates the Wick contractions, which are fixed by two-point functions, from the connected kernel $g$. Under this assumption, for the OTOC reduction of the OTOT, we then show that the leading non-Markovian correction to the conditioned Choi state is linear in $g$. The identification holds at leading order in the inverse dimension and in the connected amplitude. The conditional mutual information of this state then serves as the new entropic witness. Its R\'enyi--2 response is linear in the connected kernel \(g\) when the coefficient is nonzero. Its von Neumann version has a local two-sided expansion at positive-semidefinite plateaus, which determines whether the leading response along affine perturbations is linear, quadratic, or higher order. 

 Second, we derive an OTOT chaos bound that uses only the one-argument decay implied by finiteness of the equal-time fourth free cumulant, together with an effective analytic-strip and growth condition. This baseline bound is weaker than the MSS value \eqref{intro:mss} in the conformal case,
 \begin{equation}
\lambda_{\mathrm{OT}}\le \frac{3\pi}{\beta},
\end{equation}
  and coincides with it for the naive kernel. The gap noted above appears precisely here: the single-argument convergence estimate does not imply the additive decay in all frequency arguments required for the stronger estimate. We then isolate a uniform multi-frequency decay of $g$ as an additional assumption. We explain why it is not a consequence of ETH alone or of the finite equal-time fourth free cumulant. We also show that it is satisfied by factorizable random-matrix and conformal kernels, and that it is the extra input that sharpens the conformal bound to the MSS value $2\pi/\beta$ and tightens the naive bound to $4\pi/(3\beta)$. 
 
 Third, we compute the exact Haar average of the OTOT and separate its conditional probe channel from the full process tensor. The conditional channel becomes maximally mixing at large dimension, while the full OTOT retains an order-one non-Markovian plateau that is already present at one Haar step and is not a depth effect. A finite-time Floquet simulation of the spin-coupled kicked rotor and a mixed-field Ising chain benchmark both yield OTOT rates inside the baseline bounds. In addition, we determine the algebraic ETH power-counting threshold for smooth cross-covariances and show that positivity forces dense smooth cross-covariances to be subleading.  We also explain why large-$N$ factorization of thermal single-trace correlators does not by itself imply the exact operator-diagonal second-moment condition, and we directly measure the relevant cross-operator covariances in the QKR and Ising benchmarks.

The paper is organized as follows. In Sec.~\ref{S2} we recall the MS derivation and the relevant properties of the OTOT. Section~\ref{S3} contains the cumulant expansion of the fourth-order ETH average, the leading-order dictionary between the connected kernel and the non-Markovian part of the OTOT, and a comparison of its regulator with the one used by MS. Section~\ref{S5} derives the high-frequency bound under the uniform multi-frequency decay assumption and explains why that assumption is load bearing. Section~\ref{S6} assembles the ingredients into the bound for the OTOT and discusses the two-operator kernel and excess decay. Section~\ref{S7} treats the entropic witnesses at the level of leading order in the connected amplitude, and also gives the exact Haar average. Section~\ref{S9} presents the finite-time QKR and Ising benchmarks, and Sec.~\ref{S10} concludes with a prioritized list of open problems. 

\section{Preliminaries}\label{S2}

In this section we collect the background material on which the rest of the paper rests. We first recall the MS derivation that the later generalization can be compared, and then summarize the properties of the OTOT that we shall need.

\subsection{Notation and the ETH ansatz}\label{S2:notation}

Throughout, $\beta$ denotes the inverse temperature, $Z=\Tr e^{-\beta H}$ is the canonical partition function, and $\rho=e^{-\beta H}/Z$ is the thermal state. For the four-point function it is convenient to use the energy variables
\begin{equation}\label{not:omega}
\begin{gathered}
E=\tfrac14(E_i+E_j+E_k+E_l),
\qquad
\omega_1=E_i-E_j,
\qquad
\omega_2=E_j-E_k,\\
\omega_3=E_k-E_l,
\qquad
\omega_4=E_l-E_i=-\omega_1-\omega_2-\omega_3 .
\end{gathered}
\end{equation}
The density of states is written $e^{S(E)}$, so that sums over eigenstates are replaced by integrals according to
\begin{equation}
\sum_i\to\int \dd E_i\,e^{S(E_i)}.
\end{equation}
We  use the Fourier-transform convention
\begin{equation}\label{not:fourier}
\int_\omega\equiv\int_{-\infty}^{\infty}\frac{\dd\omega}{2\pi},
\qquad
\widetilde F(\omega)=\int_{-\infty}^{\infty}\frac{\dd t}{2\pi}\,e^{-\ii\omega t}F(t).
\end{equation}
Throughout we set $\hbar=1$. The energy differences \(\omega_a\) are therefore also angular frequencies, and the Fourier variable \(\omega\) is the energy difference conjugate to time. The word frequency in this paper always refers to this angular frequency, not to the cyclic frequency \(\omega/(2\pi)\).
With this convention, delta functions and inverse transforms carry no extra factors of $2\pi$. Multiple frequency integrals are denoted by
\begin{equation}\label{not:multi}
\int_{\omega_1,\dots,\omega_n}\equiv\prod_{a=1}^{n}\int_{-\infty}^{\infty}\frac{\dd\omega_a}{2\pi}.
\end{equation}
Overall powers of $2\pi$ are suppressed in intermediate equations when only exponential rates are at issue.

The ETH ansatz used below is Eq.~\eqref{intro:eth}. We take $A(E)=0$ by subtracting the thermal average, since the diagonal part does not contribute to the connected correlations that govern scrambling. The erratic amplitudes are assumed to have zero mean and unit variance. For a complex Hermitian matrix with GUE statistics, the second moments are
\begin{equation}\label{not:gUE}
\avg{R_{ij}R_{kl}}=\delta_{il}\delta_{jk},
\qquad
\avg{R_{ij}R^{*}_{kl}}=\delta_{ik}\delta_{jl}.
\end{equation}
For a real symmetric matrix with GOE statistics, the first relation is replaced by
\begin{equation}\label{not:gOE}
\avg{R_{ij}R_{kl}}=\delta_{ik}\delta_{jl}+\delta_{il}\delta_{jk}.
\end{equation}
The difference between the two ensembles is the crossed contraction in Eq.~\eqref{not:gOE}. It contributes at relative order $e^{-S}$ to the four-point function and can be absorbed into the connected kernel. 

For the operator-resolved analysis in Sec.~\ref{S3} we assume that amplitudes of different operators are uncorrelated at the level of second moments,
\begin{equation}\label{ass:opdiag}
\avg{R^{(t_a)}_{ij}R^{(t_b)}_{kl}}
=\delta_{t_at_b}\avg{R^{(t_a)}_{ij}R^{(t_a)}_{kl}},
\qquad
\avg{R^{(t_a)}_{ij}R^{(t_b)*}_{kl}}
=\delta_{t_at_b}\avg{R^{(t_a)}_{ij}R^{(t_a)*}_{kl}} ,
\end{equation}
for all \(t_a,t_b\). This is stronger than the single-operator ETH ansatz. ETH does not require the matrix elements of different operators to be statistically independent, and correlated erratic amplitudes of distinct operators can occur and have been discussed in connection with OTOC growth \cite{FK}. The assumption constrains only the two-point covariance, amd the connected higher cumulants are not fixed by it.
Note that large-\(N\) factorization of single-trace thermal correlators does not imply \eqref{ass:opdiag}, because it constrains averaged thermal correlators, instead of the full index-resolved covariance  of the erratic amplitudes.  

\subsection{The Murthy--Srednicki derivation}\label{S2:MS}

The MS argument \cite{MS} is the conceptual template that we generalize. The thermally regulated two-point function is
\begin{equation}\label{ms:f2}
F_2(t)\coloneqq\Tr\!\big[\rho^{1/2}A(t)\,\rho^{1/2}A(0)\big].
\end{equation}
Inserting two complete sets of energy eigenstates and using $A_{ij}=e^{-S(E)/2}f(E,\omega)R_{ij}$, we obtain
\begin{equation}\label{ms:f2step1}
F_2(t)=\frac1Z\sum_{ij}
e^{-\beta(E_i+E_j)/2}e^{-S(E)}\abs{f(E,\omega)}^2\abs{R_{ij}}^2 e^{\ii\omega t}.
\end{equation}
Replacing the erratic factor $\abs{R_{ij}}^2$ by its statistical average $1$, and converting the sums into integrals with the density of states, we arrive at
\begin{equation}\label{ms:f2step2}
F_2(t)=\frac1Z\int \dd E_i\,\dd E_j\,
e^{S(E_i)+S(E_j)}e^{-\beta(E_i+E_j)/2}e^{-S(E)}
\abs{f(E,\omega)}^2 e^{\ii\omega t}.
\end{equation}
It is convenient to change variables from $(E_i,E_j)$ to $(E,\omega)$, with $E_i=E+\omega/2$ and $E_j=E-\omega/2$. The Jacobian is unity and $E_i+E_j=2E$. Expanding the entropy about $E$,
\begin{equation}\label{ms:f2step3}
S(E\!\pm\!\omega/2)=S(E)\pm\tfrac12 S'(E)\omega+\tfrac18 S''(E)\omega^2+\cdots,
\end{equation}
so that
\begin{equation}
S(E_i)+S(E_j)-S(E)=S(E)+\tfrac14 S''(E)\omega^2+O(\omega^4).
\end{equation}
Equation~\eqref{ms:f2step2} becomes
\begin{equation}\label{ms:f2step4}
F_2(t)=\frac1Z\int_E e^{S(E)-\beta E}\int_\omega
e^{S''(E)\omega^2/4}\,e^{\ii\omega t}\abs{f(E,\omega)}^2 .
\end{equation}
The integral over $E$ is dominated by the saddle point $S'(E)=\beta$, the usual thermodynamic relation between energy and temperature, and yields a factor of the partition function $Z$. The curvature is $S''(E)=-\beta^2/C$, with $C$ the heat capacity. Hence
\begin{equation}\label{ms:f2step5}
F_2(t)=\int_\omega e^{-\beta^2\omega^2/(4C)}\,e^{\ii\omega t}\abs{f(E,\omega)}^2
\xrightarrow[C\to\infty]{}\int_\omega e^{\ii\omega t}\abs{f(E,\omega)}^2 .
\end{equation}
The requirement that
\begin{equation}
\Tr(\rho A^2)=F_2(-\ii\beta/2)=\int_\omega e^{\beta\omega/2}\abs{f(E,\omega)}^2
\end{equation}
be finite fixes the decay of the envelope,
\begin{equation}\label{ms:fbound}
f(E,\omega)\sim e^{-\beta\abs{\omega}/4}
\qquad(\abs{\omega}\to\infty).
\end{equation}
Physically, Eq.~\eqref{ms:fbound} says that matrix elements connecting states separated by a large energy difference are exponentially suppressed with the thermal factor $e^{-\beta\abs{\omega}/4}$. This is the Boltzmann suppression that underlies the KMS relation and, as we shall see, the MSS bound.

The four-point function, equipped with $\rho^{1/4}$ regulators so that its analytic structure is manifest, is
\begin{equation}\label{ms:f4}
F_4(t_1,t_2,t_3)\coloneqq
\Tr\!\big[\rho^{1/4}A(t_1)\rho^{1/4}A(t_2)\rho^{1/4}A(t_3)\rho^{1/4}A(0)\big].
\end{equation}
Inserting four energy resolutions, and using $\rho_i^{1/4}\rho_j^{1/4}\rho_k^{1/4}\rho_l^{1/4}=e^{-\beta E}/Z$, we find
\begin{equation}\label{ms:f4step1}
F_4=\frac1Z\sum_{ijkl}e^{-\beta E}
e^{\ii(\omega_1t_1+\omega_2t_2+\omega_3t_3)}
A_{ij}A_{jk}A_{kl}A_{li}.
\end{equation}
 Following the pseudo-random-matrix analysis of \cite{FK}, the statistical average of the four erratic amplitudes is postulated to take the form
\begin{equation}\label{ms:R4}
\avg{R_{ij}R_{jk}R_{kl}R_{li}}
=\delta_{ik}+\delta_{jl}+e^{-S(E)}\,g(E,\omega_1,\omega_2,\omega_3).
\end{equation}
The first two terms are the factorized contractions. Whenever $i=k$ or $j=l$, the left-hand side reduces to a product of two absolute squares and averages to unity. The third term collects the genuine correlations between different erratic entries and defines the connected kernel $g$. 

Replacing sums by integrals, expanding the entropies to linear order about $E$, and performing the $E$-integral by Laplace's method, one finds the decomposition
\begin{equation}\label{ms:f4dec}
\begin{aligned}
F_4(t_1,t_2,t_3)
&=\underbrace{F_2(t_1\!-\!t_2\!+\!\ii\beta/4)F_2(t_3\!+\!\ii\beta/4)
+F_2(t_1\!-\!\ii\beta/4)F_2(t_3\!-\!t_2\!-\!\ii\beta/4)}_{\text{factorized}}\\
&\quad+\underbrace{F_{4C}(t_1,t_2,t_3)}_{\text{connected}},
\end{aligned}
\end{equation}
\begin{equation}\label{ms:f4c}
\begin{aligned}
F_{4C}(t_1,t_2,t_3)
&=\int_{\omega_1,\omega_2,\omega_3}
e^{\ii(\omega_1t_1+\omega_2t_2+\omega_3t_3)}
f(\omega_1)f(\omega_2)\\
&\quad\times f(\omega_3)f(-\omega_1\!-\!\omega_2\!-\!\omega_3)\,
g(\omega_1,\omega_2,\omega_3),
\end{aligned}
\end{equation}
where the $E$ dependence of the envelopes is suppressed. The imaginary-time shifts $\pm\ii\beta/4$ in the factorized terms are a direct consequence of the $\rho^{1/4}$ regulators. The physical meaning of the decomposition \eqref{ms:f4dec} is that the four-point function splits into a part that factorizes into products of two-point functions and a genuinely connected part that carries the scrambling dynamics.

Finiteness of
\begin{equation}
\Tr(\rho A^4)-2[\Tr(\rho A^2)]^2
=F_{4C}(-\tfrac{\ii\beta}{4},-\tfrac{\ii\beta}{2},-\tfrac{3\ii\beta}{4})
\end{equation}
now constrains the connected kernel. Convergence of the $\omega_3$ integral forces
\begin{equation}\label{ms:gbound}
g(E,\omega_1,\omega_2,\omega_3)\sim e^{-\beta\abs{\omega_3}/4}
\qquad(\abs{\omega_3}\to\infty).
\end{equation}
The OTOC is obtained by setting $t_1=t_3=t$ and $t_2=0$,
\begin{equation}\label{ms:foto}
F_{\mathrm{OTO}}(t)=2\,\mathrm{Re}\!\left[F_2\!\Big(t+\tfrac{\ii\beta}{4}\Big)^{2}\right]
+F_{4C}(t,0,t).
\end{equation}
For times large compared to the dissipation time $t_d$, the first term has decayed and the correlator is dominated by its connected part. The Fourier transform is taken with respect to the single time \(t\). The two insertions at \(t\) carry frequencies \(\omega_1\) and \(\omega_3\), so the transform enforces \(\omega=\omega_1+\omega_3\). The frequency \(\omega_2\) remains integrated because the other two insertions are at \(t=0\). Hence \(\omega_3=\omega-\omega_1\) and \(\omega_4=-\omega-\omega_2\). Its Fourier transform is, from Eq.~\eqref{ms:f4c},
\begin{equation}\label{ms:ftilde}
\widetilde F_{\mathrm{OTO}}(\omega)
=\int_{\omega_1,\omega_2}
f(\omega_1)f(\omega_2)f(\omega\!-\!\omega_1)f(-\omega\!-\!\omega_2)\,
g(\omega_1,\omega_2,\omega\!-\!\omega_1).
\end{equation}
If $g$ decays only in its closing argument, as in Eq.~\eqref{ms:gbound}, the integral in Eq.~\eqref{ms:ftilde} is dominated by $\omega_1=\omega$ and $\omega_2=0$ and falls as
\begin{equation}\label{ms:fallweak}
\widetilde F_{\mathrm{OTO}}(\omega)\lesssim e^{-\beta\abs{\omega}/2}
\qquad(\abs{\omega}\to\infty).
\end{equation}

If $g$ decays in all three arguments, the exponent improves. We shall use the stronger, uniform property
\begin{equation}\label{ms:Cg}
\abs{g(\omega_1,\omega_2,\omega_3)}
\le C\prod_{a=1}^{3}\big(1+\abs{\omega_a}\big)^{p_a}
e^{-\frac{\beta}{4}(\abs{\omega_1}+\abs{\omega_2}+\abs{\omega_3})}
\qquad(\text{for all }\omega_a\in\mathbb R),
\end{equation}
with constants \(C>0\) and \(p_a\ge0\), which we call the uniform multi-frequency decay property $\Cg$. Setting \(p_a=0\) gives the pure exponential form; the polynomial factors are included because the factorization lemma naturally produces them. The bound is required in every frequency region, including the mixed region.  Under $\Cg$, the same integral gives
\begin{equation}\label{ms:fall}
\widetilde F_{\mathrm{OTO}}(\omega)\lesssim e^{-3\beta\abs{\omega}/4}
\qquad(\abs{\omega}\to\infty).
\end{equation}

The distinction between Eqs.~\eqref{ms:fallweak} and \eqref{ms:fall} is essential, and it exposes a gap in the MS derivation. Convergence of the \(\omega_3\) integral at fixed \(\omega_1,\omega_2\) yields Eq.~\eqref{ms:gbound}; the MS paper then uses Eq.~\eqref{ms:fall} to obtain its strongest bound. For a single Hermitian operator, cyclic symmetry makes the one-argument bound valid in each argument separately, but it does not imply the sum in the exponent. Concretely, with only Eq.~\eqref{ms:gbound}, the region \(\omega_1\simeq\omega\), \(\omega_2\simeq0\) has \(\omega_3=\omega-\omega_1\simeq0\), and the four envelope factors cost only \(e^{-\beta\abs{\omega}/2}\), while \(g\) supplies no exponential suppression. Thus Eq.~\eqref{ms:gbound} yields Eq.~\eqref{ms:fallweak}, instead of Eq.~\eqref{ms:fall}. Obtaining the latter requires the joint bound \eqref{ms:Cg}, which is an additional hypothesis. 

The growth of the correlator is captured by a time-reversal-symmetric model involving the scrambling time $t_s$ and the rate $\lambda$,
\begin{equation}\label{ms:model}
F_{\mathrm{OTO}}(t)=N\,G\big(z(t)\big)\,G\big(z(-t)\big),
\qquad
z(t)=e^{\lambda(t-t_s)},
\qquad
G(z)=(1+z)^{-\eta},
\end{equation}
where the normalization is
\begin{equation}
N=\Tr[(\rho^{1/4}A)^4]-2(\Tr\rho^{3/4}A\rho^{1/4}A)^2.
\end{equation}
The product form is an interpolation rather than a consequence of ETH. A single factor $G(z(t))$ has the desired early-time expansion $G(z(t))\simeq1-\eta e^{\lambda(t-t_s)}$ but is not invariant under $t\to-t$, whereas the regulated OTOC is. Multiplying by $G(z(-t))$ restores the symmetry. For $\lambda t_s\gg1$ and $\abs{t}\ll t_s$ one factor is close to unity, so the product reproduces the exponential growth on either side of the plateau. The parameter $\eta$ affects only the power-law prefactor, while the branch point at $z=-1$ fixes the exponential frequency decay.
The Fourier transform of $G(z(t))$ is (cf. Appendix~\ref{AppA})
\begin{equation}\label{ms:Gtilde}
\widetilde G(\omega)=\frac{e^{-\ii\omega t_s}\,
\Gamma(\eta+\ii\omega/\lambda)\,\Gamma(-\ii\omega/\lambda)}{2\pi\lambda\,\Gamma(\eta)}\,
K(\omega),
\end{equation}
with $K(\omega)=1$ for the naive model and
\begin{equation}\label{ms:K}
K(\omega)=\frac{\Gamma(\eta+\ii\omega/\lambda)}{\Gamma(\eta)}
\end{equation}
for the conformal kernel encountered in the AdS$_2$ computation of \cite{MSY}. By Stirling's formula, $\abs{\Gamma(\ii x)}\sim e^{-\pi\abs{x}/2}$, the correlator behaves as
\begin{equation}\label{ms:modeldecay}
\widetilde F_{\mathrm{OTO}}(\omega)\sim e^{-c_m\pi\abs{\omega}/\lambda},
\end{equation}
with $c_m=1$ for the naive model and $c_m=3/2$ for the conformal kernel. Demanding that this decay be at least as fast as the ETH result \eqref{ms:fall} gives
\begin{equation}\label{ms:finalbound}
\lambda\le \frac{4\pi}{3\beta}\quad(\text{naive}),
\qquad
\lambda\le \frac{2\pi}{\beta}\quad(\text{conformal}).
\end{equation}
The stronger of the two, $\lambda\le 2\pi/\beta$, is the MSS bound. The naive model, which has sometimes been used as a phenomenological approximation, is inconsistent with ETH at $\lambda=2\pi/\beta$. This observation was already emphasized in Ref.~\cite{MS}. If only the weaker decay \eqref{ms:fallweak} is available, the corresponding bounds are $\lambda\le 2\pi/\beta$ for the naive model and $\lambda\le 3\pi/\beta$ for the conformal kernel. The conformal bound is then weaker than the naive one, which shows that $\Cg$ is essential for the MSS result.

The frequency-to-growth conversion is a Paley--Wiener argument (Appendix~\ref{AppA}): if \(F_*\) is analytic in a strip of half-width \(\rho\) and obeys the weighted decay of item~2 below on every smaller closed substrip, then
\[
\abs{\widetilde F_*(\omega)}\lesssim e^{-\rho'\abs{\omega}}
\qquad(\rho'<\rho);
\]
if \(\rho\) is maximal, the exponential rate is exactly \(-\rho\). The analysis below uses only the  analytic-strip and growth conditions, instead of the explicit form of \(G(z)\).

Let \(F_*\) be the normalized connected OTOT profile whose Fourier transform enters the high-frequency bound. Its time-independent plateau is omitted from this transform because it contributes only at \(\omega=0\). The product model is one representative of the following class.

\begin{assumption}[Effective analytic strip and local growth]\label{ass:ototstrip}
There exist constants \(a>0\), \(\gamma>0\), \(t_s\), and \(\lambda_{\mathrm{OT}}>0\) such that:
\begin{enumerate}
\item in the scrambling window \(t_d\ll t\ll t_s\),
\[
1-F_*(t)=\gamma\,e^{\lambda_{\mathrm{OT}}(t-t_s)}\bigl(1+o(1)\bigr);
\]
\item \(F_*\) is analytic in \(\abs{\operatorname{Im}t}<a/\lambda_{\mathrm{OT}}\), and on every closed substrip \(\abs{\operatorname{Im}t}\le\sigma<a/\lambda_{\mathrm{OT}}\) there are \(C_\sigma>0\) and \(q>1\) such that
\[
\abs{F_*(t)}\le C_\sigma\bigl(1+\abs{\operatorname{Re}t}\bigr)^{-q};
\]
\item the width is sharp: \(F_*\) satisfies item~2 for no half-width larger than \(a/\lambda_{\mathrm{OT}}\).
\end{enumerate}
\end{assumption}

The naive product profile satisfies items 1--3 with \(a=\pi\), \(\gamma=\eta\), and \(\lambda_{\mathrm{OT}}=\lambda\). For the conformal profile, Eq.~\eqref{ms:Gtilde} includes \(K(\omega)\) in both factors of the product, which adds \(\pi/(2\lambda)\) to the factor width and gives \(a=3\pi/2\).The resulting bounds depend on the profile only through \(a\). Neither the growth nor the analyticity condition follows from ETH. 

\subsection{The out-of-time-order tensor}\label{S2:OTOT}

We now collect the properties of the OTOT \cite{Zonnios} that will be needed. The OTOT $\UO_t$ of Eq.~\eqref{intro:choi} is a density matrix, satisfying $\UO_t\ge0$, ${\UO_t}^\dagger=\UO_t$, and $\tr\UO_t=1$. Its correlations are quantified by the quantum mutual information \cite{NielsenChuang}
\begin{equation}\label{otot:qmi}
I(x{:}y)=S(x)+S(y)-S(xy),
\qquad
S(xy)=-\tr[\Upsilon_{xy}\ln\Upsilon_{xy}],
\end{equation}
and its conditional generalization
\begin{equation}\label{otot:cqmi}
I(x{:}y|z)=S(xz)+S(yz)-S(z)-S(xyz).
\end{equation}
Entropic quantities of this type also diagnose scrambling in quantum channels \cite{Hosur}. The physical interpretation of these quantities, as spelled out in Ref.~\cite{Zonnios}, is as follows. The QMI $I(a_i{:}b_o)$ measures the capacity of the forward channel to transmit the preparation of the probe to the perturbed output, and $I(b_i{:}c_o)$ measures the corresponding backward capacity. In a chaotic system both are strongly degraded by scrambling and become small. The conditional mutual informations $I(a_i{:}c_o|B)$ and $I(a_ib_o{:}b_ic_o)$ quantify the correlations that the forward and backward channels retain with one another. These are the non-Markovian correlations, and a process is Markovian if and only if they vanish \cite{Pollock,MilzModi}. A convenient scalar diagnostic of the sensitivity to the butterfly operation is the ratio
\begin{equation}\label{otot:Delta}
\Delta=\frac{\min_B I(a_i{:}c_o|B)}{\max_B I(a_i{:}c_o|B)} ,
\end{equation}
whose decay as a function of circuit depth or time is a signature of chaos.

For a spin-$\tfrac12$ probe subject to the unitary perturbation
\begin{equation}
B[\rho]=e^{-\ii\phi\sigma_z}\rho\,e^{\ii\phi\sigma_z},
\end{equation}
and for an initially uncorrelated system--probe state, the conditional Choi state takes the explicit form \cite{Zonnios},
\begin{equation}\label{otot:choiB}
\begin{aligned}
\Upsilon^{a_ic_o|B}_t
&=\cos^2\!\phi\,\psi^+ +\sin^2\!\phi\,\tr_S\!\big[Z_t\,\psi^+\!\otimes\rho_S\,Z_t^\dagger\big]\\
&\quad+\ii\cos\phi\sin\phi\,\tr_S\!\big[Z_t\,\psi^+\!\otimes\rho_S-\psi^+\!\otimes\rho_S\,Z_t^\dagger\big],
\end{aligned}
\end{equation}
where $Z_t=U_t(\sigma_z\otimes\mathbb{I})U_t^\dagger$ and $\psi^+=\ket{\psi^+}\!\bra{\psi^+}$ is the Bell state shared by the probe and an ancillary qubit. At the special value $\phi=\pi/2$ the trivial correlations are removed, and the state reduces to the purely non-Markovian part
\begin{equation}\label{otot:choiB2}
\Upsilon^{a_ic_o|B}_t=\tr_S\!\big[Z_t\,\psi^+\!\otimes\rho_S\,Z_t^\dagger\big].
\end{equation}
This is a normalized state on the $2\times2$ input and output spaces of the probe. The conditional mutual information $I(a_i{:}c_o|B)$ is the QMI of this state. At $\phi=0$ the state is pure and the QMI equals $2\ln2$. Consequently $\Delta$ can be written as
\begin{equation}\label{otot:Deltaphi}
\Delta=\frac{I(a_i{:}c_o|B)_{\phi=\pi/2}}{2\ln2}.
\end{equation}
It is this state whose correlations we connect to the ETH kernel $g$.

\section{Cumulant structure of the fourth-order ETH average}\label{S3}

With the preliminaries in place we now turn to the central technical question: How does the OTOT decompose when its constituents are expanded in the energy eigenbasis? The answer is phrased in terms of the operator-resolved fourth-order average of the erratic ETH amplitudes. The resulting cumulant expansion reveals the dictionary between the connected kernel $g$ and the leading non-Markovian part of the OTOT.

Consider four operators $O_1,\dots,O_4$, which may or may not coincide, inserted on a single thermal cycle with $\rho^{1/4}$ regulators,
\begin{equation}\label{k:f4gen}
F_4^{t_1t_2t_3t_4}
=\Tr\!\big[\rho^{1/4}O_1(t_1)\rho^{1/4}O_2(t_2)\rho^{1/4}O_3(t_3)\rho^{1/4}O_4(0)\big].
\end{equation}
Inserting four energy resolutions and writing
\begin{equation}
(O_a)_{ij}=e^{-S(E)/2}f_a(E,\omega_a)R^{(t_a)}_{ij},
\end{equation}
again with the diagonal part removed, the four operators are contracted along a single cyclic index chain,
\begin{equation}\label{k:chain}
F_4^{t_1t_2t_3t_4}
=\frac1Z\sum_{ijkl}e^{-\beta E}e^{\ii(\omega_1t_1+\omega_2t_2+\omega_3t_3)}
\,(O_1)_{ij}(O_2)_{jk}(O_3)_{kl}(O_4)_{li}.
\end{equation}
The four legs carry edge labels $\ell_1=(i,j)$, $\ell_2=(j,k)$, $\ell_3=(k,l)$, $\ell_4=(l,i)$ and operator types $t_a$. The cyclic structure of Eq.~\eqref{k:chain} is the key technical feature. Because the index chain closes, the fourth-order average has a definite pairing combinatorics, which we now analyze.

\subsection{The fourth-order cumulant}\label{S3:cumulant}

The entire statistical content of Eq.~\eqref{k:chain} resides in the fourth-order average
\begin{equation}\label{k:R4}
\mathcal{R}\coloneqq\avg{R^{(t_1)}_{ij}R^{(t_2)}_{jk}R^{(t_3)}_{kl}R^{(t_4)}_{li}} .
\end{equation}
We do not assume that the erratic amplitudes are Gaussian. Instead we use the second moments \eqref{not:gUE} and \eqref{not:gOE} and decompose the fourth moment into Wick contractions plus a connected cumulant. For Gaussian GUE amplitudes the cumulant vanishes. The ETH ansatz of MS allows a nonzero cumulant, and this is what $g$ represents for GUE. For GOE, $g$ also absorbs a contact term, as discussed below. The following lemma is the operator-resolved version of the MS decomposition.

\begin{lemma}[Cumulant structure under operator-diagonal second moments]\label{lem:kappa}
With the operator-diagonal second moments \eqref{ass:opdiag} and the single-operator moments \eqref{not:gUE} or \eqref{not:gOE}, and keeping all terms through order $e^{-S}$, the fourth-order average \eqref{k:R4} is
\begin{equation}\label{k:master}
\mathcal{R}
=[t_1{=}t_2][t_3{=}t_4]\,\delta_{ik}
+[t_1{=}t_4][t_2{=}t_3]\,\delta_{jl}
+e^{-S}g_{t_1t_2t_3t_4}+O(e^{-2S}),
\end{equation}
where $[\,\cdot\,]$ denotes the indicator that the two operator types coincide.
\end{lemma}

\begin{proof}
We use the Wick decomposition of the fourth moment. A contraction of $R^{(t_a)}$ with $R^{(t_b)}$ is nonzero only when the two operator types coincide, which produces the indicator $[t_a=t_b]$. For GUE statistics the only nonzero second moment of two amplitudes without conjugation is
\begin{equation}\label{k:guepair}
\avg{R^{(t_a)}_{ab}R^{(t_b)}_{cd}}
=\WickTwoGUE
=\delta_{t_at_b}\,\delta_{ad}\delta_{bc}.
\end{equation}
Graphically, each $R^{(t)}_{ab}$ is a directed edge $a\to b$. A dotted line joins the two operators with the same type $t_a=t_b$. A dashed line identifies the corresponding index endpoints. The same convention is used in the four-point diagrams below. For GOE statistics there is the additional contraction
\begin{equation}\label{k:goepair}
\avg{R^{(t_a)}_{ab}R^{(t_b)}_{cd}}
=\WickTwoGOE+\WickTwoGUE
=\delta_{t_at_b}\big(\delta_{ac}\delta_{bd}
+\delta_{ad}\delta_{bc}\big).
\end{equation}
The three Wick pairings of the four legs are $(12)(34)$, $(14)(23)$, and $(13)(24)$. In the equations below, each arrow points from the first index of the operator to the second, so the four arrows close the cyclic chain $i\to j\to k\to l\to i$.

For the first pairing $(12)(34)$, Eq.~\eqref{k:guepair} gives
\begin{equation}\label{k:P1a}
\avg{R^{(t_1)}_{ij}R^{(t_2)}_{jk}}
=\delta_{t_1t_2}\,\delta_{ik},
\qquad
\avg{R^{(t_3)}_{kl}R^{(t_4)}_{li}}
=\delta_{t_3t_4}\,\delta_{ki}.
\end{equation}
Since $\delta_{ki}=\delta_{ik}$, the product is
\begin{equation}\label{k:P1}
\mathcal R_{(12)(34)}
=\WickA
=[t_1{=}t_2][t_3{=}t_4]\,\delta_{ik}.
\end{equation}
For the second pairing $(14)(23)$,
\begin{equation}\label{k:P2a}
\avg{R^{(t_1)}_{ij}R^{(t_4)}_{li}}
=\delta_{t_1t_4}\,\delta_{jl},
\qquad
\avg{R^{(t_2)}_{jk}R^{(t_3)}_{kl}}
=\delta_{t_2t_3}\,\delta_{jl},
\end{equation}
and therefore
\begin{equation}\label{k:P2}
\mathcal R_{(14)(23)}
=\WickB
=[t_1{=}t_4][t_2{=}t_3]\,\delta_{jl}.
\end{equation}
For the third pairing $(13)(24)$,
\begin{equation}\label{k:P3a}
\avg{R^{(t_1)}_{ij}R^{(t_3)}_{kl}}
=\delta_{t_1t_3}\,\delta_{il}\delta_{jk},
\qquad
\avg{R^{(t_2)}_{jk}R^{(t_4)}_{li}}
=\delta_{t_2t_4}\,\delta_{ji}\delta_{kl}.
\end{equation}
The product contains
\begin{equation}\label{k:P3}
\delta_{il}\delta_{jk}\delta_{ji}\delta_{kl}.
\end{equation}
The delta functions force $j=i$, then $k=i$, then $l=i$, so Eq.~\eqref{k:P3} reduces to $\delta_{ijkl}\equiv\delta_{ij}\delta_{ik}\delta_{il}$, the all-equal symbol that is one when $i=j=k=l$ and zero otherwise. Thus
\begin{equation}\label{k:P3b}
\mathcal R_{(13)(24)}
=\WickC
=[t_1{=}t_3][t_2{=}t_4]\,\delta_{ijkl}.
\end{equation}

It remains to organize the terms by their size. Let \(n_f\) be the number of independent index sums after all contractions, equivalently the number of equivalence classes of the indices. Each independent identification removes one sum. Two contractions that impose the same identification do not remove two. In the three square diagrams above, the number $r$ of dashed lines, gives \(n_f=4-r\). A term with \(n_f\) independent sums and \(p\) explicit factors \(e^{-S}\) contributes at order
\begin{equation}\label{k:power}
e^{(n_f-3-p)S},
\end{equation}
where the factor $e^{-3S}$ comes from the four ETH amplitudes, $e^{-2S}$, and the partition function $Z\sim e^{S}$. The two leading pairings in Eqs.~\eqref{k:P1} and~\eqref{k:P2} have $n_f=3$. For $(12)(34)$, both factor contractions give $i=k$, so the classes are $\{i,k\}$, $\{j\}$, and $\{l\}$. For $(14)(23)$, both give $j=l$, so the classes are $\{i\}$, $\{j,l\}$, and $\{k\}$. The crossed pairing in Eq.~\eqref{k:P3b} forces $i=j=k=l$, hence $n_f=1$, and is $O(e^{-2S})$. It is a contact term supported on $i=j=k=l$ and is collected in the remainder. The term $e^{-S}g_{t_1t_2t_3t_4}$ has no contraction, hence $n_f=4$ and $p=1$, and is $O(1)$. It belongs to the leading connected contribution even though it is order $e^{-S}$ in $\mathcal R$.

For GOE statistics, Eq.~\eqref{k:goepair} adds to the crossed pairing a term
\begin{equation}\label{k:goecross}
\WickGOE
=[t_1{=}t_3][t_2{=}t_4]\,\delta_{ik}\delta_{jl}.
\end{equation}
The diagram has two dashed lines, \(i=k\) and \(j=l\), hence \(r=2\) and \(n_f=2\) with $p=0$, and is $O(e^{-S})$ in the four-point function. It is a disconnected contact term and is absorbed into the definition of $g_{t_1t_2t_3t_4}$ together with the connected cumulant. The term $e^{-S}g$ itself is $O(1)$ and is the leading connected contribution. At coincident indices $g$ is understood as a distribution that may contain contact terms. Away from coincident indices it is the smooth connected kernel. The remaining GOE contractions are either of the same contact type or more suppressed. For GUE, $g$ is the connected four-point cumulant. Contributions of order $e^{-2S}$ in the four-point function are collected in the remainder.

This establishes Eq.~\eqref{k:master}.
\end{proof}

\begin{corollary}[Reduction to MS]\label{cor:MS}
For a single Hermitian observable, $t_1=\dots=t_4=A$. All indicators equal unity, and Eq.~\eqref{k:master} becomes
\begin{equation}
\mathcal{R}=\delta_{ik}+\delta_{jl}+e^{-S}g+O(e^{-2S}),
\end{equation}
which is precisely the MS relation \eqref{ms:R4}.
\end{corollary}
 This confirms that the operator-resolved formula is a strict generalization.

For the OTOC configuration $t=(W,V,W^\dagger,V^\dagger)$ the index chain is
\begin{equation}\label{cor:chain}
R^{(W)}_{ij}\,R^{(V)}_{jk}\,R^{(W)*}_{lk}\,R^{(V)*}_{il},
\end{equation}
where the conjugated legs carry $R^{(W)*}_{lk}=(R^{(W)}_{lk})^*$ and $R^{(V)*}_{il}=(R^{(V)}_{il})^*$. If the ETH amplitudes of $W$ and $V$ are statistically independent, the pairings $(12)(34)$ and $(14)(23)$ vanish because they would pair $W$ with $V$. The only nonzero Wick pairing is the crossed pairing $(13)(24)$, which pairs $W$ with $W^\dagger$ and $V$ with $V^\dagger$. Using Eq.~\eqref{not:gUE} and Eq. \eqref{k:P3b},
\begin{equation}\label{cor:P2}
\mathcal R
=\avg{R^{(W)}_{ij}R^{(W)*}_{lk}}\,
\avg{R^{(V)}_{jk}R^{(V)*}_{il}}
=\delta_{il}\delta_{jk}\,\delta_{ji}\delta_{kl}
=\delta_{ijkl},
\end{equation}
which forces all four energy labels to coincide.  After the $e^{-2S}$ ETH prefactor and the $1/Z$ factor it is
\begin{equation}\label{cor:order}
F_4^{(\mathrm{fac})}\sim\frac1Z\int\!\dd E\,e^{S(E)-\beta E}\,e^{-2S}
=O\!\big(e^{-2S}\big),
\end{equation}
which is exponentially small in the thermodynamic limit. For GUE amplitudes this is the only factorized remnant. For real GOE amplitudes, the crossed contraction contains an additional contraction $\delta_{ik}\delta_{jl}$, which is a factorized term of order $e^{-S}$. It is still a product of two-point functions and does not affect the connected kernel. Consequently the $\rho^{1/4}$-regulated two-operator OTOC has no order-one factorized part. Its disconnected piece, which is order one in the single-$\rho$ formulation, is reduced to at most order $e^{-S}$ by the regulator dressing. The order-one connected four-point content is carried by the kernel $g$.
\subsection{Operator cross-covariances}\label{S3:cross}
The vanishing of the pairings $(12)(34)$ and $(14)(23)$ uses the operator-diagonal assumption \eqref{ass:opdiag}. If $W=V$, or if the two operators have nonzero cross-covariances, additional Wick terms appear, which are still products of two-point functions and do not involve the connected four-point kernel, but  not controlled by $g$ or by $\Cg$. The statement that the order-one scrambling content is carried by $g$ refers to the connected four-point contribution, not to every term in the full correlator. 

 To see what is lost when this assumption is dropped, define the operator- and index-resolved cross-covariances
\begin{equation}\label{cross:C}
C^{ab}_{ij,kl}\coloneqq
\avg{R^{(t_a)}_{ij}R^{(t_b)}_{kl}},\quad
C^{ab}_{ij,kl}=C^{ba}_{kl,ij}.
\end{equation}
For zero-mean amplitudes the general fourth-order cumulant decomposition reads
\begin{equation}\label{cross:four}
\avg{R_1R_2R_3R_4}
=C_{12}C_{34}+C_{13}C_{24}+C_{14}C_{23}+\kappa_{1234},
\end{equation}
where the operator labels and the index contractions along the cyclic chain of Eq.~\eqref{k:chain} are kept, and \(\kappa_{1234}\) is the fourth-order cumulant. 
The operator-diagonal formula \eqref{k:master} is the special case in which \(C^{ab}\) is nonvanishing only for \(t_a=t_b\) and the index contractions reduce to those of Lemma~\ref{lem:kappa}. 

Without \eqref{ass:opdiag}, the pairings $(12)(34)$ and $(14)(23)$ in the OTOC reduction are products of two cross-covariances, \(C^{WV}C^{W^\dagger V^\dagger}\) and \(C^{WV^\dagger}C^{VW^\dagger}\), respectively, and need not vanish. They are products of two-point functions and do not enter \(\kappa\). However, they are not controlled by \(g\) or by \(\Cg\), and they can contribute to the OTOT observables. The relation between the connected OTOT content and the cumulant \(g\) in Proposition~\ref{prop:dict} therefore applies to the operator-diagonal class. A fully general operator-resolved OTOT theorem would have to include the cross-covariances in the frequency budget or assume their own decay. 
The power counting below gives the algebraic criterion for when the cross-pairings are leading. For dense smooth covariances, positivity forces them to be subleading. 

\begin{lemma}[Cross-covariance power counting]\label{lem:crossscaling}
Let the smooth, non-delta part of a cross-covariance between distinct operator species scale as
\begin{equation}\label{cross:scaling}
C^{ab}_{ij,kl}=e^{-\alpha_{ab}S}c^{ab}_{ij,kl},
\end{equation}
with smooth \(c^{ab}_{ij,kl}\) and \(\alpha_{ab}\ge0\). Consider the OTOC reduction with legs \(W,V,W^\dagger,V^\dagger\). The two cross pairings in the fourth-order average contribute to the regulated four-point function \(F_4\) at orders
\begin{equation}\label{cross:orders}
e^{(1-\alpha_{WV}-\alpha_{W^\dagger V^\dagger})S}
\qquad\text{and}\qquad
e^{(1-\alpha_{WV^\dagger}-\alpha_{VW^\dagger})S},
\end{equation}
respectively. The connected cumulant \(e^{-S}g_{WVW^\dagger V^\dagger}\) contributes at order \(O(1)\). The crossed same-operator contraction \((13)(24)\) contributes at most \(O(e^{-S})\) for GOE amplitudes and \(O(e^{-2S})\) for GUE amplitudes.
\end{lemma}

\begin{proof}
For the OTOC word \((W,V,W^\dagger,V^\dagger)\), the general fourth-moment decomposition \eqref{cross:four} is
\[
\mathcal R=
\underbrace{C^{WV}C^{W^\dagger V^\dagger}}_{(12)(34)}
+\underbrace{C^{WV^\dagger}C^{VW^\dagger}}_{(14)(23)}
+\underbrace{C^{WW^\dagger}C^{VV^\dagger}}_{(13)(24)}
+\kappa_{WVW^\dagger V^\dagger},
\]
with all index contractions inherited from Eq.~\eqref{k:chain}. A term in this decomposition with \(p\) explicit factors \(e^{-S}\) and \(n_f\) independent index sums contributes to \(F_4\) at order
\begin{equation}\label{cross:masterpower}
e^{-3S}\,e^{n_fS}\,e^{-pS}=e^{(n_f-p-3)S}.
\end{equation}
The cumulant term is \(\kappa_{WVW^\dagger V^\dagger}=e^{-S}g_{WVW^\dagger V^\dagger}\), so \(p=1\). Its smooth part imposes no index identification and has \(n_f=4\); Eq.~\eqref{cross:masterpower} therefore gives \(e^0=O(1)\).

For a smooth cross-covariance \(C^{ab}=e^{-\alpha_{ab}S}c^{ab}\), there is no delta-function identification, so all four indices remain independen, \(n_f=4\). Thus the first term above, with \(p=\alpha_{WV}+\alpha_{W^\dagger V^\dagger}\), contributes at order \(e^{(1-\alpha_{WV}-\alpha_{W^\dagger V^\dagger})S}\), and the second term, with \(p=\alpha_{WV^\dagger}+\alpha_{VW^\dagger}\), gives the second order in Eq.~\eqref{cross:orders}.
 The crossed same-operator contraction contributes at most \(O(e^{-S})\) for GOE and \(O(e^{-2S})\) for GUE, as in Eqs.~\eqref{cor:P2} and \eqref{cor:order}.
\end{proof}

\begin{proposition}[Positivity constraint on dense smooth cross-covariances]\label{prop:crosspositivity}
Let \(C^{aa}\) and \(C^{bb}\) be same-species covariance operators with \(O(1)\) operator norm. Suppose that a cross-covariance is dense and smooth,
\begin{equation}\label{cross:positivityscaling}
C^{ab}_{ij,kl}=e^{-\alpha_{ab}S}c^{ab}_{ij,kl},
\end{equation}
where \(c^{ab}\) has \(O(1)\) entries on the \(D^2\) matrix-pair indices, \(D=N^2\asymp e^{2S}\). Positivity of the joint covariance of the two species then forces
\begin{equation}\label{cross:positivitybound}
\alpha_{ab}\ge1.
\end{equation}
Consequently, the cross pairings in Eq.~\eqref{cross:orders} are at most \(O(e^{-S})\) relative to the connected-kernel contribution and cannot be leading. In particular, a dense smooth positive realization of the formal threshold \(\alpha_{WV}=\alpha_{W^\dagger V^\dagger}=1/2\) is impossible.
\end{proposition}
\begin{proof}
See Appendix \ref{P3.4}.
\end{proof}

For dense smooth positive covariances, positivity enforces \(\alpha_{ab}\ge1\), so the algebraic threshold in Eq.~\eqref{cross:orders} is unattainable. Any cross-covariance with \(\alpha<1\) must have sparse or low-rank support, which changes the number of independent index sums and requires a separate power count in place of \(e^{(1-\Sigma)S}\). The generalized kernel below is therefore defined conditionally, as a primitive kernel.

\begin{definition}[Generalized leading kernel]\label{def:generalizedG}
The operator-diagonal formula is the special case of Lemma~\ref{lem:crossscaling} where the cross-covariances vanish or both exponent sums in Eq.~\eqref{cross:orders} exceed one. If either sum is below one, the corresponding cross term dominates \(g\). At the formal threshold, the smooth OTOC content is organized by
\begin{equation}\label{cross:G}
\mathcal R=\mathcal R_{\mathrm{delta}}+e^{-S}\mathcal G_{WV}+o(e^{-S}),
\end{equation}
where \(\mathcal R\) is the four-point average \eqref{k:R4}, \(\mathcal R_{\mathrm{delta}}\) collects the same-operator delta contractions, and \(\mathcal G_{WV}\) contains \(g_{WVW^\dagger V^\dagger}\) together with the threshold cross pairings. The remainder \(o(e^{-S})\) holds in the uniform weighted sense. \(\mathcal G_{WV}\) is a primitive smooth channel and need not be a connected cumulant.
\end{definition}

For dense smooth positive covariances, Proposition~\ref{prop:crosspositivity} shows that the threshold regime is not realized and \(\mathcal G_{WV}\) reduces to \(g_{WVW^\dagger V^\dagger}\) at leading order. The operator-diagonal case is thus recovered whenever the cross-covariances vanish or are uniformly subthreshold. The frequency-budget and rate arguments are linear in the smooth channel. 

\subsection{From the cumulant expansion to the OTOT}\label{S3:dictionary}
We are now ready to translate Eq.~\eqref{k:master} into a statement about the OTOT. The OTOT contraction \eqref{intro:choi} expresses the trilinear response as a sum of four-point functions $F_4^{t_1t_2t_3t_4}$, where the four leg operators are built from $A$, $B$, and $C$. For the OTOC reduction, the preparation $A$ and the measurement $C$ supply the $V$ legs, while the perturbation $B$ supplies the $W$ legs. Comparing with Lemma~\ref{lem:kappa}, we obtain the following statement.

\begin{proposition}[Leading connected content of the OTOC reduction]\label{prop:dict}
Consider the OTOC reduction of the OTOT, in which the four legs are $W,V,W^\dagger,V^\dagger$ and the ETH amplitudes of $W$ and $V$ obey the operator-diagonal second moments \eqref{ass:opdiag}. Then the Choi state decomposes as
\begin{equation}\label{prop:decomp}
\UO_t={\UO_t}^{\mathrm{fac}}+{\UO_t}^{\mathrm{conn}}+O(e^{-2S}),
\end{equation}
where ${\UO_t}^{\mathrm{fac}}$ is fixed by the two-point functions and ${\UO_t}^{\mathrm{conn}}$ is linear in the connected kernel $g_{WVW^\dagger V^\dagger}$. The conditional mutual information difference
\begin{equation}\label{prop:identity}
\delta I\coloneqq I(a_i{:}c_o|B)-I(a_i{:}c_o|B)\big|_{g=0}
\end{equation}
is linear in $g_{WVW^\dagger V^\dagger}$ at leading order in $e^{-S}$ and in the connected amplitude.
\end{proposition}

\begin{proof}
Label the four legs by $1=W$, $2=V$, $3=W^\dagger$, and $4=V^\dagger$. A Wick contraction is allowed only when the two legs carry the same operator or a conjugate pair. There are three complete pairings.

The pairing $(12)(34)$ contracts $W$ with $V$ and $W^\dagger$ with $V^\dagger$. It would require the cross-correlation $\avg{R^{(W)}R^{(V)}}$, which vanishes under \eqref{ass:opdiag}. The pairing $(14)(23)$ similarly contracts $W$ with $V^\dagger$ and $V$ with $W^\dagger$, and also vanishes.

The only nonzero pairing is $(13)(24)$. It contracts $W$ with $W^\dagger$ and $V$ with $V^\dagger$. This is the crossed diagram of Eq.~\eqref{k:P3b}. The dotted lines join legs 1 and 3 and legs 2 and 4. The dashed lines are $i=j$, $i=k$, and $i=l$, so all four indices are identified. The resulting term is the contact term $\delta_{ijkl}$ in Eq.~\eqref{cor:P2}. After the $e^{-2S}$ ETH prefactor and the $1/Z$ factor it is $O(e^{-2S})$ for GUE amplitudes and $O(e^{-S})$ for GOE amplitudes. It is therefore subleading and does not contribute to the connected part at order one.

The remaining order-one contribution is not a Wick pairing. It is the connected four-point kernel $g_{WVW^\dagger V^\dagger}$, which carries the four external legs $1=W$, $2=V$, $3=W^\dagger$, and $4=V^\dagger$. Its weight in the four-point average is $e^{-S}g$, and after the four energy sums it is $O(1)$.

Equivalently, write the four-point function as \(F_4=F_4^{\mathrm{fac}}+F_4^{\mathrm{conn}}\). The square diagram belongs to \(F_4^{\mathrm{fac}}\), while \(F_4^{\mathrm{conn}}=e^{-S}g+\cdots\) is the connected term. The Choi map is linear in \(F_4\), so it maps the connected four-point term to the connected Choi-state term.  The connected part of the Choi state is linear in \(g\),
\begin{equation}\label{prop:diagram}
{\UO_t}^{\mathrm{conn}}
=c\,g_{WVW^\dagger V^\dagger}+O(g^2,g e^{-S}),
\end{equation}
where $c$ is the contraction coefficient. The conditional mutual information is a smooth function of the Choi state. Expanding it about the factorized state gives
\begin{equation}\label{prop:CMIgraph}
I=I_{\mathrm{fac}}
+\alpha\,g_{WVW^\dagger V^\dagger}
+O(g^2,g e^{-S}),
\end{equation}
where $\alpha$ is a constant. The $g^2$ term comes from two connected kernels, and the $g e^{-S}$ term comes from one connected kernel and one contact term. Both are subleading in the regime where the connected amplitude is small. This proves the proposition.
\end{proof}

Proposition~\ref{prop:dict} shows that the function $g$, which MS had to postulate on the basis of a random-matrix ansatz, is the quantity that the OTOT measures through its conditional mutual information at leading order. In other words, the non-Markovianity of the out-of-time-order process is the operational face of the connected ETH kernel. The qualification at leading order is important. The OTOT does not provide an exact linear measurement of $g$, because the entropic witnesses are nonlinear. What it provides is a channel through which the connected kernel enters the measurable correlations.

For a general choice of \(A\), \(B\), and \(C\), let \(\{\mathcal O_\mu\}\) be a basis of the leg-operator space generated by the three superoperators and write
\begin{equation}
O_a=\sum_{\mu_a} c_{a\mu_a}\mathcal O_{\mu_a},
\qquad a=1,\dots,4,
\end{equation}
with energy arguments suppressed. The connected four-point kernel is then a tensor \(g_{\mu_1\mu_2\mu_3\mu_4}\). The OTOT contraction is linear in this tensor, so
\begin{equation}\label{prop:general}
{\UO_t}^{\mathrm{conn}}[A,B,C]
=\sum_{\mu_1\mu_2\mu_3\mu_4}
\mathcal C_t^{\mu_1\mu_2\mu_3\mu_4}[A,B,C]\,
g_{\mu_1\mu_2\mu_3\mu_4}
+O(g^2,g e^{-S}),
\end{equation}
where \(\mathcal C_t^{\mu_1\mu_2\mu_3\mu_4}[A,B,C]\) are the Choi-state-valued channel coefficients of the linear OTOT contraction. Different multi-indices are different channels. The OTOC reduction of Proposition~\ref{prop:dict} is the single channel containing \(g_{WVW^\dagger V^\dagger}\). This is the precise sense in which the MS kernel is promoted to an operational object.

The OTOC reduction of Proposition~\ref{prop:dict} uses the single thermal state of the OTOT. By contrast, the MS bound is formulated for the regulated four-point function
\begin{equation}\label{reg:def}
F_4^{\mathrm{reg}}(t)\coloneqq
\Tr\!\Big[\rho^{1/4}W(t)\rho^{1/4}V\rho^{1/4}W^\dagger(t)\rho^{1/4}V^\dagger\Big].
\end{equation}
It reduces to Eq.~\eqref{ms:f4} when all four legs equal \(A\). The two correlators differ in the placement of the thermal factors, so their factorized parts differ and the full objects are not equal. They share the connected kernel \(g_{WVW^\dagger V^\dagger}\). A regulator-independent statement about the full correlator, or a regulated version of the full OTOT, is not claimed here.

\section{High-frequency tails and the multi-frequency condition}\label{S5}

We now come to the frequency analysis, which is where the bound is generated. Here, \(\omega\) denotes the energy difference \(E_i-E_j\), which is the angular frequency conjugate to time in units \(\hbar=1\). ETH fixes how fast the connected spectral density decays at large frequency, and the answer is determined by the number of independent thermal factors that must be supplied by the operators. We first compute the frequency budget under the stronger uniform multi-frequency decay assumption, which gives the sharpened bound. The baseline budget that uses only the one-argument decay is recorded at the end of this section. We then explain why the multi-frequency assumption is not a theorem.

\begin{lemma}[Frequency budget]\label{lem:budget}
Assume that, for some constants \(C_f,C_g>0\) and nonnegative powers \(p_f,p_a\), the ETH envelope and the connected kernel satisfy the uniform bounds
\begin{equation}\label{budget:f}
\begin{aligned}
\abs{f(E,\omega)}
&\le C_f\big(1+\abs{\omega}\big)^{p_f}e^{-\beta\abs{\omega}/4},\\
\abs{g(\omega_1,\omega_2,\omega_3)}
&\le C_g\prod_{a=1}^{3}\big(1+\abs{\omega_a}\big)^{p_a}
e^{-\frac{\beta}{4}(\abs{\omega_1}+\abs{\omega_2}+\abs{\omega_3})}.
\end{aligned}
\end{equation}
for all frequencies. 
Then there is a constant \(C\) such that
\begin{equation}\label{budget:result}
\big|\widetilde F^{O,C}(\omega)\big|
\le C\big(1+\abs{\omega}\big)e^{-3\beta\abs{\omega}/4}
\qquad(\abs{\omega}\to\infty).
\end{equation}
\end{lemma}

\begin{proof}
Equation~\eqref{ms:ftilde} is the Fourier transform of \(F_4(t,0,t)\). The two insertions at time \(t\) carry frequencies \(\omega_1\) and \(\omega_3\), so the single-time Fourier transform enforces \(\omega_1+\omega_3=\omega\), hence \(\omega_3=\omega-\omega_1\). The remaining frequency \(\omega_2\) is not constrained because the other two insertions are at \(t=0\); the last frequency is fixed by \(\omega_4=-\omega-\omega_2\).

Using Eq.~\eqref{budget:f} for the four envelope factors and the connected kernel, and suppressing order-one constants,
\begin{equation}\label{budget:integrand}
\big|\widetilde F^{O,C}(\omega)\big|
\le\int_{\omega_1,\omega_2} e^{-\frac{\beta}{4}\Sigma},
\end{equation}
with
\begin{equation}\label{budget:sigma}
\Sigma=\underbrace{\abs{\omega_1}+\abs{\omega_2}+\abs{\omega-\omega_1}+\abs{\omega+\omega_2}}_{4\ f\text{-legs}}
+\underbrace{\abs{\omega_1}+\abs{\omega_2}+\abs{\omega-\omega_1}}_{g\text{-legs}}.
\end{equation}
The first group of four terms arises from the four envelope factors of the integrand, and the second group of three terms from the connected kernel. Grouping the $\omega_1$- and $\omega_2$-dependent parts gives
\begin{equation}
\Sigma=2\big(\abs{\omega_1}+\abs{\omega-\omega_1}\big)
+\big(2\abs{\omega_2}+\abs{\omega+\omega_2}\big).
\end{equation}
For $\omega>0$ define
\begin{equation}
A(\omega_1)=\abs{\omega_1}+\abs{\omega-\omega_1},
\qquad
B(\omega_2)=2\abs{\omega_2}+\abs{\omega+\omega_2}.
\end{equation}
The first group satisfies
\begin{equation}
A(\omega_1)\ge\abs{\omega},
\end{equation}
with equality whenever $\omega_1\in[0,\omega]$. More precisely,
\begin{equation}
A(\omega_1)=\abs{\omega}+2\,\mathrm{dist}\big(\omega_1,[0,\abs{\omega}]\big),
\end{equation}
where \(\mathrm{dist}(x,[a,b])=\min_{y\in[a,b]}|x-y|\) is the distance from a point to an interval. For the interval appearing here,
\begin{equation}
\mathrm{dist}\big(\omega_1,[0,\abs{\omega}]\big)=
\begin{cases}
-\omega_1, & \omega_1<0,\\
0, & 0\le\omega_1\le\abs{\omega},\\
\omega_1-\abs{\omega}, & \omega_1>\abs{\omega}.
\end{cases}
\end{equation}
The identity for \(A\) follows by evaluating the three intervals $\omega_1<0$, $0\le\omega_1\le\omega$, and $\omega_1>\omega$. The second group satisfies
\begin{equation}
B(\omega_2)\ge\abs{\omega}+\abs{\omega_2}.
\end{equation}
This follows from the three intervals $\omega_2\ge0$, $-\omega\le\omega_2\le0$, and $\omega_2\le-\omega$. Consequently
\begin{equation}\label{budget:lower}
\Sigma\ge 3\abs{\omega}
+4\,\mathrm{dist}\big(\omega_1,[0,\abs{\omega}]\big)
+\abs{\omega_2}.
\end{equation}
Inserting this into the integral gives
\begin{equation}
\big|\widetilde F^{O,C}(\omega)\big|
\lesssim e^{-3\beta\abs{\omega}/4}
\left(\int_{-\infty}^{\infty}\dd\omega_1\,
e^{-\beta\,\mathrm{dist}(\omega_1,[0,\abs{\omega}])}\right)
\left(\int_{-\infty}^{\infty}\dd\omega_2\,
e^{-\beta\abs{\omega_2}/4}\right).
\end{equation}
For $\omega>0$,
\begin{equation}
\int_{-\infty}^{\infty}\dd\omega_1\,
e^{-\beta\,\mathrm{dist}(\omega_1,[0,\omega])}
=\omega+\frac{2}{\beta},
\qquad
\int_{-\infty}^{\infty}\dd\omega_2\,
e^{-\beta\abs{\omega_2}/4}
=\frac{8}{\beta}.
\end{equation}
The case $\omega<0$ follows from the symmetry \(\omega\to-\omega\), \(\omega_a\to-\omega_a\). Therefore
\begin{equation}
\big|\widetilde F^{O,C}(\omega)\big|
\lesssim \left(1+\abs{\omega}\right)e^{-3\beta\abs{\omega}/4},
\end{equation}
which yields Eq.~\eqref{budget:result}, with \(C\) absorbing order-one constants. 
\end{proof}
If the ETH envelopes carry additional power-law prefactors, the factor \(1+\abs{\omega}\) is replaced by a larger polynomial, but the exponential rate is unchanged. The bound is uniform in the channel labels $(A,B,C)$ provided each leg envelope satisfies Eq.~\eqref{budget:f} independently.
The factor \(1+\abs{\omega}\) in Eq.~\eqref{budget:result} does not affect the exponential rate and will be suppressed in the rate comparisons below.

It is instructive to see where the exponent $3\beta/4$ comes from. If one uses only the literal MS convergence bound $g\sim e^{-\beta\abs{\omega_3}/4}$ and allows no decay in $\omega_1$ and $\omega_2$, the budget weakens to $\Sigma_{\min}=2\abs{\omega}$ and the exponent drops to $\beta/2$. The upgrade to $3\beta/4$ is exactly the multi-frequency property $\Cg$. The connected kernel must decay in all of its frequency arguments. This is the quantitative form of the gap discussed above: the stronger tail \eqref{ms:fall} used in the MS derivation requires \eqref{ms:Cg} and does not follow from the single-argument bound alone. Without that property the conformal bound is $3\pi/\beta$, as noted in Sec.~\ref{S2:MS}. 

The following result formalizes the factorization of high-frequency decays that underlies the exponent count. 

\begin{lemma}[Spectral factorization]\label{lem:factor}
Suppose that the connected spectral density is a finite sum of products of single-leg functions,
\begin{equation}\label{factor:eq}
g(\omega_1,\omega_2,\omega_3)=\sum_{\alpha}\prod_{a=1}^{3}g_{\alpha,a}(\omega_a).
\end{equation}
The sum over $\alpha$ is finite. Each single-leg function is assumed to satisfy the uniform bound
\begin{equation}\label{factor:single}
\abs{g_{\alpha,a}(\omega_a)}
\le C_{\alpha,a}\big(1+\abs{\omega_a}\big)^{p_{\alpha,a}}
e^{-\beta\abs{\omega_a}/4}
\qquad\text{for all }\omega_a\in\mathbb R,
\end{equation}
for some constants \(C_{\alpha,a}>0\) and nonnegative powers \(p_{\alpha,a}\). Then $g$ satisfies the uniform multi-frequency bound \eqref{ms:Cg}.
\end{lemma}
\begin{proof}
If the single-leg functions have no power-law prefactors, one may take $p_{\alpha,a}=0$. For a fixed $\alpha$, the product satisfies
\begin{equation}
\left|\prod_{a=1}^{3}g_{\alpha,a}(\omega_a)\right|
\le \left(\prod_{a=1}^{3}C_{\alpha,a}\right)
\prod_{a=1}^{3}\big(1+\abs{\omega_a}\big)^{p_{\alpha,a}}
e^{-\frac{\beta}{4}\sum_{a=1}^{3}\abs{\omega_a}}.
\end{equation}
Let $M$ be the number of terms in the sum, $p=\max_{\alpha,a}p_{\alpha,a}$, and $C=\max_\alpha\prod_a C_{\alpha,a}$. Summing over the $M$ terms gives
\begin{equation}
\begin{aligned}
\abs{g(\omega_1,\omega_2,\omega_3)}
&\le MC\prod_{a=1}^{3}\big(1+\abs{\omega_a}\big)^p
e^{-\frac{\beta}{4}\sum_{a=1}^{3}\abs{\omega_a}}\\
&\le MC\left(1+\sum_{a=1}^{3}\abs{\omega_a}\right)^{3p}
e^{-\frac{\beta}{4}\sum_{a=1}^{3}\abs{\omega_a}}.
\end{aligned}
\end{equation}
The polynomial factor is subexponential. Equivalently, for every $\varepsilon>0$ there is a constant $C_\varepsilon$ such that
\begin{equation}
\abs{g(\omega_1,\omega_2,\omega_3)}
\le C_\varepsilon
e^{-\left(\frac{\beta}{4}-\varepsilon\right)\sum_{a=1}^{3}\abs{\omega_a}},
\end{equation}
so the exponential rate in Eq.~\eqref{ms:Cg} is unchanged. If all $p_{\alpha,a}=0$, the polynomial factor is absent and the constant-prefactor bound is obtained directly. For an infinite sum the same argument applies provided the constants are summable and the exponents $p_{\alpha,a}$ are uniformly bounded.
\end{proof}

The finite-product condition \eqref{factor:eq} is a sufficient condition for the uniform bound \eqref{ms:Cg}, but it is not implied by ETH either. In particular, assuming only asymptotic single-leg decay would not control the mixed regions. 

\begin{proposition}[Laplace-transform sufficient condition]\label{prop:laplaceCg}
Suppose that \(g\) admits a representation
\begin{equation}\label{laplace:rep}
g(\omega_1,\omega_2,\omega_3)
=\int_{[0,\infty)^3}
e^{-\lambda_1\abs{\omega_1}-\lambda_2\abs{\omega_2}-\lambda_3\abs{\omega_3}}
\dd\mu(\lambda_1,\lambda_2,\lambda_3),
\end{equation}
where \(\mu\) is a finite positive measure. If the one-variable decays of \(g\) along the three axes have rate at least \(\beta/4\), then \(g\) satisfies the uniform multi-frequency bound \eqref{ms:Cg}.
\end{proposition}
\begin{proof}
For a finite positive measure the asymptotic decay of the Laplace transform
\(g(\omega,0,0)=\int e^{-\lambda_1\abs{\omega}}\dd\mu\) is governed by the essential
infimum of the support of the first marginal of \(\mu\). The assumed one-variable decay rates therefore imply that each marginal is supported in \([\beta/4,\infty)\). Consequently, for \(\mu\)-almost every \((\lambda_1,\lambda_2,\lambda_3)\),
\[
e^{-\lambda_1\abs{\omega_1}-\lambda_2\abs{\omega_2}-\lambda_3\abs{\omega_3}}
\le
e^{-\frac{\beta}{4}(\abs{\omega_1}+\abs{\omega_2}+\abs{\omega_3})}.
\]
Integrating against the finite measure \(\mu\) gives Eq.~\eqref{ms:Cg}.
\end{proof}

The finite-product condition \eqref{factor:eq} is the special case in which \(\mu\) is a finite sum of point measures and the single-leg factors are pure exponentials. Proposition~\ref{prop:laplaceCg} therefore extends the factorized sufficient class to completely monotone kernels.

The one-variable estimates alone do not imply \(\Cg\). For example, the cyclic-symmetric smooth function
\begin{equation}\label{ridge:example}
\begin{aligned}
g_{\mathrm{ridge}}(\omega_1,\omega_2,\omega_3)
&=e^{-a Q_{\mathrm{cyc}}},\qquad a>0,\\
Q_{\mathrm{cyc}}
&=(\omega_1+\omega_2)^2+(\omega_2+\omega_3)^2+(\omega_3+\omega_4)^2+(\omega_4+\omega_1)^2,\\
\omega_4&=-(\omega_1+\omega_2+\omega_3).
\end{aligned}
\end{equation}
decays faster than any exponential when any one independent frequency grows with the other two fixed, but \(Q_{\mathrm{cyc}}=0\) along the line \((\omega_1,\omega_2,\omega_3,\omega_4)=(t,-t,t,-t)\). Along this cyclic-symmetric direction all four frequencies grow together while \(g_{\mathrm{ridge}}\) stays constant, so Eq.~\eqref{ms:Cg} is violated. 

For a single Hermitian operator, cyclic symmetry of the four-point function implies that the one-argument decay \eqref{ms:gbound} holds in each argument separately. It does not imply that the decay rates add. A function can decay in each direction while being enhanced along the diagonal. The multi-frequency property \eqref{ms:Cg} is therefore an independent assumption. It holds for random-matrix models in which the connected kernel factorizes into products of single-leg thermal envelopes, and for the conformal kernel of Ref.~\cite{MSY}.

Appendix~\ref{AppB:Cg} shows that the coordinate-wise free-cumulant tail, cyclicity, and equal-time finiteness do not imply the joint bound. A physical ETH realization of that counterexample remains open, and the coordinate-wise \(q=4\) estimate of Ref.~\cite{PFK22} is not a joint bound. We therefore treat \eqref{ms:Cg} as an additional hypothesis for the sharpened OTOT bound.

If only the one-argument decay \eqref{ms:gbound} is assumed, the same frequency count gives $\Sigma_{\min}=2\abs{\omega}$ and
\begin{equation}\label{weak:result}
\widetilde F^{O,C}(\omega)\lesssim e^{-\beta\abs{\omega}/2}.
\end{equation}
Matching this to the model decay \eqref{ms:modeldecay} gives
\begin{equation}\label{weak:bound}
\lambda\le\frac{2c_m\pi}{\beta},
\end{equation}
that is, $\lambda\le 2\pi/\beta$ for the naive kernel and $\lambda\le 3\pi/\beta$ for the conformal kernel. These are the model-profile special cases of the baseline bound used in Theorem~\ref{thm:main}, and they do not require \(\Cg\). The conformal baseline bound is weaker than the naive one. This counterintuitive feature is a useful diagnostic of the role played by $\Cg$.

\section{The chaos bound for the OTOT}\label{S6}
We now assemble the ingredients into the main result. Since the multi-frequency property \eqref{ms:Cg} is not implied by ETH or by the finite equal-time fourth free cumulant, we therefore state as the main theorem the bound that uses only the one-argument decay \eqref{ms:gbound}, and the sharper MSS-matching bound is stated as a corollary. 

\begin{theorem}[Baseline OTOT chaos bound]\label{thm:main}
Let the system obey ETH in the sense of Eq.~\eqref{intro:eth}, the operator-diagonal second moments \eqref{ass:opdiag}, the four-point ansatz \eqref{ms:R4}, and the one-argument decay \eqref{ms:gbound} implied by finiteness of the equal-time fourth free cumulant. Let the connected OTOT profile obey the effective analytic-strip and local-growth assumption \eqref{ass:ototstrip} with parameters \(a\) and \(\lambda_{\mathrm{OT}}\). Then
\begin{equation}\label{main:generalbound}
\lambda_{\mathrm{OT}}\le \frac{2a}{\beta}.
\end{equation}
In particular, the conformal profile has \(a=3\pi/2\), so
\begin{equation}\label{main:bound}
\lambda_{\mathrm{OT}}\le \frac{3\pi}{\beta},
\end{equation}
whereas the naive profile has \(a=\pi\), so
\begin{equation}\label{main:boundnaive}
\lambda_{\mathrm{OT}}\le \frac{2\pi}{\beta}.
\end{equation}
\end{theorem}

\begin{proof}
The frequency count of Sec.~\ref{S5} with the one-argument decay \eqref{ms:gbound} gives
\begin{equation}
\big|\widetilde F^{O,C}(\omega)\big|\lesssim e^{-\beta\abs{\omega}/2}.
\end{equation}
On the other hand, by Assumption~\ref{ass:ototstrip}, $F_*$ has Paley--Wiener width exactly $a/\lambda_{\mathrm{OT}}$. Lemma~\ref{lem:pw} and its sharpness companion, Lemma~\ref{lem:pwsharp}, give
\begin{equation}
\limsup_{\abs{\omega}\to\infty}
\frac{1}{\abs{\omega}}\log\abs{\widetilde F^{O,C}(\omega)}
=-\frac{a}{\lambda_{\mathrm{OT}}}.
\end{equation}
Requiring this falloff to be at least as fast as the ETH bound gives
\begin{equation}\label{main:match}
\frac{a}{\lambda_{\mathrm{OT}}}\ge\frac{\beta}{2}
\quad\Longrightarrow\quad
\lambda_{\mathrm{OT}}\le\frac{2a}{\beta}.
\end{equation}
The two stated special cases follow from \(a=3\pi/2\) and \(a=\pi\).
\end{proof}

\begin{corollary}[MSS-matching bound under multi-frequency decay]\label{cor:Cgbound}
In addition to the assumptions of Theorem~\ref{thm:main}, assume the uniform multi-frequency decay property \eqref{ms:Cg}. Then
\begin{equation}\label{cor:generalbound}
\lambda_{\mathrm{OT}}\le \frac{4a}{3\beta}.
\end{equation}
The conformal profile has \(a=3\pi/2\), so
\begin{equation}\label{cor:bound}
\lambda_{\mathrm{OT}}\le \frac{2\pi}{\beta},
\end{equation}
whereas the naive profile has \(a=\pi\), so
\begin{equation}\label{cor:boundnaive}
\lambda_{\mathrm{OT}}\le \frac{4\pi}{3\beta}.
\end{equation}
\end{corollary}

\begin{proof}
By Lemma~\ref{lem:budget} and Eq.~\eqref{ms:Cg}, the connected OTOT correlation obeys
\begin{equation}
\big|\widetilde F^{O,C}(\omega)\big|\lesssim e^{-3\beta\abs{\omega}/4}.
\end{equation}
The Paley--Wiener argument of Theorem~\ref{thm:main} with this stronger tail gives
\begin{equation}
\frac{a}{\lambda_{\mathrm{OT}}}\ge\frac{3\beta}{4}
\quad\Longrightarrow\quad
\lambda_{\mathrm{OT}}\le\frac{4a}{3\beta}.
\end{equation}
The two stated special cases follow from \(a=3\pi/2\) and \(a=\pi\).
\end{proof}

\begin{corollary}[Product-profile realizations]\label{cor:growthmodel}
For the product profile \eqref{ms:model}, the analytic-strip assumption holds with \(a=\pi\) for \(K=1\) and \(a=3\pi/2\) when the conformal factor is included in both factors. Hence Theorem~\ref{thm:main} applies, and Corollary~\ref{cor:Cgbound} applies when \eqref{ms:Cg} also holds.
\end{corollary}

\subsection{The non-cyclic two-operator kernel}\label{S6:noncyclic}

For the physical OTOC reduction the four legs are not all built from the same operator. Legs $1$ and $3$ carry $W$ and $W^\dagger$, while legs $2$ and $4$ carry $V$ and $V^\dagger$. The kernel $g_{WVW^\dagger V^\dagger}$ is therefore not fully cyclic. For Hermitian $W$ and $V$, complex conjugation relates the kernel to the one in which the two $W$ legs and the two $V$ legs are exchanged,
\begin{equation}\label{noncyc:sym}
\ell_1\!\leftrightarrow\!\ell_3\,(W\!\leftrightarrow\!W^\dagger),
\qquad
\ell_2\!\leftrightarrow\!\ell_4\,(V\!\leftrightarrow\!V^\dagger).
\end{equation}
This relation makes equal the falloff rates in the directions $\omega_1$ and $\omega_3$, and likewise in $\omega_2$ and $\omega_4$. It does not prove the additive multi-frequency decay. We therefore state the non-cyclic counterpart of $\Cg$ as an assumption.

\begin{assumption}[Non-cyclic multi-frequency decay]\label{ass:noncyc}
The kernel $g_{WVW^\dagger V^\dagger}$, and when used the generalized leading kernel $\mathcal G_{WV}$ of Definition~\ref{def:generalizedG}, obeys the uniform bound
\begin{equation}\label{noncyc:Cg}
\abs{g_{WVW^\dagger V^\dagger}(\omega_1,\omega_2,\omega_3)}
\le C\prod_{a=1}^{3}\big(1+\abs{\omega_a}\big)^{p_a}
e^{-\frac{\beta}{4}(\abs{\omega_1}+\abs{\omega_2}+\abs{\omega_3})}
\qquad\text{for all }\omega_a\in\mathbb R,
\end{equation}
with constants \(C>0\) and \(p_a\ge0\). The mixed-region requirement discussed after Eq.~\eqref{ms:Cg} applies here as well.
\end{assumption}

Under Assumption~\ref{ass:noncyc}, the frequency budget of Lemma~\ref{lem:budget} applies directly to the two-operator kernel. The following conditional result gives the multi-frequency version for the generalized leading kernel.

\begin{theorem}[Conditional generalized-channel bound]\label{thm:generalized}
For the OTOC reduction with legs \(W,V,W^\dagger,V^\dagger\), let the same-species ETH envelopes obey the bounds of Lemma~\ref{lem:budget}. Suppose the leading smooth four-point content admits \eqref{cross:G} with a primitive kernel \(\mathcal G_{WV}\) satisfying \eqref{noncyc:Cg} and Assumption~\ref{ass:ototstrip} with parameters \(a,\lambda_{\mathrm{OT}}\). Then
\begin{equation}\label{gen:bound}
\limsup_{\abs{\omega}\to\infty}\frac{1}{\abs{\omega}}
\log\abs{\widetilde F^{O,C}(\omega)}=-\frac{a}{\lambda_{\mathrm{OT}}},
\qquad
\lambda_{\mathrm{OT}}\le\frac{4a}{3\beta}.
\end{equation}
No operator-diagonal or cyclic assumption on \(\mathcal G_{WV}\) is made.
\end{theorem}
\begin{proof}
By the uniform expansion \eqref{cross:G}, the smooth four-point content is linear in \(\mathcal G_{WV}\); hence the proof of Lemma~\ref{lem:budget} applies with \(\mathcal G_{WV}\) in place of \(g\). Using the same envelope bounds and \eqref{noncyc:Cg} gives
\[
\abs{\widetilde F^{O,C}(\omega)}
\lesssim (1+\abs{\omega})^P e^{-3\beta\abs{\omega}/4}.
\]
On the other hand, Assumption~\ref{ass:ototstrip} fixes the actual exponential width \(a/\lambda_{\mathrm{OT}}\); Lemmas~\ref{lem:pw} and~\ref{lem:pwsharp} therefore give
\[
\limsup_{\abs{\omega}\to\infty}\frac{1}{\abs{\omega}}
\log\abs{\widetilde F^{O,C}(\omega)}
=-\frac{a}{\lambda_{\mathrm{OT}}}.
\]
Compatibility with the preceding upper bound requires \(a/\lambda_{\mathrm{OT}}\ge 3\beta/4\), which yields Eq.~\eqref{gen:bound}.
\end{proof}

The operator-diagonal case is recovered when the cross-covariances vanish or are uniformly subthreshold, so that \(\mathcal G_{WV}=g_{WVW^\dagger V^\dagger}\) at leading order. For dense smooth positive covariances, Proposition~\ref{prop:crosspositivity} makes this reduction automatic.

\subsection{Excess decay of the connected kernel}\label{S6:excess}

The high-frequency analysis of Sec.~\ref{S5} used the thermal envelopes of Eqs.~\eqref{budget:f} and \eqref{ms:Cg}. It is useful to allow for an excess suppression beyond the thermal one, since work on operator growth \cite{Parker,SRA26} has shown that the operator-growth rate is controlled by such a deviation of the ETH envelope from the marginal thermal form. We parametrize this by two excess rates.

\begin{definition}[Excess decay rates]\label{def:excess}
For an isotropic kernel, let the single-operator ETH envelope of Eq.~\eqref{intro:eth} and the connected kernel of Eq.~\eqref{ms:R4} obey
\begin{equation}\label{excess:f}
f(E,\omega)\lesssim e^{-\left(\frac{\beta}{4}+\gamma_f\right)\abs{\omega}},
\qquad
g(\omega_1,\omega_2,\omega_3)\lesssim
e^{-\left(\frac{\beta}{4}+\gamma_g\right)\left(\abs{\omega_1}+\abs{\omega_2}+\abs{\omega_3}\right)},
\end{equation}
with the excess rates
\begin{equation}\label{excess:def}
\gamma_f\coloneqq
\lim_{\abs{\omega}\to\infty}\!\left[-\frac{\ln\abs{f(E,\omega)}}{\abs{\omega}}-\frac{\beta}{4}\right],
\qquad
\gamma_g\coloneqq
\lim_{\abs{\omega}\to\infty}\!\left[-\frac{\ln\abs{g(\omega,\omega,\omega)}}{3\abs{\omega}}-\frac{\beta}{4}\right].
\end{equation}
The marginal thermal case corresponds to $\gamma_f=\gamma_g=0$.
\end{definition}

\begin{theorem}[Conditional refined OTOT chaos bound]\label{thm:refined}
Under the ETH assumptions \eqref{intro:eth} and \eqref{ms:R4}, the operator-diagonal second moments \eqref{ass:opdiag}, the uniform multi-frequency decay \eqref{ms:Cg}, the growth assumption \eqref{ass:ototstrip}, and Eq.~\eqref{excess:f}, the connected OTOT correlation obeys
\begin{equation}\label{refined:budget}
\widetilde F^{O,C}(\omega)\ \lesssim\
e^{-\left(\frac{3\beta}{4}+2\gamma_f+\gamma_g\right)\abs{\omega}}
\qquad(\abs{\omega}\to\infty),
\end{equation}
and the OTOT Lyapunov rate is bounded by
\begin{equation}\label{refined:bound}
\lambda_{\mathrm{OT}}\ \le\
\frac{a}{\frac{3\beta}{4}+2\gamma_f+\gamma_g}.
\end{equation}
For the conformal case \(a=3\pi/2\), this becomes
\begin{equation}
\lambda_{\mathrm{OT}}\le\frac{6\pi}{3\beta+8\gamma_f+4\gamma_g},
\end{equation}
which reduces to $\lambda_{\mathrm{OT}}\le 2\pi/\beta$ when $\gamma_f=\gamma_g=0$.
\end{theorem}

\begin{proof}
Repeating the  analysis of Lemma~\ref{lem:budget} with Eq.~\eqref{excess:f}, the exponent of the integrand becomes
\begin{equation}
\Sigma_\gamma=\big(\tfrac{\beta}{4}+\gamma_f\big)
\big(\abs{\omega_1}+\abs{\omega_2}+\abs{\omega-\omega_1}+\abs{\omega+\omega_2}\big)
+\big(\tfrac{\beta}{4}+\gamma_g\big)
\big(\abs{\omega_1}+\abs{\omega_2}+\abs{\omega-\omega_1}\big).
\end{equation}
Grouping the $\omega_2$-dependent terms as
\begin{equation}
\big(\tfrac{\beta}{2}+\gamma_f+\gamma_g\big)\abs{\omega_2}
+\big(\tfrac{\beta}{4}+\gamma_f\big)\abs{\omega+\omega_2}
\end{equation}
shows that the minimizer is again $\omega_2=0$, while
\begin{equation}
\abs{\omega_1}+\abs{\omega-\omega_1}\ge\abs{\omega}
\end{equation}
with equality for $\omega_1\in[0,\omega]$. Hence
\begin{equation}
\Sigma_\gamma^{\min}=\Big(\tfrac{3\beta}{4}+2\gamma_f+\gamma_g\Big)\abs{\omega},
\end{equation}
which is Eq.~\eqref{refined:budget}. The Paley--Wiener argument of Theorem~\ref{thm:main} then gives Eq.~\eqref{refined:bound}.
\end{proof}

Equation~\eqref{refined:bound} shows that any excess suppression of the connected kernel, quantified by $\gamma_g$, strengthens the chaos bound. Conversely, measuring $\gamma_g$ through the high-frequency tail of the OTOT would provide an independent handle on the matrix-element suppression that also controls operator-growth moments. Ref.~\cite{SRA26} obtains an operator-growth rate of the form $\alpha=\pi/(\beta+4\gamma)$ for an envelope $e^{-\gamma\abs{\omega}}$. The two exponents use different conventions for the thermal factor, and the identification $\gamma_f=\gamma_g=\gamma$ is an additional dynamical assumption. We therefore do not convert Eq.~\eqref{refined:bound} into a universal inequality $\lambda_{\mathrm{OT}}\le 2\alpha$. Such an inequality would require a model-by-model matching of the two envelopes.

\section{Entropic witnesses}\label{S7}

The witnesses that the OTOT naturally provides are entropies, namely quantum mutual informations and their conditional generalizations. They are nonlinear functions of the Choi state. We analyze them through their leading response at small connected amplitude, and connect that response to the chaos bound of Sec.~\ref{S6}.
Namely, we show that the entropic observables of the OTOT are bounded by the decay at leading order, so the bound is reflected in measurable correlations of the out-of-time-order process. Proposition~\ref{prop:renyi} identifies the R\'enyi--2 response as linear in \(g\) when the linear coefficient is nonzero, and Proposition~\ref{prop:vn} gives a one-sided continuity bound for the von Neumann witness at the same exponential scale.

For a density matrix $\Upsilon$ and a partition $X$, define
\begin{equation}
S_2(\Upsilon_X)\coloneqq-\ln\tr\Upsilon_X^2,
\end{equation}
which is the R\'enyi-2 entropy. It is the $\alpha=2$ member of $S_\alpha=(1-\alpha)^{-1}\ln\tr\Upsilon_X^\alpha$ for the normalized reduced state $\Upsilon_X$.
The corresponding R\'enyi--2 conditional mutual information is defined by
\begin{equation}\label{renyi:cqmi}
I_2(a{:}c|b)=S_2(a|b)+S_2(c|b)-S_2(ac|b),
\qquad
S_2(x|z)\coloneqq S_2(xz)-S_2(z).
\end{equation}

\begin{proposition}\label{prop:renyi}
Let $\Upsilon(t)=\Upsilon_\infty+\delta\Upsilon(t)$ be the conditioned Choi state, with $\delta\Upsilon$ linear in the connected kernel $g$ at leading order. Then the correction to $I_2(a_i{:}c_o|B)$ has a term linear in $\delta\Upsilon$. If its coefficient is nonzero, this term is the leading correction and inherits the exponential decay of the connected correlator. If the linear coefficient vanishes, the quadratic term in $g$ is the leading correction and decays twice as fast in time.
\end{proposition}
\begin{proof}
Let
\begin{equation}
P_X(t)\coloneqq\tr\Upsilon_X(t)^2,
\qquad
P_{X,\infty}\coloneqq\tr\Upsilon_{\infty,X}^2.
\end{equation}
Since $\Upsilon_X(t)=\Upsilon_{\infty,X}+\delta\Upsilon_X(t)$,
\begin{equation}
P_X(t)
=P_{X,\infty}+P_{1,X}(t)+P_{2,X}(t),
\end{equation}
where
\begin{equation}
P_{1,X}(t)\coloneqq2\tr(\Upsilon_{\infty,X}\delta\Upsilon_X(t)),
\qquad
P_{2,X}(t)\coloneqq\tr(\delta\Upsilon_X(t)^2).
\end{equation}
The term $P_{1,X}$ is linear in $\delta\Upsilon_X$, and hence linear in $g$ at leading order. The term $P_{2,X}$ is quadratic in $\delta\Upsilon_X$, and hence quadratic in $g$.

Assume $P_{X,\infty}>0$, as is guaranteed when $\Upsilon_{\infty,X}$ is full rank. Then
\begin{equation}
\begin{aligned}
S_2(\Upsilon_X)
&=-\ln P_X\\
&=S_2(\Upsilon_{\infty,X})
-\ln\left(1+\frac{P_{1,X}+P_{2,X}}{P_{X,\infty}}\right)\\
&=S_2(\Upsilon_{\infty,X})
-\frac{P_{1,X}}{P_{X,\infty}}
-\frac{P_{2,X}}{P_{X,\infty}}
+\frac{P_{1,X}^2}{2P_{X,\infty}^2}
+O(g^3).
\end{aligned}
\end{equation}
The linear correction to $S_2(\Upsilon_X)$ is therefore proportional to $P_{1,X}$ and is linear in $g$. The terms of order $g^2$ are $-P_{2,X}/P_{X,\infty}$ and $P_{1,X}^2/(2P_{X,\infty}^2)$.

From Eq.~\eqref{renyi:cqmi},
\begin{equation}
I_2(a{:}c|b)
=S_2(ab)+S_2(bc)-S_2(abc)-S_2(b).
\end{equation}
Each of the four entropies has the expansion above. Therefore the linear correction to $I_2$ is a linear combination of the four $P_{1,X}$, hence is linear in $g$. The next term is a linear combination of $P_{2,X}$ and $P_{1,X}^2$, hence is $O(g^2)$.

If \(\delta\Upsilon(t)\) decays exponentially in time as \(e^{-\lambda t}\), then \(P_{2,X}\) and \(P_{1,X}^2\), being products of two variations, decay as \(e^{-2\lambda t}\); this is the time-domain sense in which the quadratic term decays twice as fast. In frequency space, products in time become convolutions, so the exponential tail of a product is generally \(e^{-a\abs{\omega}}\) times a polynomial prefactor, not \(e^{-2a\abs{\omega}}\). The expansion requires the linear and quadratic corrections to be small compared with the plateau value; if the linear coefficient vanishes, the quadratic term gives the leading correction.
\end{proof}

Physically, the proposition says that near the Markovian plateau the leading non-Markovian signal in the R\'enyi--2 conditional mutual information is linear in the same connected kernel that controls the OTOC, provided the linear coefficient is nonzero. The entropy is nonlinear, but its nonlinearity produces only the \(O(g^2)\) terms and the prefactors. If the linear coefficient vanishes, the quadratic term is the leading correction and decays faster. At leading order, and under this qualification, the witness inherits both the amplitude and the exponential rate of \(g\). This is why the OTOT conditional mutual information can serve as an operational probe of the connected ETH kernel at the leading-order level.

\begin{proposition}\label{prop:vn}
Let $\Upsilon(t)$ approach the plateau $\Upsilon_\infty$ with trace distance $T(t)$. Then the Fannes--Audenaert inequality \cite{Fannes,Audenaert},
\begin{equation}\label{vn:bound}
\big|S(\Upsilon_X(t))-S(\Upsilon_X^\infty)\big|
\le T_X\ln(\dim_X-1)+h(T_X),
\end{equation}
where $h(T)=-T\ln T-(1-T)\ln(1-T)$ is the binary entropy, \(I(t)=I(a_i{:}c_o|B)|_{\Upsilon(t)}\), \(I_\infty=I(a_i{:}c_o|B)|_{\Upsilon_\infty}\), \(\delta I(t)\coloneqq I(t)-I_\infty\), and \(D\) is a constant determined by the local dimensions. For $T_X\le1-1/\dim_X$, together with $T(t)\lesssim T_0\,\abs{\delta\Upsilon(t)}$, this yields the one-sided bound
\begin{equation}
\big|\delta I(t)\big|
\lesssim
\abs{\delta\Upsilon(t)}
\Big(\big|\ln\abs{\delta\Upsilon(t)}\big|+\ln D\Big),
\end{equation}
so the entropy deficit cannot decay more slowly than the connected correlator at the exponential level, up to a logarithmic factor.
\end{proposition}
\begin{proof}
Let
\begin{equation}
T_X(t)\coloneqq\frac12\left\|\Upsilon_X(t)-\Upsilon_X^\infty\right\|_1.
\end{equation}
The partial trace is trace-norm contractive, so $T_X(t)\le T(t)$. For each subsystem $X$ of dimension larger than one, Eq.~\eqref{vn:bound} gives
\begin{equation}
\big|S(\Upsilon_X(t))-S(\Upsilon_X^\infty)\big|
\le T_X\ln(\dim_X-1)+h(T_X),
\end{equation}
where $h(T)=-T\ln T-(1-T)\ln(1-T)$ is the binary entropy. For sufficiently late times $T\le1/2$, $h$ is increasing on $[0,1/2]$, so $h(T_X)\le h(T)$.

The conditional mutual information is a linear combination of marginal entropies,
\begin{equation}
I(a{:}c|b)=S(ab)+S(bc)-S(abc)-S(b).
\end{equation}
Write \(I(t)\equiv I(a{:}c|b)|_{\Upsilon(t)}\) and \(I_\infty\equiv I(a{:}c|b)|_{\Upsilon_\infty}\).
Therefore
\begin{equation}
\big|I(t)-I_\infty\big|
\le
\sum_{X\in\{ab,bc,abc,b\}}
\left[T_X\ln(\dim_X-1)+h(T_X)\right].
\end{equation}
Using $T_X\le T$ and absorbing the static local-dimension factors into a constant $\ln D$, one obtains
\begin{equation}
\big|I(t)-I_\infty\big|
\le T\ln D+4h(T)
\lesssim T\left(\left|\ln T\right|+\ln D\right),
\end{equation}
where the last step uses $h(T)=T|\ln T|+O(T)$ for small $T$.

Since $T(t)\lesssim|\delta\Upsilon(t)|$, the entropy deficit is bounded by
\begin{equation}
\left|\delta I\right|
\lesssim
|\delta\Upsilon(t)|\left(\left|\ln|\delta\Upsilon(t)|\right|+\ln D\right).
\end{equation}
\end{proof}
If \(|\delta\Upsilon(t)|\) decays exponentially in time, the logarithmic factor grows at most linearly in \(t\), so the right-hand side decays at the same exponential rate up to a logarithmic prefactor. In frequency space, this extra factor produces at most a polynomial prefactor, together with the static \(\ln D\).

 Because \(T(t)\) is controlled by \(|\delta\Upsilon(t)|\), and \(\delta\Upsilon\) is linear in \(g\) at leading order, the von Neumann witness cannot decay more slowly at the exponential level than \(g\). Together with Proposition~\ref{prop:renyi}, this shows that the R\'enyi--2 and von Neumann witnesses are controlled by the same connected ETH kernel at leading order or by continuity.

The one-sided nature of the Fannes--Audenaert bound can be removed locally. The following proposition computes the first two variations of the conditional mutual information at a positive-semidefinite plateau.

\begin{proposition}[Local two-sided response]\label{prop:local}
Let \(\rho_0\succeq0\) be a density matrix on the tripartite space \(\mathcal H_a\otimes\mathcal H_b\otimes\mathcal H_c\), where \(a,b,c\) are the three subsystem labels entering \(I(a{:}c|b)\).\footnote{ Here \(\succeq0\) denotes positive semidefiniteness (matrix inequality, not entrywise positivity).} Let
\(\eta=\eta^\dagger\) be traceless with \(\|\eta\|_1=1\), such that
\(\rho_0+s\eta\succeq0\) for all sufficiently small real \(s\). Set
\(F(\rho)=I(a{:}c|b)\). Then
\begin{equation}\label{local:second}
F(\rho_0+s\eta)-F(\rho_0)
=s\,L(\eta)+\frac{s^2}{2}M(\eta,\eta)+O(s^3),
\end{equation}
where, with \(\eta_X=\tr_{\bar X}\eta\), \(\sigma_{ab}=\sigma_{bc}=1\),
\(\sigma_{abc}=\sigma_b=-1\), and \(\operatorname{Log}_*\) the logarithm on the support extended by zero,
\begin{align}
L(\eta)
&=-\sum_{X\in\{ab,bc,abc,b\}}\sigma_X\,
\tr(\eta_X\operatorname{Log}_*\rho_{0,X}),\label{local:L}\\
M(\eta,\eta)
&=-\sum_{X\in\{ab,bc,abc,b\}}\sigma_X\sum_{a,b}
\frac{\ln\lambda_a^X-\ln\lambda_b^X}{\lambda_a^X-\lambda_b^X}
\abs{(\eta_X)_{ab}}^2.\label{local:M}
\end{align}
Here \(\lambda_a^X>0\) are the positive eigenvalues of \(\rho_{0,X}\), and
the diagonal terms use the confluent limit \(1/\lambda_a^X\).
\end{proposition}
\begin{proof}
Let \(P\) be the support projection of \(\rho_0\). For both signs of sufficiently small \(s\), the operator \(\rho_0+s\eta\succeq0\). Its compression to \(P^\perp\) gives \(sP^\perp\eta P^\perp\succeq0\) for both signs, so \(P^\perp\eta P^\perp=0\). The remaining principal block then forces the off-diagonal block \(P^\perp\eta P\) to vanish as well, hence \(\eta=P\eta P\). Applying the same argument to the reductions gives \(\eta_X=P_X\eta_XP_X\), where \(P_X\) is the support projection of \(\rho_{0,X}\). Therefore the perturbations do not move weight into the kernels of \(\rho_0\) or of its marginals. On these support faces the logarithm is analytic, so each entropy and hence \(F(\rho_0+s\eta)\) is analytic near \(s=0\).

On the support of a density matrix, write \(\rho_0=\sum_a\lambda_a|a\rangle\langle a|\) with \(\lambda_a>0\) and \(\eta_{ab}=\langle a|\eta|b\rangle\). Differentiating \(S(\rho)=-\Tr(\rho\ln\rho)\) gives
\[
S'(\rho_0)[\eta]=-\Tr\!\big[\eta(\ln\rho_0+1)\big],
\]
and
\[
S''(\rho_0)[\eta,\eta]
=-\sum_{a,b}\frac{\ln\lambda_a-\ln\lambda_b}{\lambda_a-\lambda_b}
\abs{\eta_{ab}}^2,
\]
where the diagonal entries \(\lambda_a=\lambda_b\) are defined by the confluent limit \(1/\lambda_a\). Thus, for each subsystem \(X\),
\[
S(\rho_{0,X}+s\eta_X)
=S(\rho_{0,X})-s\Tr\!\big[\eta_X(\ln\rho_{0,X}+1)\big]
-\frac{s^2}{2}
\sum_{a,b}\frac{\ln\lambda_a^X-\ln\lambda_b^X}{\lambda_a^X-\lambda_b^X}
\abs{(\eta_X)_{ab}}^2+O(s^3).
\]

Now use
\[
F(\rho)=S(\rho_{ab})+S(\rho_{bc})-S(\rho_{abc})-S(\rho_b).
\]
The identity terms in the first derivatives cancel because \(\tr\eta_X=\tr\eta=0\). Summing the four marginal expansions with the signs \(\sigma_X\) gives
\[
F(\rho_0+s\eta)-F(\rho_0)
=sL(\eta)+\frac{s^2}{2}M(\eta,\eta)+O(s^3),
\]
with precisely the coefficients in \eqref{local:L} and \eqref{local:M}. This proves Eq.~\eqref{local:second}.
\end{proof}

\begin{corollary}[Rate of the local response]\label{cor:localrate}
Suppose that near the plateau
\[
\Upsilon(t)=\Upsilon_\infty+g(t)\eta+O(g^2),\qquad g(t)\to0,
\]
where \(\Upsilon_\infty\succeq0\), \(\eta\) is fixed, normalized, and supported on the support of \(\Upsilon_\infty\), and the path stays in the same support face for sufficiently small \(|g(t)|\). Then, with \(I(t)=I(a_i{:}c_o|B)|_{\Upsilon(t)}\) and \(I_\infty=I(a_i{:}c_o|B)|_{\Upsilon_\infty}\),
\begin{equation}\label{local:rate}
I(t)-I_\infty
=g(t)L(\eta)+O(g^2).
\end{equation}
If \(L(\eta)\neq0\), then \(c_1|g(t)|\le|I(t)-I_\infty|\le c_2|g(t)|\) for sufficiently small \(|g(t)|\), so the witness and \(g(t)\) have the same exponential decay rate. If \(L(\eta)=0\), then
\begin{equation}\label{local:quadratic}
I(t)-I_\infty
=\frac{g(t)^2}{2}M(\eta,\eta)+O(g^3),
\end{equation}
and if \(M(\eta,\eta)\neq0\), the decay rate is twice that of \(g(t)\).
\end{corollary}

Physically, the corollary gives the two-sided local counterpart of the preceding continuity statement. If \(L(\eta)\neq0\), the von Neumann witness and \(g(t)\) are comparable in magnitude near the plateau and therefore inherit the same exponential decay rate. If \(L(\eta)=0\), the linear response vanishes The leading correction is then quadratic in \(g\), and when \(M(\eta,\eta)\neq0\) it decays twice as fast. These conclusions are local, since they require the path to remain in the same support face and the expansion \eqref{local:second} to apply. In particular, they do not assert that \(L(\eta)\) is generically nonzero, nor do they provide a global decay theorem away from the plateau.

\begin{proposition}[Higher-order local response]\label{prop:localhigher}
Under the conditions of Proposition~\ref{prop:local}, the function
\(s\mapsto F(\rho_0+s\eta)\) is real analytic near \(s=0\). For \(n\ge1\),
\begin{equation}\label{local:higherder}
\frac{d^n}{ds^n}F(\rho_0+s\eta)\Big|_{s=0}
=\sum_X\sigma_X\,n!\sum_{i_0,\ldots,i_{n-1}}
f^{[n]}\!\left(\lambda_{i_0}^X,\lambda_{i_0}^X,
\lambda_{i_1}^X,\ldots,\lambda_{i_{n-1}}^X\right)
(\eta_X)_{i_0i_1}\cdots(\eta_X)_{i_{n-1}i_0},
\end{equation}
where \(f(x)=-x\ln x\), \(\rho_{0,X}|_{\operatorname{supp}}=\sum_i\lambda_i^X|i\rangle\langle i|\),
and \(f^{[n]}\) is the \(n\)-th divided difference of \(f\) (with continuous
confluent limits). In particular, for \(n=1,2\) this reduces to
\(L\) and \(M\) above.
\end{proposition}
\begin{proof}
The entropy is analytic in \(s\) on the support face. The stated formula is the
standard divided-difference formula for the \(n\)-th derivative of
\(\Tr f(A+sB)\), applied to each marginal and combined with the signs
\(\sigma_X\). For distinct eigenvalues it follows from the resolvent
expansion
\[
\Tr f(A+sB)=\frac{1}{2\pi\ii}\oint f(z)\Tr(z-A-sB)^{-1}\dd z;
\]
the confluent cases follow by continuity.
\end{proof}

If the first nonzero derivative in Eq.~\eqref{local:higherder} is of order
\(k\), and the path is the exact affine ray
\(\Upsilon(t)=\Upsilon_\infty+g(t)\eta\) with
\(g(t)=C e^{-\lambda t}(1+o(1))\), then the leading rate is \(k\lambda\).
For a general path \(\Upsilon(t)=\Upsilon_\infty+g(t)\eta+R(t)\) with
\(R(t)=O(g(t)^2)\), the \(O(g^2)\) correction contributes
\(L(R)\) at second order and modifies higher-order coefficients. Therefore
\(L=M=0\) alone does not determine a cubic or higher rate. A sufficient
condition for the affine rate \(k\lambda\) is that the path stays in the same
support face and \(R(t)=o(g(t)^k)\), together with the vanishing of the first
\(k-1\) derivatives and a nonzero \(k\)-th derivative in
Eq.~\eqref{local:higherder}.

\subsection{Haar-random interactions: conditional channel and full process tensor}\label{S8}
To provide an  analytically tractable check of the results of the preceding sections, we now compute the OTOT correlations for the simplest chaotic ensemble, namely a Haar-random interaction between the probe and the system. This is the model studied numerically in Ref.~\cite{Zonnios}, where it was found that the QMI in the channels $a_i\!\to\!b_o$ and $b_i\!\to\!c_o$ decays as a power law in the system dimension, while the non-Markovian correlations approach a finite plateau as the system dimension grows. Our computation reproduces both the local channel decay and the full-process plateau analytically and clarifies the role of the average versus the typical realization.

Let the probe $P$ have dimension $2$ and the system $S$ have dimension $d$, so that $U$ is Haar-random on $\mathbb C^D$ with $D=2d$. The probe's reduced channel is obtained by tracing out the system,
\begin{equation}\label{haar:channel}
\Phi[\rho_P]=\tr_S\big[U(\rho_P\otimes\rho_S)U^\dagger\big],
\qquad
\rho_S=\tfrac1d\mathbb{I}_S .
\end{equation}
Equation~\eqref{haar:channel} is the forward channel which maps the probe input \(a_i\) to the intermediate output \(b_o\) after one forward interaction with the system. The backward channel, from \(b_i\) to \(c_o\), is obtained by reversing the circuit. A scalar measure of how much of the probe input survives in the forward output is the purity
\begin{equation}\label{haar:purity}
P_\Phi\coloneqq\tr\big[\Phi[\rho]^2\big],
\qquad
\rho=\ket{\psi}\!\bra{\psi}.
\end{equation}
For a qubit, \(P_\Phi\in[1/2,1]\). The value \(P_\Phi=1\) corresponds to a unitary channel that preserves the input state, while \(P_\Phi=1/2\) corresponds to a completely depolarizing channel whose output is maximally mixed. Thus the purity measures how far the output is from the maximally mixed state and how much of the input survives in the probe.

\begin{proposition}\label{prop:haar}
\begin{equation}\label{haar:result}
\Eb_U[P_\Phi]=\frac12+\frac{3}{2(4d^2-1)}
=\frac12+\frac{3}{8d^2}+O(d^{-4}).
\end{equation}
\end{proposition}

\begin{proof}
See Appendix \ref{AppC}.
\end{proof}

The purity result \eqref{haar:result} concerns the forward channel. To locate the non-Markovian content, we compute the exact Haar average of the $B$-conditioned Choi state itself. We use the Haar second moment in the sandwich form
\begin{equation}\label{haar:sandwich}
\Eb\big[UAU^\dagger BUCU^\dagger\big]
=\frac{\tr(A)\tr(C)\,B+\tr(B)\tr(AC)\,\mathbb{I}}{L^2-1}
-\frac{\tr(AC)\,B+\tr(A)\tr(B)\tr(C)\,\mathbb{I}}{L(L^2-1)},
\end{equation}
valid for Haar $U$ on $\mathbb C^L$ and fixed $A,B,C$. It reduces to $B$ for $A=C=\mathbb{I}$.

\begin{lemma}[Exact Haar average of the conditional channel Choi state]\label{lem:haar-choi}
For $U$ Haar on $\mathbb C^{2d}$ and the $B$-conditioned OTOT Choi state \eqref{otot:choiB2} with $B=\sigma_z$,
\begin{equation}\label{haar-choi}
\overline{\Upsilon}^{a_ic_o|B}
=(1+\varepsilon)\frac{\mathbb{I}_4}{4}-\varepsilon\,\ket{\Phi^+}\!\bra{\Phi^+},
\qquad
\varepsilon=\frac{1}{4d^2-1},
\end{equation}
with $\ket{\Phi^+}$ the maximally entangled probe state. The leading term is the maximally mixed state, which is the depolarizing Markovian channel, and the subleading term is the Bell projector, entering with the unitarity minus sign and weight $O(d^{-2})=O(L^{-2})$. The average state is separable for all $d$.
\end{lemma}

\begin{proof}
Let
\begin{equation}\label{Z}
Z_t\coloneqq U(\sigma_z\otimes\mathbb I)U^\dagger,
\qquad
\Lambda[X]\coloneqq
\tr_S\big[Z_t(X\otimes\rho_S)Z_t^\dagger\big].
\end{equation}
In Eq.~\eqref{haar:sandwich} take \(A=C=\sigma_z\otimes\mathbb I\) and \(B=X\otimes\rho_S\). Then
\begin{equation}
\tr A=\tr C=0,
\qquad
\tr(AC)=\tr(\mathbb I_{PS})=L=2d,
\qquad
\tr B=\tr X.
\end{equation}
The sandwich formula therefore gives
\begin{equation}
\Eb\big[Z_t(X\otimes\rho_S)Z_t^\dagger\big]
=\frac{L\,\tr(X)}{L^2-1}\,\mathbb I_P\otimes\mathbb I_S
-\frac{X\otimes\rho_S}{L^2-1}.
\end{equation}
Tracing over the system and using \(\tr\mathbb I_S=d\) and \(\tr\rho_S=1\),
\begin{equation}
\Eb[\Lambda[X]]
=\frac{Ld\,\tr(X)}{L^2-1}\,\mathbb I_P
-\frac{X}{L^2-1}
=\frac{2d^2}{4d^2-1}\tr(X)\,\mathbb I_P-\frac{X}{4d^2-1}.
\end{equation}
The normalized maximally entangled probe state is
\begin{equation}
\ket{\Phi^+}=\frac1{\sqrt2}\sum_p\ket{p}\otimes\ket{p},
\end{equation}
so the Choi state is
\begin{equation}
\Upsilon^{a_ic_o|B}
=\frac12\sum_{pq}\ket{p}\!\bra{q}\otimes
\Lambda\big[\ket{p}\!\bra{q}\big].
\end{equation}
After Haar averaging and using \(\tr(\ket{p}\!\bra{q})=\delta_{pq}\),
\begin{equation}
\begin{aligned}
\overline{\Upsilon}
&=\frac12\sum_{pq}\ket{p}\!\bra{q}\otimes
\left[
\frac{2d^2}{4d^2-1}\delta_{pq}\,\mathbb I_P
-\frac{1}{4d^2-1}\ket{p}\!\bra{q}
\right]\\
&=\frac{d^2}{4d^2-1}\,\mathbb I_P\otimes\mathbb I_P
-\frac{1}{2(4d^2-1)}
\sum_{pq}\ket{p}\!\bra{q}\otimes\ket{p}\!\bra{q}.
\end{aligned}
\end{equation}
Using
\begin{equation}
\sum_{pq}\ket{p}\!\bra{q}\otimes\ket{p}\!\bra{q}
=\ket{\Omega}\!\bra{\Omega},
\qquad
\ket{\Omega}\!\bra{\Omega}=2\ket{\Phi^+}\!\bra{\Phi^+},
\end{equation}
gives
\begin{equation}
\overline{\Upsilon}
=\frac{d^2}{4d^2-1}\mathbb I_4-\frac{1}{4d^2-1}\ket{\Phi^+}\!\bra{\Phi^+}.
\end{equation}
Since \(d^2=(1+\varepsilon)(4d^2-1)/4\), this is Eq.~\eqref{haar-choi}.
\end{proof}

\begin{proposition}\label{cor:haar-scaling}
The average state \eqref{haar-choi} is a separable Werner state with eigenvalues
\begin{equation}
\lambda_{\Phi}=\frac{1-3\varepsilon}{4},
\qquad
\lambda_{\perp}=\frac{1+\varepsilon}{4},
\end{equation}
where $\lambda_{\perp}$ is threefold degenerate. Its R\'enyi--2 mutual information is
\begin{equation}\label{haar:I2}
I_2(a_i{:}c_o|B)=\ln(1+3\varepsilon^2)=O(d^{-4}).
\end{equation}
Haar concentration further gives
\begin{equation}\label{haar-conc}
\Eb\big[\|\Upsilon_U-\overline{\Upsilon}\|_1\big]=O(d^{-1/2}),
\qquad\text{hence}\qquad
\Eb\big[I(a_i{:}c_o|B)\big]\le O(d^{-1/2})\xrightarrow{d\to\infty}0 .
\end{equation}
\end{proposition}

\begin{proof}
Since
\begin{equation}
\overline{\Upsilon}
=(1+\varepsilon)\frac{\mathbb I_4}{4}-\varepsilon\ket{\Phi^+}\!\bra{\Phi^+},
\end{equation}
it can be written as a Werner state \cite{Werner}
\begin{equation}
\overline{\Upsilon}=p\ket{\Phi^+}\!\bra{\Phi^+}+(1-p)\frac{\mathbb{I}_4}{4},
\qquad
p=-\varepsilon.
\end{equation}
The Bell projector has eigenvalue \(1\) on \(\ket{\Phi^+}\) and eigenvalue \(0\) on the three-dimensional orthogonal complement, while \(\mathbb I_4/4\) has eigenvalue \(1/4\). Hence
\begin{equation}
\lambda_{\Phi}
=p+\frac{1-p}{4}
=\frac{1+3p}{4}
=\frac{1-3\varepsilon}{4},
\end{equation}
and
\begin{equation}
\lambda_{\perp}
=\frac{1-p}{4}
=\frac{1+\varepsilon}{4},
\end{equation}
with \(\lambda_\perp\) threefold degenerate. 

For a two-qubit Werner state \cite{Werner}, separability is equivalent to
\begin{equation}
-\frac13\le p\le\frac13.
\end{equation}
Since \(d\ge1\),
\begin{equation}
0<\varepsilon=\frac1{4d^2-1}\le\frac13,
\end{equation}
and therefore
\begin{equation}
-\frac13\le p=-\varepsilon\le0\le\frac13.
\end{equation}
The average state is separable for every \(d\).

The purity follows from the eigenvalues:
\begin{equation}
\tr\overline{\Upsilon}^2
=\lambda_{\Phi}^2+3\lambda_{\perp}^2
=\frac{(1-3\varepsilon)^2+3(1+\varepsilon)^2}{16}
=\frac{1+3\varepsilon^2}{4}.
\end{equation}
The partial trace of the Bell projector over either qubit is \(\mathbb I_2/2\), and the partial trace of \(\mathbb I_4/4\) is also \(\mathbb I_2/2\). Hence
\begin{equation}
\overline{\Upsilon}_{a_i}=\overline{\Upsilon}_{c_o}
=\frac{\mathbb I_2}{2},
\qquad
\tr\overline{\Upsilon}_{a_i}^2
=\tr\overline{\Upsilon}_{c_o}^2
=\frac12.
\end{equation}
The corresponding R\'enyi--2 entropies are
\begin{equation}
S_2(a_i)=S_2(c_o)=\ln2,
\qquad
S_2(a_ic_o)
=-\ln\frac{1+3\varepsilon^2}{4}
=2\ln2-\ln(1+3\varepsilon^2).
\end{equation}
Therefore
\begin{equation}
\begin{aligned}
I_2(a_i{:}c_o|B)
&=S_2(a_i)+S_2(c_o)-S_2(a_ic_o)\\
&=2\ln2-\left[2\ln2-\ln(1+3\varepsilon^2)\right]\\
&=\ln(1+3\varepsilon^2).
\end{aligned}
\end{equation}
For small \(\varepsilon\),
\begin{equation}
\ln(1+3\varepsilon^2)
=3\varepsilon^2+O(\varepsilon^4)
=O(d^{-4}).
\end{equation}

For the concentration bound, let
\begin{equation}
f(U)\coloneqq
\left\|\Upsilon_U-\overline{\Upsilon}\right\|_1.
\end{equation}
The map \(U\mapsto\Upsilon_U\) is Lipschitz with respect to the Hilbert--Schmidt metric on \(U(2d)\): there is a constant \(L\), independent of \(d\), such that
\begin{equation}
\left\|\Upsilon_U-\Upsilon_V\right\|_1
\le L\left\|U-V\right\|_2
\end{equation}
for all \(U,V\in U(2d)\), where \(\|A\|_2=(\tr A^\dagger A)^{1/2}\). The output norm is the trace norm, which is the natural distance for density matrices.

To verify the Lipschitz estimate, set \(A_0=\sigma_z\otimes\mathbb I\) and \(\Delta Z=Z_U-Z_V\), with $Z$ defined in \eqref{Z}. 
Then
\begin{equation}
\Delta Z
=(U-V)A_0U^\dagger+VA_0(U^\dagger-V^\dagger),
\end{equation}
so
\begin{equation}
\|\Delta Z\|_\infty
\le 2\|U-V\|_\infty
\le 2\|U-V\|_2.
\end{equation}
Let \(X_{pq}=\ket{p}\!\bra{q}\otimes\rho_S\), so that \(\|X_{pq}\|_1=1\). Using
\begin{equation}
\begin{aligned}
Z_UX_{pq}Z_U^\dagger-Z_VX_{pq}Z_V^\dagger
&=\Delta Z\,X_{pq}Z_V^\dagger
+Z_U X_{pq}\Delta Z^\dagger
\end{aligned}
\end{equation}
and the contractivity of the partial trace,
\begin{equation}
\left\|\Upsilon_U-\Upsilon_V\right\|_1
\le 4\left\|\Delta Z\right\|_\infty
\le 8\left\|U-V\right\|_2.
\end{equation}

L\'evy's lemma \cite{Ledoux} for Haar \(U(D)\) gives a Gaussian tail for \(f(U)-\Eb f\), and hence
\begin{equation}
\Eb\big[f(U)\big]=O(D^{-1/2})=O(d^{-1/2}).
\end{equation}
Near the average state, the conditional mutual information is Lipschitz in the state with respect to trace distance at fixed local dimension, through the Fannes--Audenaert continuity inequality \cite{Fannes,Audenaert}. Outside a fixed neighborhood of the average state, the conditional mutual information is bounded by \(2\ln2\), and the Gaussian tail is exponentially small; this region therefore contributes only a negligible term to the \(O(d^{-1/2})\) mean. Consequently
\begin{equation}
\Eb\big[I(a_i{:}c_o|B)\big]
\lesssim
\Eb\big[f(U)\big]
+I(a_i{:}c_o|B)\big|_{\overline{\Upsilon}}
=O(d^{-1/2}),
\end{equation}
where the last term is \(O(d^{-4})\). Indeed, expanding the von Neumann entropy
\(S(\overline{\Upsilon})=-\sum_i\lambda_i\ln\lambda_i\) about the maximally mixed point gives
\(S(\overline{\Upsilon})=\ln4+O(\varepsilon^2)\), and hence
\(I(a_i{:}c_o|B)|_{\overline{\Upsilon}}=O(\varepsilon^2)=O(d^{-4})\).
This proves the concentration statement.
\end{proof}

The conditional state \eqref{haar-choi} is the Choi state of the conditional probe channel at $B=\sigma_z$, but not the full OTOT, which retains the intermediate wires $b_i,b_o$. To locate the plateau reported in Ref.~\cite{Zonnios}, we average the full process tensor. For a probe superoperator $X$, let $u_X$ be its trace in superoperator space and $w_X=\tr[X(\mathbb I_P)]$. The adjoint superoperator twirl is
\begin{equation}\label{haar:supertwirl}
\Eb\big[U^\dagger(X\otimes\mathrm{id}_S)U\big]
=\alpha_d(X)\,\mathrm{id}_{PS}+\beta_d(X)\,\mathcal R_{PS},
\end{equation}
where $\mathcal R_{PS}(Y)=\tr(Y)\mathbb I_{PS}$ is the replacement channel and
\begin{equation}\label{haar:alphabeta}
\alpha_d(X)=\frac{d^2u_X-w_X/2}{4d^2-1},
\qquad
\beta_d(X)=\frac{d(2w_X-u_X)}{2(4d^2-1)}.
\end{equation}
This is the operator-space form of the same Haar second moment as Eq.~\eqref{haar:sandwich}; a derivation is given in Appendix~\ref{AppC}. Applying Eq.~\eqref{haar:supertwirl} to the intermediate intervention, expanding the process tensor, and tracing the dummy output wire $a_o$ gives the exact four-party average state of the full OTOT.

\begin{lemma}[Full Haar-averaged OTOT]\label{lem:haar-full}
Let $b=(b_i,b_o)$ and $ac=(a_i,c_o)$, and let $\Phi_b$ and $\Phi_{ac}$ be the Bell projectors on the two pairs. After tracing the dummy wire $a_o$, the Haar-average full OTOT state is
\begin{equation}\label{haar:full}
\tau_d=\frac{1}{4d^2-1}\left[
d^2\Phi_b\otimes\Phi_{ac}
-\frac{d^2}{4}\Phi_b\otimes\mathbb I_{ac}
-\frac14\mathbb I_b\otimes\Phi_{ac}
+\frac{d^2}{4}\mathbb I_b\otimes\mathbb I_{ac}
\right].
\end{equation}
Its spectrum is
\begin{equation}\label{haar:fullspec}
\left\{\frac14,\ \left(\frac{d^2}{4(4d^2-1)}\right)^{\!\times 9},\
\left(\frac{d^2-1}{4(4d^2-1)}\right)^{\!\times 3},\ 0^{\times 3}\right\}.
\end{equation}
As \(d\to\infty\),
\begin{equation}\label{haar:fullinf}
\tau_d\longrightarrow\tau_\infty
=\frac14\Phi_b\otimes\Phi_{ac}
+\frac1{16}(\mathbb I_b-\Phi_b)\otimes\mathbb I_{ac}.
\end{equation}
\end{lemma}
\begin{proof}
Let $N=4d^2-1$. The twirl \eqref{haar:supertwirl} replaces the Haar average of the intermediate probe channel by the two terms $\alpha_d\,\mathrm{id}_{PS}$ and $\beta_d\,\mathcal R_{PS}$. The OTOT contraction is linear in this intermediate channel, so we substitute both terms into the circuit and carry out the trace over $S$ and the trace over the dummy preparation output $a_o$. The remaining four wires are grouped into $b=(b_i,b_o)$ and $ac=(a_i,c_o)$.

Using the maximally entangled projector $\Phi=|\Phi^+\rangle\langle\Phi^+|$, whose partial traces are maximally mixed and whose trace is one, and collecting the four independent tensor structures gives
\[
N\tau_d
=d^2\Phi_b\otimes\Phi_{ac}
-\frac{d^2}{4}\Phi_b\otimes\mathbb I_{ac}
-\frac14\mathbb I_b\otimes\Phi_{ac}
+\frac{d^2}{4}\mathbb I_b\otimes\mathbb I_{ac}.
\]
This is precisely Eq.~\eqref{haar:full}. As a check of the normalization, use \(\tr\Phi_b=\tr\Phi_{ac}=1\) and \(\tr\mathbb I_b=\tr\mathbb I_{ac}=4\):
\[
\tr(N\tau_d)
=d^2-\frac{d^2}{4}\cdot4-\frac14\cdot4+\frac{d^2}{4}\cdot16
=4d^2-1=N,
\]
so \(\tr\tau_d=1\).

To obtain the spectrum, set
\[
P_b=\Phi_b,\qquad Q_b=\mathbb I_b-\Phi_b,
\qquad
P_{ac}=\Phi_{ac},\qquad Q_{ac}=\mathbb I_{ac}-\Phi_{ac}.
\]
Because $\Phi$ is a rank-one projector on a four-dimensional space, \(P_b\) and \(P_{ac}\) have rank one, while \(Q_b\) and \(Q_{ac}\) have rank three. The four projectors \(P_b\otimes P_{ac}\), \(P_b\otimes Q_{ac}\), \(Q_b\otimes P_{ac}\), and \(Q_b\otimes Q_{ac}\) are mutually orthogonal and decompose the full \(16\)-dimensional space. Substituting \(\mathbb I_b=P_b+Q_b\) and \(\mathbb I_{ac}=P_{ac}+Q_{ac}\) in the displayed expression for \(N\tau_d\) yields
\[
N\tau_d=\Bigl(d^2-\frac14\Bigr)P_b\otimes P_{ac}
+0\,P_b\otimes Q_{ac}+\frac{d^2-1}{4}\,Q_b\otimes P_{ac}
+\frac{d^2}{4}\,Q_b\otimes Q_{ac}.
\]
Hence the eigenvalues are
\[
\frac14\quad(\text{multiplicity }1),\qquad
0\quad(\times3),\qquad
\frac{d^2-1}{4N}\quad(\times3),\qquad
\frac{d^2}{4N}\quad(\times9),
\]
which is Eq.~\eqref{haar:fullspec}; in particular $\tau_d\succeq0$.

Finally, divide by $N=4d^2-1$ and let $d\to\infty$. Then
\[
\frac{d^2}{N}\to\frac14,
\qquad
\frac{d^2}{4N}\to\frac1{16},
\qquad
\frac{d^2-1}{4N}\to\frac1{16},
\]
so the $P_b\otimes Q_{ac}$ block vanishes and the other two non-Bell blocks combine into \(Q_b\otimes\mathbb I_{ac}/16\). Therefore
\[
\tau_d\longrightarrow
\frac14\Phi_b\otimes\Phi_{ac}
+\frac1{16}(\mathbb I_b-\Phi_b)\otimes\mathbb I_{ac}
=\tau_\infty,
\]
which is Eq.~\eqref{haar:fullinf}.
\end{proof}

In the limit state \eqref{haar:fullinf}, the marginals entering the entropic correlations are maximally mixed, and $S(\tau_\infty)=\frac72\ln2$. Consequently
\begin{equation}\label{haar:plateau}
I(a_ib_o{:}b_ic_o)\big|_{\tau_\infty}
=2\ln4-S(\tau_\infty)
=\frac12\ln2,
\qquad
I(a_i{:}c_o|b_ib_o)\big|_{\tau_\infty}
=\frac12\ln2.
\end{equation}
At finite $d$, the average-state mutual information is $I_d^{\mathrm{avg}}=4\ln2-S(\tau_d)$, and the same Lipschitz argument as in Proposition~\ref{cor:haar-scaling} gives
\begin{equation}\label{haar:fullconc}
\Eb\big[I(a_ib_o{:}b_ic_o)\big]
=I_d^{\mathrm{avg}}+O(d^{-1/2})\xrightarrow[d\to\infty]{}\frac12\ln2,
\end{equation}
with the analogous statement for the conditional mutual information. Thus the full process tensor retains an order-one global non-Markovian plateau.  The conditional result \eqref{haar-choi} and the full result \eqref{haar:full} refer to different partitions: \eqref{haar-choi} is the local butterfly signal $I(a_i{:}c_o|B)$, while \eqref{haar:plateau} is the global correlation between the two channels.

To test whether the plateau in Eq.~\eqref{haar:plateau} is a depth effect, consider \(n\) independent global Haar layers with product \(V_n=U_n\cdots U_1\). Because \(V_n\) is itself Haar, every Haar-averaged OTOT state and correlation depends on the layers only through \(V_n\) and is independent of \(n\), coinciding with the one-step result. The plateau therefore already exists in the maximally scrambled single-step limit.
The bound applies to the connected correction to the conditioned probe channel and its OTOC reduction. The persistent plateau is a global correlation of the full process tensor and lies outside this scope. A genuine depth parameter requires local gates, fresh ancillas, or multiple interventions at distinct times. The plateau is therefore a large-\(d\) memory effect of the full process tensor, instead of a depth effect within the global-Haar ensemble.

Taken together, the exact calculation identifies two distinct objects. The conditional channel \eqref{haar-choi} becomes the separable Werner state with $O(d^{-4})$ R\'enyi--2 mutual information, and its average conditional mutual information vanishes as $d\to\infty$. The full process tensor \eqref{haar:full}, on the other hand, retains the global correlation \eqref{haar:plateau}. The ETH bound of Secs.~\ref{S5}--\ref{S6} concerns the connected correction to the conditional channel and its OTOC reduction, which does not assert that all global OTOT correlations vanish. The exact Haar result makes explicit which reduction becomes Markovian in the ensemble average and which global correlation survives at large dimension. The present calculation checks the OTOT observables to which that bound is applied.

\section{Examples}\label{S9}
We consider two finite-time numerical examples of the bound. The first is the spin-coupled quantum kicked rotor (QKR), which provides a controlled Floquet setting ranging from regular to chaotic dynamics. The second is a mixed-field Ising chain, which provides a many-body ETH benchmark for the same OTOT construction. In both cases the OTOT sensitivity supplies an operational decay rate, which we compare with the two theoretical upper bounds.

\subsection{Quantum kicked rotor}\label{S9:qkr}

The spin-coupled QKR of Ref.~\cite{Zonnios} is a single-particle Floquet system with a rotor degree of freedom and a two-level spin. The rotor is the system, and the spin is the probe in the OTOT construction. The QKR is a standard model of quantum chaos \cite{Chirikov,Fishman}, and its OTOC dynamics has been studied in Refs.~\cite{Rozenbaum,GarciaMata}. 

On the first Brillouin zone, the Floquet operator for one period $\tau$ is
\begin{equation}\label{qkr:U}
U_{0,\tau}=e^{-\ii\hbar_{\rm eff}\hat H_F}\,e^{-\ii(k/\hbar_{\rm eff})\hat H_K},
\qquad
\hat H_F=-\tfrac12\tfrac{\partial^2}{\partial\theta^2}\otimes\sigma_0,
\qquad
\hat H_K=\sum_{i=0}^3 V_i(\theta)\otimes\sigma_i,
\end{equation}
with the potentials $\{V_0=\cos\theta,\ V_j=v_j\sin(j\theta)\}$ and
$(v_1,v_2,v_3)=(0.1,0.2,0.3)$. We set $\hbar_{\rm eff}=1$ and use $k$ as the dimensionless kicking strength. The term $\hat H_F$ is the free-rotor part, while $\hat H_K$ is the kick operator, which couples the rotor coordinate $\theta$ to the spin. In the momentum basis
$m\in[-N+1,N]$, with $r=m-m'$, the matrix elements are
\begin{align}
H_F^{mm'}&=\tfrac{m^2}{2}\,\delta_{r,0},\nonumber\\
H_K^{mm'\,00}&=\tfrac12[\delta_{r,1}+\delta_{r,-1}+\ii v_3\delta_{r,3}-\ii v_3\delta_{r,-3}],\nonumber\\
H_K^{mm'\,01}&=\tfrac12[\ii v_1\delta_{r,1}-\ii v_1\delta_{r,-1}-v_2\delta_{r,-2}+v_2\delta_{r,2}],\nonumber\\
H_K^{mm'\,10}&=\tfrac12[\ii v_1\delta_{r,1}-\ii v_1\delta_{r,-1}+v_2\delta_{r,-2}-v_2\delta_{r,2}],\nonumber\\
H_K^{mm'\,11}&=\tfrac12[\delta_{r,1}+\delta_{r,-1}+\ii v_3\delta_{r,-3}-\ii v_3\delta_{r,3}].
\end{align}
The two spin indices are denoted by $0,1$. The parameter $k$ controls the transition from regular dynamics at $k=0.1$ to chaotic dynamics at $k=5$; the case $k=1$ is intermediate.

Because the driven rotor has no disorder, it heats toward infinite temperature, and the conformal bounds of Sec.~\ref{S6} would become trivial. To retain a finite-energy initial state, we prepare the rotor in the canonical state of the free rotor,
\begin{equation}\label{qkr:rho}
\rho_S(\beta)=\frac{e^{-\beta\hat H_0}}{Z_0},
\qquad
\hat H_0=\tfrac12\hat p^2,
\qquad
Z_0=\Tr e^{-\beta\hat H_0},
\end{equation}
with $\beta=1$. For this state
\begin{equation}
\langle\hat H_0\rangle
=\frac{1}{2}\frac{\sum_m m^2 e^{-\beta m^2/2}}{\sum_m e^{-\beta m^2/2}}
\simeq0.5000,
\end{equation}
so the effective inverse temperature $1/(2\langle\hat H_0\rangle)$ is approximately unity. Following the Choi representation, the probe input is contracted with half of the maximally entangled state $\psi^+$. We evolve forward with $U_{0,\tau}^n$, apply the butterfly operation $B=e^{-\ii\phi\sigma_z}$ to the probe, evolve backward with $U_{0,\tau}^{\dagger n}$, and form the conditioned Choi state \eqref{otot:choiB2} at $\phi=\pi/2$. The sensitivity is
\begin{equation}\label{qkr:Delta}
\Delta(n)=\frac{I(a_i:c_o|B)_{\phi=\pi/2}}{2\ln2},
\end{equation}
where $n=t/\tau$ is the number of Floquet periods.

\begin{figure}[t]
  \centering
  \includegraphics[width=0.95\textwidth]{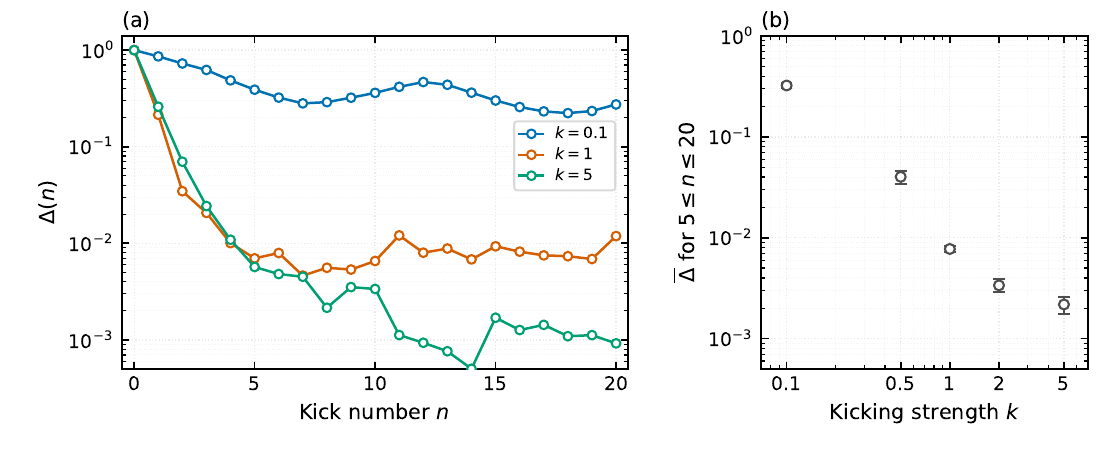}
  \caption{OTOT sensitivity $\Delta(n)$ for the spin-coupled quantum kicked rotor of Eq.~\eqref{qkr:U}. (a) $\Delta(n)$ as a function of the number $n=t/\tau$ of Floquet periods for $k=0.1$ (blue), $k=1$ (orange), and $k=5$ (green). The system is initialized in the thermal state \eqref{qkr:rho} at $\beta=1$, the probe input is contracted with half of the maximally entangled state, and the momentum space is truncated at $N=256$. Both vertical axes are logarithmic. (b) Mean value of $\Delta(n)$ over the interval $5\le n\le20$ as a function of $k$, with error bars showing the standard error of the mean. The late-time residual decreases monotonically with $k$. The regular case $k=0.1$ retains a large residual and shows revivals, while the chaotic cases $k=1$ and $k=5$ decay rapidly. The $k=5$ data are used below for the exponential fit that yields the operational rate entering the bound comparison.}
  \label{fig:qkr}
\end{figure}

The numerical simulation uses $N=256$, i.e. 512 rotor momenta; the spin doubles the Hilbert-space dimension. The Choi state is obtained from
\begin{equation}\label{qkr:choi}
\Upsilon_n=\tr_S Z_n(\psi^+\otimes\rho_S)Z_n^\dagger,
\qquad
Z_n=U_{0,\tau}^n(\sigma_z\otimes I)U_{0,\tau}^{\dagger n}.
\end{equation}
The partial trace is taken over the rotor in the momentum basis. The results are shown in Fig.~\ref{fig:qkr}.

In the regular regime $k=0.1$, the process is approximately reversible and $\Delta(n)$ remains large, with oscillations reflecting the finite spectrum and momentum cutoff. As the kicking strength is increased, the sensitivity to the butterfly operation grows and the late-time residual decreases. The regular case therefore serves as a control, while the chaotic cases show rapid decay. Figure~\ref{fig:qkr}(b) shows the mean residual over $5\le n\le20$; it decreases monotonically with $k$.

\begin{figure}[t]
  \centering
  \includegraphics[width=0.95\textwidth]{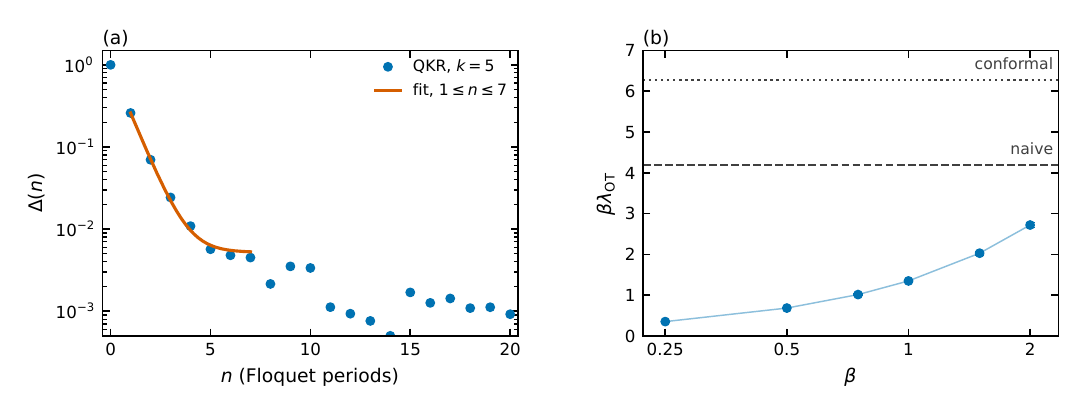}
  \caption{Numerical extraction of the OTOT rate in the spin-coupled QKR. (a) OTOT sensitivity \(\Delta(n)\) for \(k=5\) and \(\beta=1\), shown for \(n=0,\dots,20\) (points), and the fit \(A e^{-\lambda_{\mathrm{OT}}n}+c\) over \(1\le n\le7\) (line). (b) Fitted \(\beta\lambda_{\mathrm{OT}}\) from the same fit for \(\beta=0.25,0.5,0.75,1,1.5,2\), compared with the conditional MSS-matching bounds \(4\pi/3\simeq4.19\) and \(2\pi\simeq6.28\).}
  \label{fig:qkrbound}
\end{figure}

For the chaotic case $k=5$, we extract an operational value of $\lambda_{\mathrm{OT}}$ from the early decay. At leading order the entropic witness inherits the connected rate of the kernel (Sec.~\ref{S7}), so the fitted exponent provides a numerical estimate of $\lambda_{\mathrm{OT}}$. We fit
\begin{equation}
\Delta(n)=A e^{-\lambda_{\mathrm{OT}}n}+c
\end{equation}
over the early-time window $1\le n\le7$, before the late-time residual. The fit gives
\begin{equation}
\lambda_{\mathrm{OT}}\simeq1.35\pm0.03,
\qquad
A\simeq0.980,
\qquad
c\simeq0.0052,
\end{equation}
with $R^2\simeq0.9998$. In the dimensionless units of Eq.~\eqref{qkr:U}, the period is $\tau=1$, so this rate per Floquet period is also the rate per unit time that enters the bound. The initial state has $\beta=1$; evaluating the two conditional MSS-matching upper bounds of Corollary~\ref{cor:Cgbound} at this temperature gives
\begin{equation}
\lambda_{\mathrm{OT}}\le\frac{4\pi}{3\beta}\simeq4.19,
\qquad
\lambda_{\mathrm{OT}}\le\frac{2\pi}{\beta}\simeq6.28.
\end{equation}
In dimensionless form,
\begin{equation}
\beta\lambda_{\mathrm{OT}}\simeq1.35\pm0.03
<\frac{4\pi}{3}\simeq4.19
<2\pi\simeq6.28.
\end{equation}
Thus this finite-time example lies inside both conditional MSS-matching upper bounds, and hence inside the weaker baseline bounds. The fitted value is stable when the early-time fit window is varied. Repeating the same fit at $\beta=0.25,0.5,0.75,1,1.5,2$ gives rates between \(1.35\) and \(1.41\), with fit errors below \(0.04\); all corresponding \(\beta\lambda_{\mathrm{OT}}\) values lie below both conditional bounds and hence below the baseline bounds (Fig.~\ref{fig:qkrbound}).

This is a finite-time Floquet estimate rather than a prethermal determination of the bound. The drive does not provide a controlled effective temperature and a separation of the time scales $t_d\ll t\ll t_s$. A prethermal Floquet protocol with these properties \cite{Mori,Bukov} would provide a more stringent experimental test.

\subsection{Many-body benchmark: Mixed-field Ising chain}\label{S9:ising}

The QKR is a single-particle Floquet system. To test the same OTOT construction in a genuine many-body ETH setting, we use the open mixed-field Ising chain
\begin{equation}\label{ising:H}
H=-J\sum_{i=0}^{8}Z_iZ_{i+1}-h_x\sum_{i=0}^{9}X_i-h_z\sum_{i=0}^{9}Z_i,
\end{equation}
with $J=1$, $h_x=1.05$, and $h_z=0.3$. Site $0$ is the probe, and sites $1,\dots,9$ form the system. The system Hamiltonian $H_S$ is the restriction of $H$ to sites $1,\dots,9$; the probe-system interaction is the boundary bond $-JZ_0Z_1$. The system is prepared in the thermal state
\begin{equation}\label{ising:rho}
\rho_S(\beta)=\frac{e^{-\beta H_S}}{\tr e^{-\beta H_S}},
\end{equation}
while the probe is prepared through the Bell state as in Eq.~\eqref{otot:choiB2}. The full evolution is $U_t=e^{-iHt}$, and the OTOT sensitivity is defined by the same normalized conditional mutual information as in Eq.~\eqref{qkr:Delta} with $B=\sigma_z$.

As a chaos diagnostic, we diagonalize $H_S$ in the reflection-parity sectors of the open chain. For the nine-spin system, the mean adjacent gap ratios are $0.5187$ in the even sector and $0.5057$ in the odd sector, compared with the GOE value $0.531$. These finite-size values show level repulsion and, together with the rapid decay of the OTOT sensitivity, support the chaotic ETH interpretation.

\begin{figure}[t]
  \centering
  \includegraphics[width=0.95\textwidth]{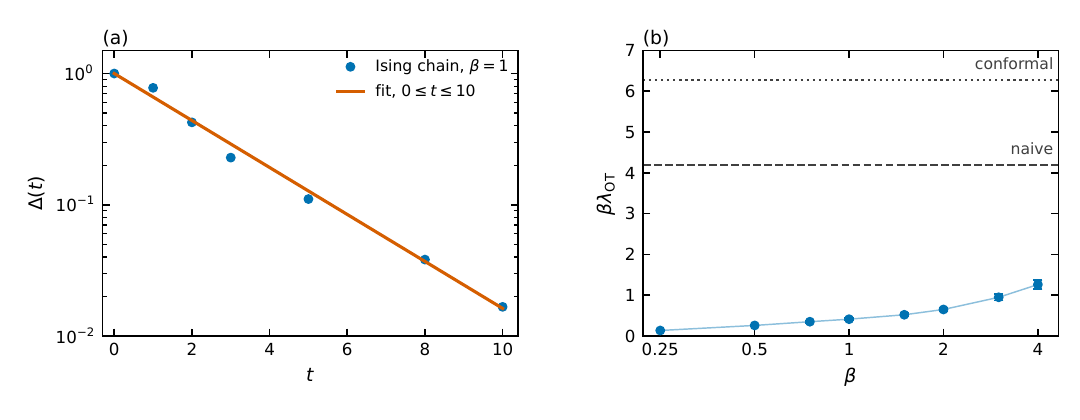}
  \caption{OTOT sensitivity and bound comparison for the mixed-field Ising chain of Eq.~\eqref{ising:H} with one probe spin and nine system spins. (a) $\Delta(t)$ at $\beta=1$ (points) and the fit $e^{-\lambda_{\mathrm{OT}}t}$ over $0\le t\le10$ (line). (b) $\beta\lambda_{\mathrm{OT}}$ for $\beta=0.25,0.5,0.75,1,1.5,2,3,4$, compared with the conditional MSS-matching bounds $4\pi/3\simeq4.19$ and $2\pi\simeq6.28$.}
  \label{fig:ising}
\end{figure}

Figure~\ref{fig:ising} shows the resulting OTOT sensitivity and its comparison with the two conditional MSS-matching bounds. For $\beta=1$, we fit
\begin{equation}
\Delta(t)=e^{-\lambda_{\mathrm{OT}}t},
\end{equation}
with the amplitude fixed by the normalization $\Delta(0)=1$, over $0\le t\le10$. The fit gives
\begin{equation}
\lambda_{\mathrm{OT}}\simeq0.41\pm0.03,
\qquad
R^2\simeq0.98,
\end{equation}
where time is measured in units of $1/J$. The state has $\beta=1$, so
\begin{equation}
\beta\lambda_{\mathrm{OT}}\simeq0.41<4\pi/3\simeq4.19<2\pi\simeq6.28.
\end{equation}
A temperature scan over $\beta=0.25,0.5,0.75,1,1.5,2,3,4$ is shown in Fig.~\ref{fig:ising}(b); all points satisfy both conditional MSS-matching upper bounds. The rate lies well inside both the baseline and conditional bounds; this is expected for a finite local spin chain, while saturating the bound requires a maximally chaotic large-$N$ system.

\section{Conclusion and discussion}\label{S10}
We have examined how the Murthy--Srednicki derivation of the MSS bound extends from a single OTOC to the OTOT. Two results are central. First, the MS argument uses a convergence estimate in a single frequency argument at a step where joint decay in all frequency arguments is required. Keeping these inputs separate, we have shown that under the operator-diagonal second-moment assumption and the effective analytic-strip and growth condition, the one-argument decay implied by finiteness of the equal-time fourth free cumulant yields the baseline bound \(3\pi/\beta\) for the conformal kernel and \(2\pi/\beta\) for the naive kernel. The uniform multi-frequency decay property \(\Cg\) is not a consequence of ETH alone or of the finite equal-time fourth free cumulant. When assumed, it sharpens these bounds to the MSS-matching conformal value \(2\pi/\beta\) and to \(4\pi/(3\beta)\) for the naive kernel. The baseline is therefore the main theorem, while the stronger bound is a corollary of \(\Cg\).

The second result is operational and rests on the operator-resolved cumulant expansion. Under the operator-diagonal second-moment assumption, the fourth-order ETH average admits an expansion in which the factorized terms are fixed by two-point functions and the connected kernel \(g\) carries the genuine four-point correlations. For the OTOC reduction of the OTOT, the leading non-Markovian correction to the conditioned Choi state is linear in \(g_{WVW^\dagger V^\dagger}\). The conditional mutual information of this state then supplies a new entropic witness of \(g\). Its R\'enyi--2 response is linear in \(g\) when the linear coefficient is nonzero, while its von Neumann version has a local two-sided expansion at positive-semidefinite plateaus that determines whether the leading response is linear, quadratic, or higher order along affine perturbations. These statements hold at leading order or locally on the support face, and they provide operational access to \(g\) within the stated approximations, rather than an exact linear measurement or a global entropy-decay theorem.

Several sharper results complement this picture. Positivity of the joint covariance forces dense smooth cross-covariances to satisfy \(\alpha_{ab}\ge1\), so the formal algebraic threshold is inaccessible in that class and the operator-diagonal reduction is generic at leading order. The generalized kernel \(\mathcal G_{WV}\) of Eq.~\eqref{cross:G} is defined as a primitive channel, with the conditional bound of Theorem~\ref{thm:generalized}. For completely monotone kernels whose one-variable decay rate is at least \(\beta/4\), the uniform multi-frequency property \(\Cg\) follows; one-variable estimates alone do not imply it. An explicit smooth cyclic counterexample confirms that even a coordinate-wise fourth free-cumulant tail with equal-time finiteness does not imply \(\Cg\) (Proposition~\ref{prop:pfkno-go}), although a microscopic ETH realization remains open. Finally, the specific product growth model is replaced by the effective analytic-strip and local-growth assumption \eqref{ass:ototstrip}, with the naive and conformal product profiles recovered as examples.

The exact Haar calculation separates two objects that are often conflated. The conditional channel averages to a separable Werner state with Bell weight \(O(d^{-2})\) and R\'enyi--2 mutual information \(O(d^{-4})\). A typical realization deviates from its average at the concentration scale \(O(d^{-1/2})\), so the ensemble-averaged conditional mutual information vanishes as \(d\to\infty\). The full OTOT process tensor retains, however, the global correlation \(I(a_ib_o{:}b_ic_o)\to\frac12\ln2\). This plateau is already present at one Haar step and is a large-\(d\) memory effect of the full process tensor rather than a depth effect: independent global Haar layers compose to Haar, so the one-step model is already the maximally scrambling limit. 

Several  problems remain to be investigated:
\begin{enumerate}
\item The status of the uniform multi-frequency decay property \(\Cg\) is the most important theoretical issue. The MSS-matching conformal bound relies on it, while the baseline bound does not. We have shown that it holds for completely monotone kernels with one-variable decay at least \(\beta/4\), and that one-variable estimates alone do not imply it. Proposition~\ref{prop:pfkno-go} rules out the functional implication, but a physical realization of the counterexample in a concrete ETH Hamiltonian remains open. In particular, the coordinate-wise \(q=4\) free-cumulant estimate of Ref.~\cite{PFK22} does not imply it.

\item Higher-order OTOCs and mixed cumulants remain largely unconstrained by the present four-point theorem. A joint Gaussian refinement of ETH would set every connected/free cumulant of order \(q\ge3\) to zero, including the four-point kernel \(g\), and remove the OTOC-growth mechanism, but ETH does not impose this refinement. A connected six-point kernel enters first in a six-leg process tensor and can obscure linear signatures of the operator cross-covariance, so higher-order OTOCs provide sharper diagnostics only when that background and the mixed lower-kernel products are controlled or subtracted. Bounds for higher-leg process tensors would additionally require new multi-frequency assumptions and a separate frequency budget.

\item A key concrete calculation is a full OTOT computation in the large-\(N\) SYK model \cite{SachdevYe}. The OTOC reduction is analytically saturated at \(\lambda_L=2\pi/\beta\) \cite{MaldacenaStanford}, but the probe-coupled OTOT is not controlled by this result. Finite-\(N\) exact diagonalization shows a finite-size plateau rather than a reliable \(\lambda_{\mathrm{OT}}\), so a controlled large-\(N\) calculation of the probe influence functional or of the OTOT kernel is needed.
\end{enumerate}
\section*{Acknowledgements} 
X.G. would like to thank Zhiqiang Huang for helpful discussions.
This work is supported by Yancheng Institute of Technology (xjr2024030). 
\appendix
\section{Fourier transform of the model and Paley--Wiener}\label{AppA}

This appendix records the construction of the time-reversal-symmetric interpolation, the Fourier transforms used in Secs.~\ref{S2:MS} and~\ref{S5}, the asymptotic expansion of the conformal kernel, and the Paley--Wiener argument that converts the strip of analyticity into an exponential bound. 
\subsection{Time-reversal-symmetric interpolation}\label{AppC:ansatz}

The product form \eqref{ms:model} is a model for the connected OTOC. Its rationale is easiest to see from a single factor. For $t\ll t_s$,
\begin{equation}\label{appC:singleexp}
G(z(t))=(1+z(t))^{-\eta}
=1-\eta e^{\lambda(t-t_s)}
+O\!\left(e^{2\lambda(t-t_s)}\right).
\end{equation}
Since $G(z(-t))\simeq1$ in the same regime, the product gives
\begin{equation}\label{appC:growth}
1-\frac{F_{\mathrm{OTO}}(t)}{N}
\simeq \eta\,e^{\lambda(t-t_s)}.
\end{equation}
For $t\gg t_s$ the same factor decays as
\begin{equation}\label{appC:late}
G(z(t))\simeq e^{-\eta\lambda(t-t_s)},
\qquad
G(z(-t))\simeq1,
\end{equation}
so $F_{\mathrm{OTO}}(t)/N$ falls exponentially on the late-time side. The behavior for $t\ll-t_s$ follows by symmetry.

A single factor is not invariant under $t\to-t$, whereas the regulated OTOC \eqref{ms:f4} is. Multiplying by $G(z(-t))$ restores the symmetry. For $\lambda t_s\gg1$ and $\abs{t}\ll t_s$, one of the two factors is close to unity, so the product reduces to the single-factor growth on either side of the plateau. At $t=0$ the two factors are equal, and
\begin{equation}\label{appC:plateau}
\frac{F_{\mathrm{OTO}}(0)}{N}
=\left(1+e^{-\lambda t_s}\right)^{-2\eta}
=1-2\eta e^{-\lambda t_s}+O\!\left(e^{-2\lambda t_s}\right).
\end{equation}
The value at $t=0$ is therefore $N$ up to an exponentially small correction. This motivates the choice of the normalization constant $N$ in the model.

The exponential rate is fixed by the branch point of $G(z)$ at $z=-1$. In the product, the nearest singularities are at
\begin{equation}\label{appC:prodSing}
t=\pm t_s+\frac{\ii\pi}{\lambda},
\end{equation}
so the analytic strip still has half-width $\pi/\lambda$. The factor $\eta$ changes only the power-law prefactor of $\widetilde G(\omega)$. The product ansatz is therefore the simplest time-reversal-symmetric interpolation that reproduces the single-factor growth for $\abs{t}\ll t_s$, decays for $\abs{t}\gg t_s$, and has the required branch point.

\subsection{Fourier transform of the naive kernel}\label{AppC:naive}

With $z(t)=e^{\lambda(t-t_s)}$ and $G(z)=(1+z)^{-\eta}$, the Fourier transform is
\begin{equation}\label{appC:Gint}
\widetilde G(\omega)=\int_{-\infty}^{\infty}\frac{\dd t}{2\pi}\,
e^{-\ii\omega t}\big(1+e^{\lambda(t-t_s)}\big)^{-\eta}.
\end{equation}
The substitution
\begin{equation}\label{appC:sub}
u=e^{\lambda(t-t_s)},
\qquad
t=t_s+\frac{1}{\lambda}\ln u,
\qquad
\dd t=\frac{\dd u}{\lambda u},
\end{equation}
maps $t\in(-\infty,\infty)$ to $u\in(0,\infty)$ and gives
\begin{equation}\label{appC:phase}
e^{-\ii\omega t}
=e^{-\ii\omega t_s}e^{-\ii(\omega/\lambda)\ln u}
=e^{-\ii\omega t_s}u^{-\ii\omega/\lambda}.
\end{equation}
Inserting Eqs.~\eqref{appC:sub} and~\eqref{appC:phase} into Eq.~\eqref{appC:Gint} yields
\begin{equation}\label{appC:betaint}
\widetilde G(\omega)
=\frac{e^{-\ii\omega t_s}}{2\pi\lambda}
\int_0^\infty \dd u\,u^{-\ii\omega/\lambda-1}(1+u)^{-\eta}.
\end{equation}
The integral is a Euler Beta integral. With
\begin{equation}\label{appC:ab}
a=-\frac{\ii\omega}{\lambda},
\qquad
b=\eta+\frac{\ii\omega}{\lambda},
\qquad
a+b=\eta,
\end{equation}
the definition
\begin{equation}\label{appC:Betadef}
B(a,b)=\int_0^\infty \dd u\,u^{a-1}(1+u)^{-a-b}
\end{equation}
gives
\begin{equation}\label{appC:B}
\widetilde G(\omega)
=\frac{e^{-\ii\omega t_s}}{2\pi\lambda}
B\!\left(-\frac{\ii\omega}{\lambda},\eta+\frac{\ii\omega}{\lambda}\right)
=\frac{e^{-\ii\omega t_s}}{2\pi\lambda}\,
\frac{\Gamma(-\ii\omega/\lambda)\,
\Gamma(\eta+\ii\omega/\lambda)}{\Gamma(\eta)}.
\end{equation}
For $\omega\neq0$ the integral converges conditionally at $u=0$. At $\omega=0$ it diverges logarithmically, reflecting the constant behavior of $G(z(t))$ as $t\to-\infty$. Only $\omega\neq0$ is used in the frequency analysis.

\subsection{Fourier transform of the conformal kernel}\label{AppC:conformal}

For the conformal kernel
\begin{equation}\label{appC:confG}
G(z)=\int_0^\infty \dd u\,h(u)(1+uz)^{-\eta},
\qquad
h(u)=\frac{e^{-u}u^{\eta-1}}{\Gamma(\eta)},
\end{equation}
we first compute the transform of the inner factor at fixed $u>0$,
\begin{equation}\label{appC:Gu}
\widetilde G_u(\omega)
=\int_{-\infty}^{\infty}\frac{\dd t}{2\pi}\,
e^{-\ii\omega t}\big(1+u e^{\lambda(t-t_s)}\big)^{-\eta}.
\end{equation}
The substitution $v=u e^{\lambda(t-t_s)}$ gives
\begin{equation}\label{appC:vsub}
\dd t=\frac{\dd v}{\lambda v},
\qquad
e^{-\ii\omega t}
=e^{-\ii\omega t_s}\left(\frac{v}{u}\right)^{-\ii\omega/\lambda},
\end{equation}
and therefore
\begin{equation}\label{appC:Gu2}
\widetilde G_u(\omega)
=\frac{e^{-\ii\omega t_s}}{2\pi\lambda}\,
u^{\ii\omega/\lambda}
B\!\left(-\frac{\ii\omega}{\lambda},\eta+\frac{\ii\omega}{\lambda}\right).
\end{equation}
Integrating over $u$ with the weight $h(u)$ yields
\begin{equation}\label{appC:Gconf}
\widetilde G(\omega)
=\frac{e^{-\ii\omega t_s}}{2\pi\lambda}\,
B\!\left(-\frac{\ii\omega}{\lambda},\eta+\frac{\ii\omega}{\lambda}\right)
K(\omega),
\end{equation}
with
\begin{equation}\label{appC:K}
K(\omega)=\int_0^\infty \dd u\,h(u)\,u^{\ii\omega/\lambda}
=\frac{1}{\Gamma(\eta)}
\int_0^\infty \dd u\,u^{\eta-1+\ii\omega/\lambda}e^{-u}
=\frac{\Gamma(\eta+\ii\omega/\lambda)}{\Gamma(\eta)}.
\end{equation}
The $u$ integral in Eq.~\eqref{appC:K} is absolutely convergent for $\eta>0$, so the interchange of the $t$ and $u$ integrations is justified.

\subsection{Gamma asymptotics}\label{AppC:gamma}

Let $x=\omega/\lambda$ and $z=\eta+\ii x$. Stirling's formula gives
\begin{equation}\label{appC:Stirling}
\ln\Gamma(z)
=\left(z-\frac12\right)\ln z-z+\frac12\ln(2\pi)
+O\!\left(\frac{1}{z}\right).
\end{equation}
For $x\to\pm\infty$,
\begin{equation}\label{appC:arg}
\ln z=\ln|x|+\ii\frac{\pi}{2}\operatorname{sgn}(x)
-\frac{\ii\eta}{x}+O\!\left(\frac{1}{x^2}\right),
\end{equation}
and the real part of Eq.~\eqref{appC:Stirling} becomes
\begin{equation}\label{appC:logGamma}
\ln\abs{\Gamma(\eta+\ii x)}
=-\frac{\pi\abs{x}}{2}
+\left(\eta-\frac12\right)\ln\abs{x}
+O(1).
\end{equation}
The same expansion with $\eta=0$ gives
\begin{equation}\label{appC:logGamma0}
\ln\abs{\Gamma(-\ii x)}
=-\frac{\pi\abs{x}}{2}
-\frac12\ln\abs{x}
+O(1).
\end{equation}
Consequently
\begin{equation}\label{appC:Basy}
\abs{B\!\left(-\ii x,\eta+\ii x\right)}
\simeq
\frac{e^{-\pi\abs{x}}\abs{x}^{\eta-1}}{\Gamma(\eta)},
\end{equation}
and
\begin{equation}\label{appC:Kasy}
\abs{K(\omega)}
=\frac{\abs{\Gamma(\eta+\ii\omega/\lambda)}}{\Gamma(\eta)}
\simeq
\frac{e^{-\pi\abs{\omega}/(2\lambda)}
\abs{\omega/\lambda}^{\eta-1/2}}{\Gamma(\eta)}.
\end{equation}
Thus the naive kernel has the exponential tail
\begin{equation}\label{appC:naiveasy}
\abs{\widetilde G(\omega)}
\simeq
\frac{e^{-\pi\abs{\omega}/\lambda}}{2\pi\lambda}\,
\frac{\abs{\omega/\lambda}^{\eta-1}}{\Gamma(\eta)},
\end{equation}
while the conformal kernel has
\begin{equation}\label{appC:confasy}
\abs{\widetilde G(\omega)}
\simeq
\frac{e^{-3\pi\abs{\omega}/(2\lambda)}}{2\pi\lambda}\,
\frac{\abs{\omega/\lambda}^{\eta-1}}{\Gamma(\eta)}.
\end{equation}
The power-law prefactor does not affect the exponential rate.

\subsection{Condition for the optimal decay of \texorpdfstring{$K$}{K}}\label{AppC:condition}
The Paley-Wiener criterion used in Ref.~\cite{MS} states that $K(\omega)$ attains the maximal rate $e^{-\pi\abs{\omega}/(2\lambda)}$ if and only if there exists $\theta\in[-\pi/2,\pi/2]$ such that
\begin{equation}\label{appC:criterion}
\int_0^\infty \dd u\,u\,\abs{h(e^{\ii\theta}u)}^2=\infty.
\end{equation}
Rotating the contour in Eq.~\eqref{appC:K} to $u=e^{\ii\theta}v$ produces the phase
\begin{equation}\label{appC:rotate}
u^{\ii\omega/\lambda}
=e^{-\theta\omega/\lambda}v^{\ii\omega/\lambda},
\end{equation}
so the endpoint at infinity controls the asymptotic rate when the rotated integral diverges. For the conformal weight,
\begin{equation}\label{appC:hrot}
\abs{h(e^{\ii\theta}u)}^2
=\frac{e^{-2u\cos\theta}u^{2\eta-2}}{\Gamma(\eta)^2},
\end{equation}
and hence
\begin{equation}\label{appC:urot}
u\abs{h(e^{\ii\theta}u)}^2
=\frac{u^{2\eta-1}e^{-2u\cos\theta}}{\Gamma(\eta)^2}.
\end{equation}
At $\theta=\pm\pi/2$ the exponential factor is unity and the integral in Eq.~\eqref{appC:criterion} behaves as $\int^\infty u^{2\eta-1}\dd u$, which diverges for $\eta>0$. The conformal kernel therefore attains the maximal rate in Eq.~\eqref{appC:Kasy}.

The frequency-space factor \(K(\omega)\) has exponential rate \(\pi/(2\lambda)\) and a polynomial prefactor. Its inverse Fourier transform therefore has effective Paley--Wiener width \(\pi/(2\lambda)\). Since the conformal prescription multiplies the naive single-factor transform by \(K\), the corresponding time-domain factor is the convolution of the naive factor with the inverse transform of \(K\); effective widths add under convolution, giving \(\pi/\lambda+\pi/(2\lambda)=3\pi/(2\lambda)\). The product in Eq.~\eqref{ms:model} has two such factors, so its effective width is \(3\pi/(2\lambda)\) as well. This gives \(a=3\pi/2\) in Assumption~\ref{ass:ototstrip}. For \(K=1\), the width is \(\pi/\lambda\), giving \(a=\pi\).

\subsection{Paley--Wiener strip and the exponential bound}\label{AppC:paley}

We first record the standard result that converts the strip of analyticity into a frequency bound.

\begin{lemma}[Paley--Wiener strip]\label{lem:pw}
Let $F(t)$ be analytic in the strip $\abs{\operatorname{Im}t}<\sigma$. Suppose that for some $0<\sigma_0<\sigma$, $q>1$, and $C_{\sigma_0}$,
\begin{equation}\label{appC:pwbound}
\abs{F(t)}
\le C_{\sigma_0}\big(1+\abs{\operatorname{Re}t}\big)^{-q}
\qquad
\big(\abs{\operatorname{Im}t}\le\sigma_0\big).
\end{equation}
Then its Fourier transform satisfies
\begin{equation}\label{appC:pwresult}
\abs{\widetilde F(\omega)}
\lesssim e^{-\sigma_0\abs{\omega}}
\qquad
(\omega\in\mathbb R).
\end{equation}
In particular, if the bound holds on every closed substrip with some $q>1$, the exponential rate can be taken arbitrarily close to $\sigma$.
\end{lemma}

\begin{proof}
Write $\widetilde F(\omega)=\int\dd t\,e^{-\ii\omega t}F(t)$ and, for $\omega>0$, deform the contour to $t=x-\ii\sigma_0$; for $\omega<0$, deform it to $t=x+\ii\sigma_0$. The phase factor becomes
\begin{equation}\label{appC:pwphase}
\abs{e^{-\ii\omega(x+\ii y)}}=e^{-\sigma_0\abs{\omega}}.
\end{equation}
The decay in Eq.~\eqref{appC:pwbound} makes the shifted integral absolutely convergent and makes the vertical boundary terms vanish. Hence the displayed bound follows. The same argument on any closed substrip gives the last assertion. This is the standard Paley--Wiener theorem; see Ref.~\cite{PW}.
\end{proof}

Polynomial growth alone is not sufficient: the constant function \(F\equiv1\) satisfies any polynomial bound but has a distributional Fourier transform supported at \(\omega=0\). The decay condition in Lemma~\ref{lem:pw} is therefore essential.

\begin{lemma}[Sharp Paley--Wiener width]\label{lem:pwsharp}
Let $F$ be in the class of Lemma~\ref{lem:pw} in every closed substrip of width $<\rho$, and suppose that $F$ has no Paley--Wiener continuation to any strip of width $>\rho$. Then
\begin{equation}\label{appC:pwsharpresult}
\limsup_{\abs{\omega}\to\infty}
\frac{1}{\abs{\omega}}\log\abs{\widetilde F(\omega)}=-\rho.
\end{equation}
\end{lemma}
\begin{proof}
The upper bound follows from Lemma~\ref{lem:pw} applied just below $\rho$. If the left-hand side were strictly less than $-\rho$, then there would exist $\varepsilon>0$ such that
$\abs{\widetilde F(\omega)}\lesssim e^{-(\rho+\varepsilon)\abs{\omega}}$. Fourier inversion would then extend $F$ to a bounded holomorphic function in the strip of width $\rho+\varepsilon$, contradicting the assumption. Thus the rate is sharp.
\end{proof}

The function $G(z(t))$ is analytic in $t$ except at the branch points where $z=-1$, namely
\begin{equation}\label{appC:sing}
t_n=t_s+\frac{\ii(2n+1)\pi}{\lambda},
\qquad n\in\mathbb Z.
\end{equation}
The nearest singularities lie at $\operatorname{Im}t=\pm\pi/\lambda$, so $G(z(t))$ is analytic in the strip
\begin{equation}\label{appC:strip}
\abs{\operatorname{Im}t}<\frac{\pi}{\lambda}.
\end{equation}
On any closed substrip $\abs{\operatorname{Im}t}\le\sigma<\pi/\lambda$ it is bounded. For $\omega>0$, deform the contour in
\begin{equation}\label{appC:contour}
\widetilde G(\omega)=\int_{-\infty}^{\infty}\frac{\dd t}{2\pi}\,
e^{-\ii\omega t}G(z(t))
\end{equation}
to $t=x-\ii\sigma$. For $\omega<0$, deform it to $t=x+\ii\sigma$. Since $G(z(t))\to1$ as $\operatorname{Re}t\to-\infty$, the shift is justified for $\omega\neq0$ by integration by parts in $x$, which makes the boundary terms oscillatory and leaves an absolutely convergent integral. The $\omega=0$ endpoint is not used. In both cases the phase factor obeys
\begin{equation}\label{appC:phasestrip}
\abs{e^{-\ii\omega(x\mp\ii\sigma)}}=e^{-\sigma\abs{\omega}},
\end{equation}
and the boundedness of $G$ on the shifted contour gives
\begin{equation}\label{appC:stripbound}
\abs{\widetilde G(\omega)}
\le C_\sigma e^{-\sigma\abs{\omega}}.
\end{equation}
Taking $\sigma\to\pi/\lambda$ yields the bare bound
\begin{equation}\label{appC:bare}
\abs{\widetilde G(\omega)}
\lesssim e^{-\pi\abs{\omega}/\lambda}.
\end{equation}
For $\omega<0$ the contour is shifted upward and the same bound follows. The conformal factor $K(\omega)$ supplies the additional $e^{-\pi\abs{\omega}/(2\lambda)}$, so
\begin{equation}\label{appC:total}
\abs{\widetilde G(\omega)}
\lesssim e^{-3\pi\abs{\omega}/(2\lambda)}
\end{equation}
for the conformal kernel.

\section{Coordinate-wise bounds and the multi-frequency condition}\label{AppB:Cg}

Let \(F^{(4)}_E(\omega_1,\omega_2,\omega_3)\) be the fourth on-shell correlation of Ref.~\cite{PFK22}, defined by the all-distinct average
\begin{equation}
\avg{A_{ij}A_{jk}A_{kl}A_{li}}
=e^{-3S(E)}F^{(4)}_E(\omega_1,\omega_2,\omega_3),
\qquad i,j,k,l\ \text{pairwise distinct}.
\end{equation}
For a single Hermitian operator with GUE statistics, away from contact terms, the smooth parts are related by
\begin{equation}\label{rem:f4g}
\begin{aligned}
F^{(4)}_E(\omega_1,\omega_2,\omega_3)
&=f(E,\omega_1)f(E,\omega_2)f(E,\omega_3)
f(E,\omega_4)\,g(\omega_1,\omega_2,\omega_3),\\
\omega_4&=-\omega_1-\omega_2-\omega_3.
\end{aligned}
\end{equation}
For GOE statistics the crossed contraction absorbed into $g$ is a contact term and is not part of the all-distinct loop. \eqref{rem:f4g} is always understood for the smooth part of $g$.

The unregulated thermal free cumulant carries an extra KMS factor,
\begin{equation}
k_4^\beta(\vec\omega)=e^{-\beta\ell_4\cdot\vec\omega}
F^{(4)}_{E_\beta}(\vec\omega),\qquad
\ell_4=\left(\frac34,\frac24,\frac14\right),
\end{equation}
whereas the equal-split regulated object is $F^{(4)}$ itself. Hence $g$ is neither $k_4^\beta$ nor $k_4^\beta/F^{(4)}$; the latter ratio is $e^{-\beta\ell_4\cdot\vec\omega}$.

The large-frequency estimate of Ref.~\cite{PFK22} reads
\begin{equation}\label{rem:pfkbound}
F^{(4)}_{E_\beta}(\omega_1,\omega_2,\omega_3)\sim
\exp\!\left[-\frac{3\beta}{4}|\omega_i|\right],
\qquad i=1,2,3,
\end{equation}
and is coordinate-wise, not a joint estimate in $\sum_{i=1}^{3}|\omega_i|$. It is asymptotic at the thermal energy $E_\beta$. The argument uses finiteness of the equal-time free cumulant together with cyclic symmetry of a single-operator loop, but not a uniform pointwise theorem. The uniform multi-frequency property \eqref{ms:Cg} therefore remains an independent hypothesis.

\begin{proposition}[Coordinate-wise free-cumulant bounds do not imply $\Cg$]\label{prop:pfkno-go}
Let \(f_\beta(\omega)=\exp[-\frac{\beta}{4}\sqrt{1+\omega^2}]\), let
\[
\begin{aligned}
Q_{\mathrm{cyc}}(\vec\omega)
&=(\omega_1+\omega_2)^2+(\omega_2+\omega_3)^2+(\omega_3+\omega_4)^2+(\omega_4+\omega_1)^2,\\
\omega_4&=-(\omega_1+\omega_2+\omega_3).
\end{aligned}
\]
and let \(F_a^{(4)}(\vec\omega)=\prod_{m=1}^{4}f_\beta(\omega_m)\,
e^{-aQ_{\mathrm{cyc}}(\vec\omega)}\). For every sufficiently large \(a>0\), \(F_a^{(4)}\) is smooth and cyclically symmetric, satisfies the uniform coordinate-wise bound
\begin{equation}\label{pfkno-go:coord}
\big|F_a^{(4)}(\vec\omega)\big|
\le C e^{-\frac{3\beta}{4}|\omega_i|},
\qquad i=1,2,3,4,
\end{equation}
and has finite equal-time free-cumulant integral
\begin{equation}\label{pfkno-go:integral}
\int_{\mathbb R^3}d^3\omega\,
\big|F_a^{(4)}(\vec\omega)\big|e^{-\beta\ell_4\cdot\vec\omega}<\infty,
\qquad
\ell_4=\left(\frac34,\frac24,\frac14\right).
\end{equation}
Its normalized kernel \(g_a(\vec\omega)=F_a^{(4)}(\vec\omega)/\prod_m f_\beta(\omega_m)
=e^{-aQ_{\mathrm{cyc}}(\vec\omega)}\) violates \(\Cg\) along the ridge \(\vec\omega=t(1,-1,1,-1)\).
Thus a coordinate-wise free-cumulant tail, cyclicity, and finiteness of the equal-time fourth free cumulant do not imply \(\Cg\).
\end{proposition}
\begin{proof}
Write \(S=\sum_{m=1}^{4}|\omega_m|\) and \(M=\max_m|\omega_m|\). Since \(|f_\beta(\omega)|\le e^{-\beta|\omega|/4}\) and \(Q_{\mathrm{cyc}}\ge0\),
\[
\big|F_a^{(4)}(\vec\omega)\big|\le e^{-\frac{\beta}{4}S-aQ_{\mathrm{cyc}}(\vec\omega)}.
\]
For \(M\le1\), this is at most \(1\), which is bounded by \(e^{3\beta/4}e^{-3\beta M/4}\) and hence by \(e^{3\beta/4}e^{-3\beta|\omega_i|/4}\). For \(M\ge1\), if \(S\ge3M\), the first term alone gives \(e^{-3\beta M/4}\). If \(S<3M\), put \(u=\vec\omega/M\). Then \(\max_m|u_m|=1\) and \(S(u)<3\). On this compact set \(Q_{\mathrm{cyc}}\) has a positive minimum \(q_0\), because its zero set is the ridge \(\mathbb R(1,-1,1,-1)\) where \(S=4\). Choose \(a\) so that \(a q_0\ge\beta/2\). Since \(S(u)\ge1\) and \(M\ge1\),
\[
\frac{\beta}{4}S+aQ_{\mathrm{cyc}}(\vec\omega)
=M\left[\frac{\beta}{4}S(u)+aM Q_{\mathrm{cyc}}(u)\right]
\ge M\left[\frac{\beta}{4}S(u)+a q_0\right]
\ge\frac{3\beta}{4}M .
\]
This proves \eqref{pfkno-go:coord} for all \(\omega\) with a constant independent of \(\omega\).

For \eqref{pfkno-go:integral}, note that \(Q_{\mathrm{cyc}}\) vanishes only on the ridge. On the two ridge rays, \(S=4|t|\) and \(\ell_4\cdot(1,-1,1,-1)=1/2\), so the exponent in the integrand is at least \(\beta|t|/2\) in the worst direction. Away from the ridge, \(Q_{\mathrm{cyc}}\) grows quadratically in the transverse directions and gives super-exponential decay, while \(\ell_4\cdot\vec\omega\) grows only linearly. Splitting the domain into a neighborhood of the ridge and its complement proves \eqref{pfkno-go:integral}.

Along the ridge \(Q_{\mathrm{cyc}}=0\), so \(g_a=1\), whereas \eqref{ms:Cg} would require \(|g_a|\to0\) there. Hence \(\Cg\) is violated. 
\end{proof}

The property \eqref{ms:Cg} constrains the four-leg kernel $g$ and its three frequency arguments. A connected six-point kernel depends on five independent frequencies, and its joint decay is a separate assumption. A six-point correlator also contains products of lower kernels, so its observed decay does not isolate the mixed-region decay of $g$. Higher-order OTOCs therefore provide independent frequency-resolved diagnostics of the ETH cumulant tower, but they neither imply nor replace $\Cg$. Frequency-resolved higher cumulants are available in the solvable setting of Ref.~\cite{Fritzsch}. A chaos bound for a higher-leg process tensor would require an analogous multi-frequency assumption and a new frequency budget.

\section{Proof of Proposition \ref{prop:crosspositivity}}\label{P3.4}
Let \(D=N^2\asymp e^{2S}\) be the dimension of the space of matrix indices \((ij)\). Thus \(C^{ab}\) is a \(D\times D\) matrix in these pair indices.

First, positivity of the block covariance gives the operator-norm bound. For arbitrary vectors \(u,v\), the compression of the block operator to their span is
\[
\begin{pmatrix}
\langle u,C^{aa}u\rangle & \langle u,C^{ab}v\rangle\\
\langle v,C^{ba}u\rangle & \langle v,C^{bb}v\rangle
\end{pmatrix}\succeq0.
\]
Its determinant is nonnegative, and \(C^{ba}=(C^{ab})^\dagger\). Therefore
\[
|\langle u,C^{ab}v\rangle|^2
\le \langle u,C^{aa}u\rangle\langle v,C^{bb}v\rangle.
\]
Taking the supremum over unit vectors \(u,v\) yields
\[
\|C^{ab}\|_{\mathrm{op}}^2
\le\|C^{aa}\|_{\mathrm{op}}\|C^{bb}\|_{\mathrm{op}}=O(1).
\]

Next, we estimate the Frobenius norm. The matrix \(C^{ab}\) has \(D^2\) entries, and for dense smooth \(c^{ab}\) all of them are \(O(1)\). Hence
\[
\|C^{ab}\|_F^2
=\sum_{ij,kl}\abs{C^{ab}_{ij,kl}}^2
=e^{-2\alpha_{ab}S}\sum_{ij,kl}\abs{c^{ab}_{ij,kl}}^2
\sim D^2e^{-2\alpha_{ab}S},
\]
so
\[
\|C^{ab}\|_F\sim D e^{-\alpha_{ab}S}
\asymp e^{(2-\alpha_{ab})S}.
\]

For any \(D\times D\) matrix, the Frobenius norm is the Euclidean norm of its \(D\) singular values, while the operator norm is the largest singular value. Consequently,
\[
\|C^{ab}\|_{\mathrm{op}}\ge\frac{\|C^{ab}\|_F}{\sqrt D}
\sim \sqrt D\,e^{-\alpha_{ab}S}
\asymp e^{(1-\alpha_{ab})S}.
\]
Combining this lower bound with the \(O(1)\) upper bound gives
\[
1\gtrsim \|C^{ab}\|_{\mathrm{op}}
\gtrsim e^{(1-\alpha_{ab})S}.
\]
If \(\alpha_{ab}<1\), the right-hand side grows exponentially as \(S\to\infty\), a contradiction. Therefore \(\alpha_{ab}\ge1\).

Applying this bound to each cross-covariance and inserting it into Eq.~\eqref{cross:orders} gives
\[
e^{(1-\alpha_{WV}-\alpha_{W^\dagger V^\dagger})S}\le e^{-S},
\qquad
e^{(1-\alpha_{WV^\dagger}-\alpha_{VW^\dagger})S}\le e^{-S}.
\]
Thus both cross pairings are at most \(O(e^{-S})\) relative to the \(O(1)\) connected-kernel contribution and cannot be leading. In particular, the formal threshold \(\alpha_{WV}=\alpha_{W^\dagger V^\dagger}=1/2\) would give \(\|C^{ab}\|_{\mathrm{op}}\gtrsim e^{S/2}\), in conflict with the \(O(1)\) bound, so no dense smooth positive covariance can realize it.

\section{The Haar second moment and the purity average}\label{AppC}
This appendix supplies the Haar averages used in Proposition~\ref{prop:haar}. The two-copy second moment and the Weingarten coefficients below are standard results of the Weingarten calculus \cite{Collins,Weingarten}.
\subsection{Haar twirling and the two-copy commutant}\label{AppC:twirl}
 Let \(U\) be Haar on \(U(D)\), with \(D=2d\), and let \(X\) be an operator on the doubled space \((\mathbb C^D)^{\otimes2}\). The Haar average of the conjugated operator defines the twirling map
\begin{equation}
\mathcal T(X)\coloneqq
\Eb_U\big[(U\otimes U)X(U^\dagger\otimes U^\dagger)\big].
\end{equation}
This is the average of \(X\) over all random two-copy basis changes. It is trace preserving, since each conjugation is trace preserving.

Haar invariance determines the range of \(\mathcal T\). For any fixed \(V\in U(D)\), the change of variables \(U\to VU\) gives
\begin{equation}
(V\otimes V)\,\mathcal T(X)\,(V^\dagger\otimes V^\dagger)
=\int dU\,(VU\otimes VU)X(VU\otimes VU)^\dagger
=\mathcal T(X).
\end{equation}
Hence \(\mathcal T(X)\) commutes with every \(V\otimes V\). Conversely, if \(X\) already commutes with every \(V\otimes V\), then \(\mathcal T(X)=X\). Thus \(\mathcal T\) is a projection onto the commutant of the representation \(V\mapsto V\otimes V\), namely onto the set of operators that commute with all \(V\otimes V\).

To identify this commutant, decompose the two-copy space into symmetric and antisymmetric parts,
\begin{equation}
(\mathbb C^D)^{\otimes2}
=\mathrm{Sym}^2(\mathbb C^D)\oplus\wedge^2(\mathbb C^D).
\end{equation}
These two subspaces are irreducible under \(U(D)\). The only operators that commute with all \(V\otimes V\) therefore act as a scalar on each subspace. Equivalently, the commutant is spanned by the two projectors
\begin{equation}
P_{\rm sym}=\frac{\mathbb I+F}{2},
\qquad
P_{\rm asym}=\frac{\mathbb I-F}{2},
\end{equation}
where \(F\) is the total swap. Thus \(\mathcal T(X)\) can be written as
\begin{equation}
\mathcal T(X)=\alpha\,\mathbb I+\beta\,F.
\end{equation}
This is the two-copy form of Schur--Weyl duality.

The swap acts as \(F(x\otimes y)=y\otimes x\), so
\begin{equation}
F^2=\mathbb I,
\qquad
\tr F=D,
\qquad
\tr\mathbb I=D^2.
\end{equation}
More explicitly, \(F\) acts with eigenvalue \(+1\) on \(\mathrm{Sym}^2\), whose dimension is \(D(D+1)/2\), and with eigenvalue \(-1\) on \(\wedge^2\), whose dimension is \(D(D-1)/2\). Therefore
\begin{equation}
\tr F=\frac{D(D+1)}{2}-\frac{D(D-1)}{2}=D,
\end{equation}
and \(\tr F^2=\tr\mathbb I=D^2\). Taking the trace of \(\mathcal T(X)=\alpha\mathbb I+\beta F\) gives
\begin{equation}
\tr X=\alpha D^2+\beta D.
\end{equation}
Because \(F\) is invariant under \(U\otimes U\), one also has
\begin{equation}
\tr\big[F\mathcal T(X)\big]=\tr(XF).
\end{equation}
Tracing \(\mathcal T(X)\) against \(F\) gives the second linear relation
\begin{equation}
\tr(XF)=\alpha D+\beta D^2.
\end{equation}
We therefore have
\begin{equation}
\begin{pmatrix}
D^2 & D\\
D & D^2
\end{pmatrix}
\begin{pmatrix}
\alpha\\
\beta
\end{pmatrix}
=
\begin{pmatrix}
\tr X\\
\tr(XF)
\end{pmatrix}.
\end{equation}
The determinant of the coefficient matrix is \(D^2(D^2-1)\). Solving,
\begin{equation}
\alpha
=\frac{\tr X}{D^2-1}
-\frac{\tr(XF)}{D(D^2-1)},
\qquad
\beta
=\frac{\tr(XF)}{D^2-1}
-\frac{\tr X}{D(D^2-1)}.
\end{equation}
Substituting these coefficients into \(\mathcal T(X)=\alpha\mathbb I+\beta F\) gives
\begin{equation}\label{app:haar}
\Eb_U\big[(U\otimes U)X(U^\dagger\otimes U^\dagger)\big]=\frac{\tr X}{D^2-1}\,\mathbb{I}
+\frac{\tr(XF)}{D^2-1}\,F-\frac{\tr X}{D(D^2-1)}\,F
-\frac{\tr(XF)}{D(D^2-1)}\,\mathbb{I}.
\end{equation}

The two coefficients are the Weingarten functions of \(S_2\), the symmetric group on two objects. In general, the Weingarten matrix is the inverse of the Gram matrix
\begin{equation}
G_{\sigma\tau}=D^{\#\mathrm{cycles}(\sigma^{-1}\tau)},
\qquad \sigma,\tau\in S_2.
\end{equation}
For the two permutations \(e=(1)(2)\) and \((12)\),
\begin{equation}
G=
\begin{pmatrix}
D^2&D\\
D&D^2
\end{pmatrix},
\qquad
G^{-1}=
\begin{pmatrix}
\dfrac{1}{D^2-1} & -\dfrac{1}{D(D^2-1)}\\[4pt]
-\dfrac{1}{D(D^2-1)} & \dfrac{1}{D^2-1}
\end{pmatrix}.
\end{equation}
Thus \(Wg(e;D)=1/(D^2-1)\) and \(Wg((12);D)=-1/[D(D^2-1)]\), and the two terms \(\tr X\) and \(\tr(XF)\) in Eq.~\eqref{app:haar} are precisely the two Weingarten contractions. The denominators \(D^2-1\) and \(D(D^2-1)\) are the finite-\(D\) corrections to the leading large-\(D\) contraction.

\subsection{Haar sandwich averaging}\label{AppC:sandwich}

The same Weingarten calculus gives the sandwich average
\begin{equation}\label{app:haar-sandwich}
\Eb\big[UAU^\dagger BUCU^\dagger\big]
=\frac{\tr(A)\tr(C)\,B+\tr(B)\tr(AC)\,\mathbb I}{L^2-1}
-\frac{\tr(AC)\,B+\tr(A)\tr(B)\tr(C)\,\mathbb I}{L(L^2-1)},
\end{equation}
which is Eq.~\eqref{haar:sandwich} in the main text. Here \(U\) is Haar on \(U(L)\). Expanding the operator product in indices gives
\begin{equation}
(UAU^\dagger BUCU^\dagger)_{i l}
=\sum_{a,b,j,k,c,d}
U_{i a}A_{a b}U^*_{j b}B_{j k}U_{k c}C_{c d}U^*_{l d}.
\end{equation}
The two-copy Weingarten formula for two \(U\)'s and two \(U^*\)'s has the four terms
\begin{equation}
\begin{aligned}
\Eb[U_{i a}U^*_{j b}U_{k c}U^*_{l d}]
&=Wg(e;L)\Big(\delta_{ij}\delta_{kl}\delta_{ab}\delta_{cd}
+\delta_{il}\delta_{kj}\delta_{ad}\delta_{cb}\Big)\\
&\quad+Wg((12);L)\Big(\delta_{ij}\delta_{kl}\delta_{ad}\delta_{cb}
+\delta_{il}\delta_{kj}\delta_{ab}\delta_{cd}\Big).
\end{aligned}
\end{equation}
The four delta structures are the two permutations of the first index pair \((i,k)\leftrightarrow(j,l)\) and the two permutations of the second index pair \((a,c)\leftrightarrow(b,d)\).

Contracting with \(A_{ab}B_{jk}C_{cd}\), the four terms give
\begin{equation}
\begin{aligned}
\Eb\big[UAU^\dagger BUCU^\dagger\big]
&=Wg(e;L)\Big(\tr A\,\tr C\,B+\tr B\,\tr(AC)\,\mathbb I\Big)\\
&\quad+Wg((12);L)\Big(\tr(AC)\,B+\tr A\,\tr B\,\tr C\,\mathbb I\Big).
\end{aligned}
\end{equation}
Using \(Wg(e;L)=1/(L^2-1)\) and \(Wg((12);L)=-1/[L(L^2-1)]\) reproduces Eq.~\eqref{app:haar-sandwich}.

\subsection{Superoperator twirl}\label{AppC:super}

Let \(X\) be a superoperator on the probe and let \(X\otimes\mathrm{id}_S\) be its extension to \(P\otimes S\). Define
\begin{equation}
u_X\coloneqq\Tr_{\mathrm{super}}X,
\qquad
w_X\coloneqq\tr\big[X(\mathbb I_P)\big].
\end{equation}
The adjoint Haar twirl used in Sec.~\ref{S8} is
\begin{equation}\label{app:supertwirl}
\Eb_{U}\big[U^\dagger(X\otimes\mathrm{id}_S)U\big]
=\alpha_d(X)\,\mathrm{id}_{PS}
+\beta_d(X)\,\mathcal R_{PS},
\end{equation}
with \(\mathcal R_{PS}(Y)=\tr(Y)\mathbb I_{PS}\) and
\begin{equation}\label{app:alphabeta}
\alpha_d(X)=\frac{d^2u_X-w_X/2}{4d^2-1},
\qquad
\beta_d(X)=\frac{d(2w_X-u_X)}{2(4d^2-1)}.
\end{equation}
To verify Eq.~\eqref{app:supertwirl}, note that the Haar average commutes with the adjoint action of \(U(2d)\). The commutant of this action on superoperators is spanned by the identity channel and the replacement channel \(\mathcal R_{PS}\), so the average must be of the form \eqref{app:supertwirl}. Evaluating it on \(\mathbb I_P\) and on a traceless probe operator fixes the two coefficients; in components, one obtains Eq.~\eqref{app:alphabeta} from the same two-copy Weingarten contraction that gives Eq.~\eqref{haar:sandwich}. As checks, \(X=\mathrm{id}_P\) gives \(u_X=4\), \(w_X=2\), \(\alpha_d=1\), \(\beta_d=0\), while \(X(\rho)=\sigma_z\rho\sigma_z\) gives \(u_X=0\), \(w_X=2\), \(\alpha_d=-1/(4d^2-1)\), and \(\beta_d=2d/(4d^2-1)\). Substituting Eq.~\eqref{app:supertwirl} into the OTOT circuit and tracing the dummy output wire yields Eq.~\eqref{haar:full}.

\subsection{Average purity}\label{AppC:purity}

Let \(P\) be the two-dimensional probe and \(S\) the \(d\)-dimensional system. Write \(F_P\) and \(F_S\) for the swaps on the two probe copies and the two system copies, respectively. Then
\begin{equation}
F=F_P\otimes F_S,
\qquad
\tr F_P=2,
\qquad
\tr F_S=d,
\end{equation}
where the trace of a swap on two copies of a space of dimension \(q\) is \(q\). To evaluate the purity, use \(\rho=|\psi\rangle\langle\psi|\), \(\rho_S=\mathbb I_S/d\), and
\begin{equation}
X=\rho\otimes\rho_S\otimes\rho\otimes\rho_S.
\end{equation}
For any probe operator \(A\),
\begin{equation}
\tr_{P_1P_2}\big[(A\otimes A)F_P\big]=\tr A^2.
\end{equation}
Taking \(A=\Phi[\rho]\) gives
\begin{equation}
P_\Phi
=\tr_{P_1P_2}\big[(\Phi\otimes\Phi)(\rho\otimes\rho)F_P\big]
=\tr\big[(U\otimes U)X(U^\dagger\otimes U^\dagger)(F_P\otimes\mathbb I_{S_1S_2})\big].
\end{equation}
The required traces are
\begin{equation}
\tr X=1,
\qquad
\tr(XF)=\tr(\rho^2)\,\tr(\rho_S^2)=1\cdot\frac1d.
\end{equation}
Further, because \(F_P\) is embedded in the full doubled space as \(F_P\otimes\mathbb I_{S_1S_2}\),
\begin{equation}
\tr\big(F_P\otimes\mathbb I_{S_1S_2}\big)
=\tr F_P\cdot d^2
=2d^2,
\end{equation}
and
\begin{equation}
\tr\big[F(F_P\otimes\mathbb I_{S_1S_2})\big]
=\tr\big[(F_P^2\otimes F_S)\big]
=\tr(\mathbb I_{P_1P_2})\,\tr F_S
=4d.
\end{equation}
Averaging the purity and substituting Eq.~\eqref{app:haar} gives
\begin{equation}
\begin{aligned}
\Eb_U[P_\Phi]
&=\frac{\tr X\,\tr F_P+\tr(XF)\,\tr(FF_P)}{D^2-1}
-\frac{\tr X\,\tr(FF_P)+\tr(XF)\,\tr F_P}{D(D^2-1)}\\
&=\frac{2d^2+\frac1d\cdot 4d}{D^2-1}
-\frac{4d+\frac1d\cdot 2d^2}{D(D^2-1)}\\
&=\frac{2d^2+4}{D^2-1}
-\frac{6d}{D(D^2-1)}.
\end{aligned}
\end{equation}
Setting \(D=2d\),
\begin{equation}
\Eb_U[P_\Phi]
=\frac{2d^2+4}{4d^2-1}
-\frac{6d}{2d(4d^2-1)}
=\frac{2d^2+1}{4d^2-1}
=\frac12+\frac{3}{2(4d^2-1)}.
\end{equation}
The two limits are therefore
\begin{equation}
\Eb_U[P_\Phi]\bigg|_{d=1}=1,
\qquad
\Eb_U[P_\Phi]\xrightarrow[d\to\infty]{}\frac12,
\end{equation}
in agreement with the unitary and completely depolarizing limits discussed in the main text. Expanding the exact result gives
\begin{equation}
\Eb_U[P_\Phi]=\frac12+\frac{3}{8d^2}+O(d^{-4}).
\end{equation}

\end{CJK*}
\end{document}